\documentclass[aps,prx,reprint,amsmath,amssymb,superscriptaddress,nofootinbib,longbibliography,floatfix]{revtex4-2}
\makeatletter
\AddToHook{package/array/after}{\appdef\@mkpream@relax{\let\@endpbox\relax\let\do@row@strut\relax\let\ar@align@mcell\relax}}
\newcommand{\appendixtocsectionsonly}{\let\l@subsection\@gobbletwo
  \let\l@subsubsection\@gobbletwo
}
\makeatother
\usepackage{array}[=2020-02-10]
\usepackage{longtable}[=2020-01-07]
\usepackage{graphicx,booktabs,xcolor}
\usepackage{amssymb,amsthm,booktabs}
\graphicspath{{./Figures/}}
\usepackage[colorlinks=true,linkcolor=blue,citecolor=blue,urlcolor=blue]{hyperref}
\newcommand{\SCcell}[2][blue!8]{\colorbox{#1}{\makebox[1.9cm][c]{\strut #2}}}
\newcommand{\FF}{\mathbb Z_2}
\newcommand{\wt}{\operatorname{wt}}
\newcommand{\rank}{\operatorname{rank}}
\newcommand{\row}{\operatorname{row}}
\newtheorem{theorem}{Theorem}
\newtheorem{bboptlemma}{Lemma}[section]

\newif\ifreviewnotes
\reviewnotestrue

\usepackage{graphicx} \usepackage{amsthm}
\PassOptionsToPackage{dvipsnames}{xcolor}
\usepackage{tikz}
\usepackage{microtype}
\usepackage{braket}
\usetikzlibrary{patterns}
\usepackage[export]{adjustbox}
\usepackage{amsmath,amsfonts,amssymb,latexsym}
\usepackage{anyfontsize}
\usepackage{hhline}
\usepackage{bm}
\usepackage{verbatim}
\usepackage{enumitem}
\usepackage{mathrsfs}
\usepackage{slashed}
\usepackage{dsfont}
\usepackage{empheq}
\usepackage[normalem]{ulem}

\newcommand{\lan}{\langle}
\newcommand{\ran}{\rangle}

\renewcommand{\a}{\alpha}
\renewcommand{\b}{\beta}

\newcommand{\p}{\psi}

\newcommand\be            {\begin{equation}}
	\newcommand\ee            {\end{equation}}
\newcommand\ba            {\begin{aligned}}
	\newcommand\ea            {\end{aligned}}
\newcommand\bea{\begin{equation}\begin{aligned}}
		\newcommand\eea{\end{aligned}\end{equation}}

\space

\begin{document}
\title{
Low-overhead quantum memories with higher-weight stabilizers
}

\author{Zijian Liang}
\thanks{These authors contributed equally to this work.}
\affiliation{International Center for Quantum Materials, School of Physics,
Peking University, Beijing 100871, China}
\affiliation{Hangzhou MatriQ Computing Co., Ltd., Hangzhou, Zhejiang, China}

\author{Guangqi Zhao}
\thanks{These authors contributed equally to this work.}
\affiliation{Hangzhou MatriQ Computing Co., Ltd., Hangzhou, Zhejiang, China}

\author{Yiqiu Han}
\thanks{These authors contributed equally to this work.}
\affiliation{Hangzhou MatriQ Computing Co., Ltd., Hangzhou, Zhejiang, China}

\author{Xiaotong Ni}
\email{xiaotong.ni@gmail.com}
\affiliation{Hangzhou MatriQ Computing Co., Ltd., Hangzhou, Zhejiang, China}

\author{Yu-An Chen}
\email{yuanchen@pku.edu.cn}
\affiliation{International Center for Quantum Materials, School of Physics,
Peking University, Beijing 100871, China}

\date{\today}

\begin{abstract}
Bivariate bicycle codes can encode more logical qubits than the surface code. Allowing each stabilizer check to act on more qubits can improve both the encoding rate and the code distance, but measuring a larger check requires more gates and might create more faults.
In this work, we investigate this tradeoff for bivariate bicycle codes with check weights from 6 to 14, combining an algebraic search for codes with exact distance verification that exploits their translation symmetry.
At fixed weight $w$, several of our constructions encode more logical qubits $k$ and achieve larger code distances $d$ than previously known codes, while using no more data qubits $n$.
For example, the weight-14 $[[360,64,30]]$ code has $kd^2/n=160$, compared with $kd^2/n = 1$ for a surface-code patch.
Among the codes we found, $kd^2/n$ grows approximately linearly with $n$ at fixed $w$, and the slope of each line increases approximately linearly with $w$.
We simulate seven codes with $120$ data qubits and check weights 6 through 12 under a circuit-level noise model.
At a physical error rate of $0.3\%$, the weight-8 $[[120,18,12]]$ code gives the largest estimated reduction in data-qubit overhead among the seven codes.
We estimate that 18 rotated surface-code patches would require about $4{,}000$ to $5{,}000$ data qubits to achieve a comparable normalized logical error rate.
Our circuit-level simulations suggest that the increase in block logical error rate mainly arises from the number of two-qubit gates needed to measure higher-weight checks.
We also outline a neutral-atom implementation plan and show that the number of collective moves per measurement round is bounded above by a linear function of the check weight.
These results support treating check weight as a design resource for quantum memories that balance logical capacity, error suppression, and measurement cost.
\end{abstract}

\maketitle

\tableofcontents

\section{Introduction}

A fault-tolerant quantum memory must protect its logical qubits through repeated rounds of noisy error correction.
A standard surface-code patch encodes one logical qubit using local stabilizer checks, with the number of data qubits scaling quadratically with the code distance~\cite{Dennis2002Topological, Tomita2014Surface}, and storing additional logical qubits requires additional patches.
The surface code belongs to the broader family of quantum low-density parity-check (qLDPC) codes, in which both the weight of each check and the number of checks involving a data qubit stay bounded as the block grows.
Many qLDPC codes can encode many logical qubits in a single block, reducing the overhead~\cite{breuckmann2021review,panteleev2022good,breuckmann2016hyperbolic,hastings2021fiber,tillich2014hypergraph}.
Allowing heavier checks can enable codes with higher encoding rates or larger distances, but it increases the number of gates needed to measure each check.
This raises a natural question: for a fixed number of logical qubits and a target logical error rate (LER), can heavier stabilizer checks reduce the number of data qubits required?

Bivariate bicycle (BB) codes allow us to vary stabilizer shapes and weights within a single family. They are Calderbank--Shor--Steane (CSS) codes and form a subfamily of abelian two-block group-algebra codes~\cite{wang2023twoblock,lin2024twoblock}.
Circuit-level simulations of the weight-6 $[[144, 12, 12]]$ code in Ref.~\cite{bravyi2024} illustrate the potential savings in qubit overhead. At a physical error rate of $0.1\%$, 288 qubits, including data and ancillas, could protect 12 logical qubits for nearly a million rounds of syndrome extraction. The authors estimated that comparable protection using surface-code patches would require nearly $3{,}000$ physical qubits.
Subsequent work found weight-8 BB codes with larger distances or higher encoding rates at fixed physical qubit number~\cite{symons2025covers,liang2026selfdual,lu2026weight8}. Other code families have also achieved high encoding rates with heavier checks~\cite{kasai2026orthogonality,okada2026rate23,zhao2026ultrahigh,okada2026pairpartition,lee2026design}.

Whether these gains in code parameters lower the qubit cost of a memory depends on the measurement circuit and decoder~\cite{shaw2025morphing,gong2024iterative}.
Measuring a heavier check typically adds gates, giving faults more locations to occur.
Moreover, a fault can spread to multiple locations and reduce the circuit-level distance, the minimum number of faults that can cause an undetected logical error~\cite{Tan2025effectivedistanceof,liang2026amplifiers}.
Heavier checks can also make it harder for decoders to infer errors from the measured syndromes.
These concerns motivate methods that reduce check weight~\cite{hastings2023quantumweightreduction,sabo2024,liang2026subsystem}.
At the same time, circuit-level simulations of other high-rate codes with heavier checks report strong logical error suppression~\cite{hong2026zszh,bhardwaj2026,lu2026cornucopia}.
We assess this trade-off by searching for higher-weight BB codes, simulating selected memory circuits, and estimating the required hardware resources.

\begin{figure*}[t]
\centering
\includegraphics[width=\textwidth]{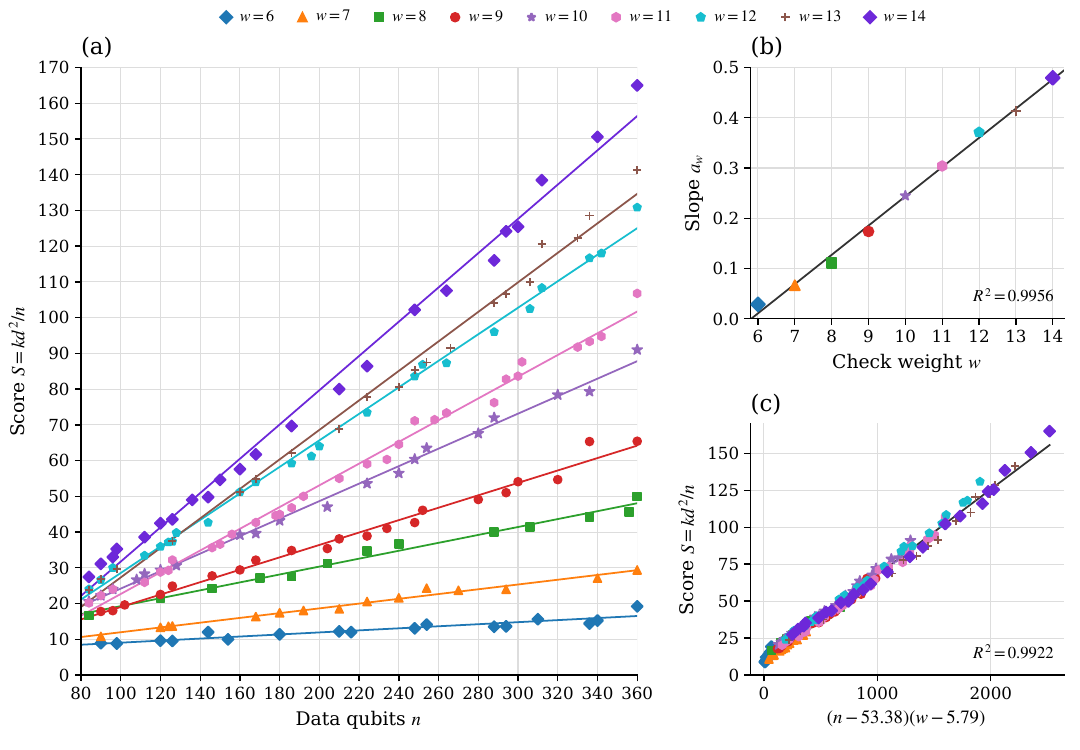}
\caption{Rate--distance scores of 183 bivariate bicycle codes with check weights $w=6,\ldots,14$.
The score of a $[[n, k, d]]$ code is $S=kd^2/n$, where $n$ is the number of data qubits, $k$ is the number of logical qubits, and $d$ is the code distance.
(a) Each point represents a code, with colors labeling the check weights. For example, the blue point at $n=144$ represents the $[[144, 12, 12]]$ code in Ref.~\cite{bravyi2024}. We adapt the weight-6 benchmarks from Ref.~\cite{liang2025twisted}.
The score $S$ grows approximately linearly with $n$ at each check weight. At $n=360$, the weight-6 $[[360,12,24]]$ code has $S=19.2$, whereas the weight-14 $[[360,58,32]]$ reaches $S\simeq165$, the highest score shown.
(b) The fitted slopes from panel (a) increase approximately linearly with $w$.
(c) When plotted against $(n-53.38)(w-5.79)$, the scores for BB codes with all different weights lie close to a single straight line.
Appendix~\ref{app:selection} summarizes the code selection, and Table~\ref{tab:figure1registry} lists the constructions.
}
\label{fig:comparison}
\end{figure*}

Our work is organized as follows.
Sec.~\ref{sec:results} introduces the BB construction and examines how its code parameters vary with check weight $w$. We extend the weight-$6$ construction to weights up to $14$ by allowing more terms in its defining Laurent polynomials~\cite{haah2013,liang2025twisted,liang2026qudit}.
We write $[[n,k,d]]$ for a code with $n$ data qubits, $k$ logical qubits, and distance $d$. The following examples at fixed $n=360$ illustrate how logical dimension and distance vary with $w$.
\[
\begin{array}{c@{\quad}c@{\qquad\qquad}c@{\quad}c}
\hline\rule{0pt}{2.5ex}
w & [[n,k,d]] & w & [[n,k,d]]\\[0.25em]
\hline\rule{0pt}{2.5ex}
6  & [[360,12,24]] & 11 & [[360,40,31]]\\
7  & [[360,24,21]] & 12 & [[360,46,32]]\\
8  & [[360,20,30]] & 13 & [[360,44,34]]\\
9  & [[360,28,29]] & 14 & [[360,64,30]]\\
10 & [[360,32,32]] & 14 & [[360,58,32]]\\[0.25em]
\hline
\end{array}
\]
At weight $14$, the $[[360,64,30]]$ code attains a rate--distance score $S=kd^2/n=160$. The $[[360,58,32]]$ code encodes $6$ fewer logical qubits and raises the distance by $2$, giving the highest score $S\simeq165$ among the codes in Fig.~\ref{fig:comparison}. The score $S$ grows approximately linearly with $n$ at each fixed weight $w$, and the fitted slopes increase approximately linearly with $w$.
Fig.~\ref{fig:fixedweight} compares our BB codes with CSS codes at $w=9$ and $12$ in the literature~\cite{bhardwaj2026,hong2026zszh,lee2026design,rajpurohit2026coset,lee2026bicycle,yang2026gala,lu2026cornucopia,zhao2026ultrahigh,okada2026pairpartition,quintavalle2023,baldelli2026dual}.
Several of our constructions extend the Pareto frontier in logical-qubit count and code distance, improving both at the same check weight while using no more data qubits than the corresponding benchmarks.

In Sec.~\ref{sec:circuitbenchmark}, we test how these tradeoffs affect memory performance by simulating seven codes with 120 data qubits each and check weights from 6 to 12 (Fig.~\ref{fig:ler_120_bb_codes}).
At a physical error rate of $0.3\%$, we estimate how many data qubits rotated surface-code patches need to match each BB code's logical capacity and normalized error rate.
The estimated count peaks at check weight $w=8$
(Table~\ref{tab:surface_code_resources}).
Across the seven codes, per-round block failure rates follow an approximate common trend with the direct gate noise accumulated per data qubit (Fig.~\ref{fig:scaling_120_bb_codes}). This trend is consistent with extra gates contributing to the observed penalty at higher weights.

In Sec.~\ref{sec:routing-and-resources}, we use the translation symmetry of BB codes to design layouts for reconfigurable neutral-atom arrays, where moving atoms between gate layers changes which qubits can interact~\cite{bluvstein2024logical,bluvstein2026architecture,wang2024atomgates}.
We estimate the footprint of these layouts and the time needed to move atoms during each round of syndrome extraction.
Together, these findings motivate a broader search for higher-weight BB codes that balance logical capacity, error suppression, and hardware cost.
\space
\section{Code construction and parameter gains}
\label{sec:results}

We first describe how to construct BB codes with higher-weight checks using the Laurent polynomial formalism.
We then examine how the rate--distance score $S=kd^2/n$ grows with the number of data qubits $n$ at each check weight $w$, and how the fitted slope varies with $w$.
Finally, we compare the scores and parameters $[[n,k,d]]$ of our BB codes with those of selected published CSS codes at the same weight.

\subsection{Construction of higher-weight BB codes}
\label{sec:bbcodes}

We consider the BB codes with data qubits on the edges of a periodic square lattice. For each check type, the stabilizer generators are translated copies of a fixed qubit pattern~\cite{bravyi2024,han2026entanglement}. The $X$-check pattern has two parts, one for each edge orientation, which we describe below using binary polynomials $f,g\in\mathbb Z_2[x,y]$ to record the pattern~\cite{haah2013}.
If these parts have support sizes $w_f$ and $w_g$, each check has weight $w=w_f+w_g$. Varying the two supports allows us to explore different check weights. Together with the boundary conditions, the two polynomials determine the number of logical qubits $k$ and the code distance $d$~\cite{liang2025twisted}.

We label the qubits by the cells of an $l\times m$ array. The horizontal and vertical edges define two blocks of $lm$ qubits, giving $n=2lm$ data qubits in total.
Let $x$ and $y$ denote one-cell steps in the two lattice directions.
Taking $m$ steps in the $y$ direction returns to the starting cell, whereas taking $l$ steps in the $x$ direction returns to the starting column with a displacement of $-s$ cells in the $y$ direction~\cite{liang2025twisted}.
The integer $s$ specifies the boundary twist; $s=0$ gives the usual rectangular torus.
These identifications make the cells an abelian group,
\begin{equation}
    \Gamma=\mathbb{Z}^2/\lan(l,s),(0,m)\ran,
    \qquad x^ly^s=y^m=1.
\end{equation}
Each of the $lm$ cells has a unique representative $(u,v)$ with $0\leq u<l$ and $0\leq v<m$, and is labeled by the monomial $x^uy^v$.

Imposing the boundary conditions turns the binary polynomials into elements of the group algebra $\FF[\Gamma]$. The polynomials $f$ and $g$ list the offsets of the qubits on which an $X$ check acts in the first and second blocks, respectively.
For example, a term $x^2y$ in $f$ makes the check at $(u,v)$ act on the first-block qubit at $(u+2,v+1)$, with coordinates reduced using the boundary conditions.
The same offset applies to every translated check. We represent each monomial by a permutation matrix $L[x^uy^v]$, whose rows label check cells and whose columns label qubit cells:
\begin{equation}
 (L[x^uy^v])_{r,q}=1
~\Longleftrightarrow~q=r+(u,v),
 \quad r,q\in\Gamma.
\end{equation}
Adding these matrices over $\FF$ gives the support matrix for each block. After imposing the boundary conditions and canceling repeated terms modulo two, write $f=\sum_{i=1}^{w_f}f_i$ and $g=\sum_{j=1}^{w_g}g_j$ as sums of distinct monomials. Then
\begin{equation}
 F:=L[f]=\sum_{i=1}^{w_f}L[f_i],\qquad
 G:=L[g]=\sum_{j=1}^{w_g}L[g_j].
\end{equation}
The BB codes considered here are abelian instances of the two-block group-algebra (2BGA) construction~\cite{wang2023twoblock,lin2024twoblock}.
The corresponding CSS parity-check matrices are
\begin{equation}
    H_X=(F\mid G),\qquad H_Z=(G^T\mid F^T).
    \label{eq:checks}
\end{equation}
Thus, an $X$ check uses the offsets in $f$ and $g$, while the corresponding $Z$ check exchanges the two blocks and reverses every offset.
Translations on $\Gamma$ commute, so $FG=GF$. The $X$ and $Z$ checks therefore satisfy the CSS commutation condition~\cite{calderbankShor1996,steane1996},
\begin{equation}
 H_XH_Z^T=FG+GF=0\quad\text{over }\FF.
\end{equation}

A CSS code encodes $k=n-\rank H_X-\rank H_Z$ logical qubits,
with all ranks taken over $\FF$.
The code distance is the minimum weight of an undetectable Pauli
error that acts nontrivially on the encoded information.
For $k>0$, it is $d=\min(d_X,d_Z)$, where
\begin{equation}
    \begin{aligned}
        d_X&=\min\{|e|:e\in\ker H_Z\setminus\operatorname{im}H_X^T\}, \\
        d_Z&=\min\{|e|:e\in\ker H_X\setminus\operatorname{im}H_Z^T\}.
    \end{aligned}
\end{equation}
Here, $e\in\FF^n$ specifies the support of an $X$- or $Z$-type error,
and $|e|$ counts the affected data qubits.
For the BB codes considered here, inverting the cell labels
$r\mapsto-r$ and exchanging the two qubit blocks maps the supports
of $X$ checks to those of $Z$ checks~\cite{bravyi2024,lin2024twoblock}.
This permutation preserves weight and gives
$d_X=d_Z=d$ and $\rank H_X=\rank H_Z$.
The number of logical qubits therefore simplifies to
\begin{equation}
    k=2(lm-\rank H_X).
    \label{eq:bbrankdimension}
\end{equation}
The support polynomials and the boundary conditions also give $k$
directly, without constructing the check matrices~\cite{liang2025twisted,chen2025anyon}:
\begin{equation}
    k=2\dim_{\FF}
    \frac{\FF[x^{\pm1},y^{\pm1}]}
    {\lan f,g,x^ly^s-1,y^m-1\ran}.
    \label{eq:bbdimension}
\end{equation}

The original weight-6 BB construction of Ref.~\cite{bravyi2024}
uses untwisted boundary conditions and $w_f=w_g=3$, with each
monomial chosen as a power of $x$ or $y$.
We relax these support and boundary restrictions to explore
higher check weights. Appendix~\ref{app:methods} describes how we
search for these codes and certify their exact distances.
To compare the resulting weight-$w$ $[[n,k,d]]$ codes, we use
the rate--distance score $S=(k/n)d^2$.
\space

\subsection{Rate--distance scaling}
\label{sec:distanceevidence}
\label{sec:pooled}

Fig.~\ref{fig:comparison}(a) shows that, at each fixed check weight $w$, the score $S=kd^2/n$ of the displayed BB codes grows approximately linearly with the number of data qubits $n$.\footnote{{For weight-4 BB codes, the score satisfies $S\leq2$, which is independent of $n$ (Appendix~\ref{app:weightfour}).}} The figure contains 183 distinct points spanning $6\leq w\leq14$ and $80 < n\leq360$.

We fit a separate line
\begin{equation}
    S=a_wn+b_w
\end{equation}
at each weight using ordinary least squares.
Table~\ref{tab:figure1fits} in Appendix~\ref{app:constructions} lists the fitted coefficients $a_w$ and $b_w$ for all nine weights.
At each check weight from 7 through 14, the fitting sample draws on the highest score we found at each eligible $n$. The selection rule excludes points too far below the fitted line, summarized in Appendix~\ref{app:selection}.
For 174 of the 183 points in Fig.~\ref{fig:comparison}(a), our exhaustive numerical search confirms that the reported code maximizes $S$ among all BB codes on the periodic square lattice with the same $n$ and $w$.
We mark these points with a star in Table~\ref{tab:figure1registry}.

Fig.~\ref{fig:comparison}(b) shows how the fitted slope changes with weight. It rises from $0.0287$ at $w=6$ to $0.4795$ at $w=14$. The fit gives
\begin{equation}
    a_w\simeq0.05821w-0.3385.
\end{equation}
To capture this trend, we use
\begin{equation}
 S=A(n-n_0)(w-w_0)+C,
 \label{eq:pooledmodel}
\end{equation}
and the fit gives
\begin{equation}
    S\simeq0.05773(n-53.38)(w-5.79)+10.18,
\label{eq:pooledfit}
\end{equation}
plotted in Fig.~\ref{fig:comparison}(c).

\begin{figure*}[t]
\centering
\resizebox{.98\textwidth}{!}{\begin{tikzpicture}[x=1bp,y=1bp]
\path[use as bounding box] (0,0) rectangle (511.200000,298.800000);
\node[anchor=south west,inner sep=0] at (0,0) {\includegraphics[width=511.200000bp]{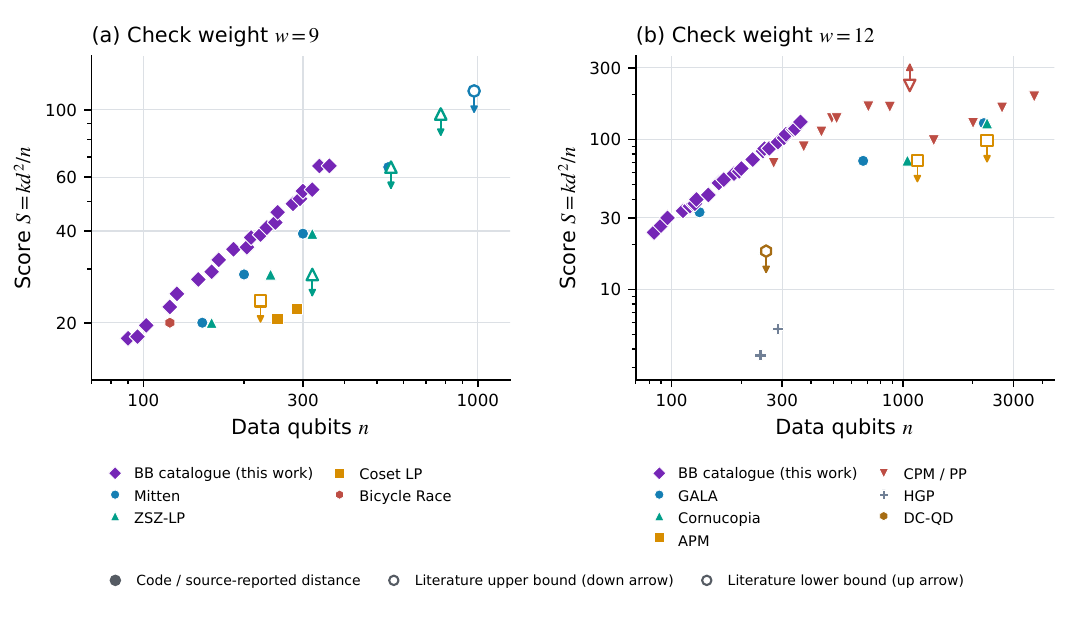}};
\begin{scope}[overlay]
\node[anchor=base west,inner sep=0,font={\sffamily\fontsize{7bp}{8.4bp}\selectfont}] at (89.103962,58.035520) {{\cite{bhardwaj2026}}};
\node[anchor=base west,inner sep=0,font={\sffamily\fontsize{7bp}{8.4bp}\selectfont}] at (91.173962,47.335520) {{\cite{hong2026zszh,lee2026design}}};
\node[anchor=base west,inner sep=0,font={\sffamily\fontsize{7bp}{8.4bp}\selectfont}] at (205.123962,68.735520) {{\cite{rajpurohit2026coset}}};
\node[anchor=base west,inner sep=0,font={\sffamily\fontsize{7bp}{8.4bp}\selectfont}] at (219.073962,58.035520) {{\cite{lee2026bicycle}}};
\node[anchor=base west,inner sep=0,font={\sffamily\fontsize{7bp}{8.4bp}\selectfont}] at (346.794936,58.035520) {{\cite{yang2026gala}}};
\node[anchor=base west,inner sep=0,font={\sffamily\fontsize{7bp}{8.4bp}\selectfont}] at (367.404936,47.335520) {{\cite{lu2026cornucopia}}};
\node[anchor=base west,inner sep=0,font={\sffamily\fontsize{7bp}{8.4bp}\selectfont}] at (343.014936,36.635520) {{\cite{zhao2026ultrahigh}}};
\node[anchor=base west,inner sep=0,font={\sffamily\fontsize{7bp}{8.4bp}\selectfont}] at (466.774936,68.735520) {{\cite{okada2026pairpartition,lee2026design}}};
\node[anchor=base west,inner sep=0,font={\sffamily\fontsize{7bp}{8.4bp}\selectfont}] at (451.024936,58.035520) {{\cite{quintavalle2023}}};
\node[anchor=base west,inner sep=0,font={\sffamily\fontsize{7bp}{8.4bp}\selectfont}] at (460.024936,47.335520) {{\cite{baldelli2026dual}}};
\end{scope}
\end{tikzpicture}}
\space
\caption{
{
Rate--distance score $S=kd^2/n$ versus the number of data qubits $n$ for our BB codes and published CSS codes, at check weights (a)~$w=9$ and (b)~$w=12$.
For all 18 benchmarks with $n\leq360$, a BB code at the same check weight and with no more data qubits reaches at least the plotted score. Across the full figure, this holds for 30 of the 39 benchmarks.
Downward and upward arrows indicate upper and lower bounds on $S$, respectively.
Table~\ref{tab:fixedweight} lists the benchmarks and sources.
}}
\label{fig:fixedweight}
\end{figure*}

Geometric locality imposes a separate constraint: the Bravyi--Poulin--Terhal (BPT) bound $kd^2=O(n)$ applies to two-dimensional geometrically local commuting codes with fixed local dimension and locality constants~\cite{bpt2010}.
Our search controls check weight without imposing a uniformly local two-dimensional embedding, so the observed finite-size trends do not imply a violation of this locality bound.

Higher check weights allow more choices of the support polynomials $f$ and $g$.
For a fixed torus, the ideal $\lan f,g\ran\subset\FF[\Gamma]$ determines $k$, while the distance also depends on the choice of generators.
For example, the weight-8 $[[120,18,12]]$ and weight-10 $[[120,18,14]]$ codes in Table~\ref{tab:figure1registry} are defined on the same torus, $x^2=y^{30}=1$. They share the same polynomial $f$, and their $g$ polynomials differ by a multiple of $f$ in the torus ring.
Thus the two pairs generate the same ideal and both codes encode 18 logical qubits, yet their distances are 12 and 14, respectively.

\subsection{Parameter comparisons at fixed weight}
\label{sec:literaturebenchmark}

Fig.~\ref{fig:fixedweight} compares our BB codes with literature benchmarks at check weights $9$ and $12$. The BB codes attain higher rate--distance scores in the shared range of block lengths and improve the code parameters directly in several cases.

For each literature benchmark, we take the highest score among our displayed BB codes at the same check weight using no more data qubits.
Across all 39 benchmarks in the figure, our codes exceed 29 plotted scores and match one.
In four comparisons, a BB code also performs at least as well in each of $n$, $k$, and $d$, with a strict gain in at least one parameter.
Appendix~\ref{app:fixedweight} lists the literature benchmarks and their reported distances or bounds.

At weight $9$, our BB codes improve on three coset lifted-product benchmarks of Ref.~\cite{rajpurohit2026coset}.
At $n=252$, the $[[252,24,22]]$ BB code increases $k$ from $16$ to $24$ and $d$ from $18$ to $22$.
Our $[[280,22,25]]$ code uses 8 fewer data qubits than the $[[288,16,20]]$ benchmark and raises both $k$ and $d$.
At $n=224$, our $[[224,18,22]]$ code encodes 6 more logical qubits than the benchmark and exceeds its distance upper bound of $21$.

At weight $10$, our $[[108,20,12]]$ and $[[180,24,18]]$ BB codes match the contributor-reported distances of the $[[110,8,12]]$ and $[[190,8,18]]$ pair-partition benchmarks, respectively~\cite{okada2026pairpartition,lee2026design}.
The first encodes 12 more logical qubits with 2 fewer data qubits, and the second encodes 16 more with 10 fewer data qubits.

At weight $12$, our $[[124,32,12]]$ code matches the distance of the $[[132,30,12]]$ code constructed by group-action lifts with active orthogonality (GALA)~\cite{yang2026gala}, while encoding 2 more logical qubits with 8 fewer data qubits.

For $n\leq360$, these comparisons show that the BB construction can improve code parameters at fixed check weight.
\space
\section{Circuit-level performance}
\label{sec:circuitbenchmark}

In this section, we benchmark seven BB codes on 120 data qubits, denoted W6 through W12 according to their check weight. For each selected syndrome extraction circuit, the circuit depth and circuit-level distance are shown in Table~\ref{tab:bb120-circuits}.
In the memory experiments, at each of the four sampled physical error probabilities, W10–W12 have higher normalized per-round block failure rates than W6–W9 (Fig.~\ref{fig:ler_120_bb_codes}).

Furthermore, each data qubit participates in $w$ CNOTs per round, so we ask whether the rise in LER tracks the extra gate noise that heavier checks introduce.
When we plot the per-round block failure rates against the effective data-qubit error rate from those CNOTs, the data for all seven codes follow roughly the same straight line on log--log axes (Fig.~\ref{fig:scaling_120_bb_codes}).
At $p=0.003$, we use rotated surface-code patches as a reference for the memory performance of each BB code.
W8 achieves the best memory performance among the seven BB codes. Matching its performance with 18 rotated surface-code patches requires roughly $4{,}000$--$5{,}000$ data qubits (Table~\ref{tab:surface_code_resources}).

\subsection{Syndrome-extraction schedules and circuit distance}

We begin by selecting a syndrome-extraction circuit for each of the seven $n=120$ BB codes. Appendix~\ref{app:ler_simulation} gives the parameters that define it (Table~\ref{tab:F-supports}).
Each code is defined on 120 data qubits, and its syndrome-extraction circuit uses 60 X ancillas and 60 Z ancillas, for a total of 240 physical qubits.

A full fault search on every candidate syndrome-extraction schedule would be costly, so we first rank the schedules using residual-distance profiles~\cite{strikis2026syndrome} and the proximity criterion~\cite{proxima} as inexpensive proxies for circuit-level distance.
A fault set of weight $u$ that flips a logical observable while leaving all detectors silent gives an upper bound on circuit distance.
Excluding all lighter sets under the same fault model and round boundaries establishes $d_{\mathrm{circ}}=u$.
Following Ref.~\cite{cheng2026certifying}, we give the exact circuit distances in Table~\ref{tab:bb120-circuits} for the schedules in Table~\ref{tab:F-circuits}.
These results apply to the fault locations and round boundaries used in the distance calculation. Appendix~\ref{app:memory_experiments} gives the scope of the calculations and the screening probes.\par

During syndrome extraction, an ancilla fault can propagate to many data qubits, producing what is known as a hook error~\cite{Dennis2002Topological,Yoder2017surfacecodetwist}.
Higher-weight checks give an ancilla fault more opportunities to spread through subsequent CNOTs.
But check weight alone does not determine $d_{\mathrm{circ}}$: whether a hook combines with other faults to form a logical error also depends on the gate ordering and detector correlations.
Across the seven selected circuits, the smallest undetectable logical fault sets found contain 10--12 faulty locations (Table~\ref{tab:bb120-circuits}).
Decoded memory experiments provide a complementary performance test.

\begin{table}[t]
\centering
\caption{Selected BB codes and their circuit-level distances. CNOT depth counts the CNOT layers in one round of syndrome extraction.
In Appendix~\ref{app:ler_simulation}, Table~\ref{tab:F-supports} lists detailed parameters for each code, and Table~\ref{tab:F-circuits} gives the corresponding CNOT schedule.}
\label{tab:bb120-circuits}
\begin{tabular*}{\linewidth}{@{\extracolsep{\fill}}cccc@{}}
\toprule
Code $[[n,k,d]]$ & weight $w$ & CNOT depth & $d_{\mathrm{circ}}$ \\
\midrule
$[[120,8,12]]$  &  6 &  7 & 11 \\
$[[120,8,13]]$  &  7 &  8 & 12 \\
$[[120,18,12]]$ &  8 &  9 & 10 \\
$[[120,16,13]]$ &  9 & 10 & 12 \\
$[[120,18,14]]$ & 10 & 11 & 10 \\
$[[120,24,12]]$ & 11 & 12 & 11 \\
$[[120,22,14]]$ & 12 & 13 & 10 \\
\bottomrule
\end{tabular*}
\end{table}

\subsection{Memory experiments across check weights}

Using the selected syndrome-extraction circuit for each code, we then run memory experiments to estimate its logical error rate.
In the circuit-level noise model, each two-qubit gate has depolarizing noise of total probability $p$, and ancilla preparation and readout each have flip probability $p$, while idle qubits are noiseless.
Each memory experiment consists of $R=d$ noisy syndrome-extraction rounds followed by two noiseless syndrome-extraction rounds.
We simulate at $p=0.002,0.003,0.004,0.005$, using the common decoder configuration in Appendix~\ref{app:ler_simulation}.

\begin{figure}[t]
\centering
\includegraphics[width=\linewidth]{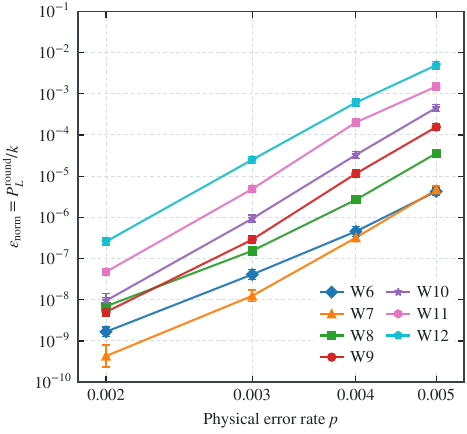}
\caption{
Logical error rates from memory experiments versus physical error probability $p$ for the seven selected $n=120$ BB codes.
The vertical axis shows the normalized failure metric $\epsilon_{\mathrm{norm}}=P_L^{\mathrm{round}}/k$.
Each shot comprises $R=d$ noisy syndrome-extraction rounds followed by two noiseless syndrome-extraction rounds.
Error bars show nominal pointwise 95\% Wilson intervals for the shot-failure fraction, transformed to the plotted scale using Eq.~\eqref{eq:blockmetric} and divided by $k$.
Appendix~\ref{app:ler_simulation} provides details of the noise model and decoder.}
\label{fig:ler_120_bb_codes}
\end{figure}

\begin{figure*}[htb]
\centering
\includegraphics[width=1\linewidth]{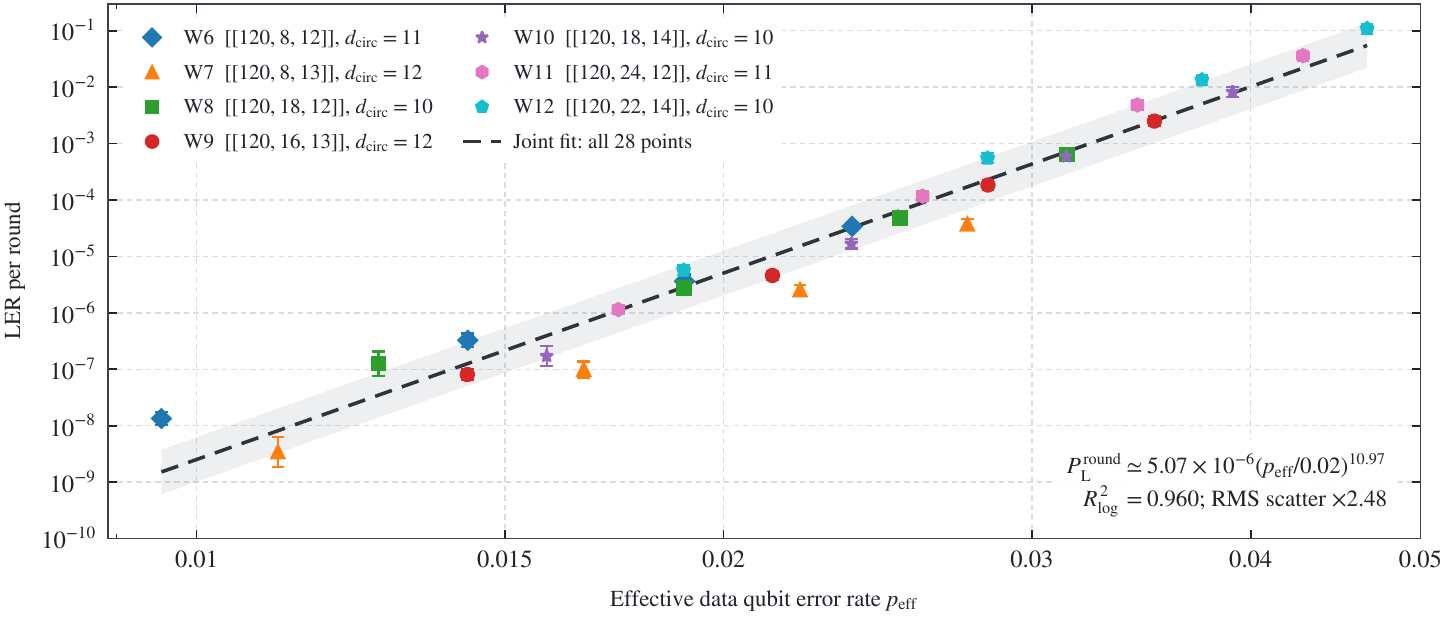}
\caption{Logical error rates versus effective physical error rate for the seven selected $n=120$ BB codes.
The vertical axis shows the per-round block failure probability $P_L^{\mathrm{round}}$ from Eq.~\eqref{eq:blockmetric}, without normalization by $k$.
The horizontal axis shows the effective physical error rate $p_{\mathrm{eff}}$ defined in Eq.~\eqref{eq:effectiveexposure}.
The dashed line is the descriptive joint power-law fit to all 28 data points, from Eq.~\eqref{eq:circuitfit}.
The shaded band spans the fitted rate divided and multiplied by 2.48, the multiplicative scatter obtained from the log-space residuals. Error bars show nominal pointwise 95\% Wilson intervals for the shot-failure fraction, transformed using Eq.~\eqref{eq:blockmetric}.}
\label{fig:scaling_120_bb_codes}
\end{figure*}

On each shot, we track both $X$ and $Z$ logical observables in Stim~\cite{gidney2021}.
If any of the $2k$ logical flips remains unresolved when decoding ends, we count the shot as a nonconvergence.
If the decoder accepts all $2k$ flips and at least one is wrong, we count a decoding error.
Each such shot contributes one block failure.
For $F$ block failures in $N_{\mathrm{shots}}$ shots, we define
\begin{equation}
 q_{\mathrm{block}}=\frac{F}{N_{\mathrm{shots}}},\qquad
 P_L^{\mathrm{round}}=1-(1-q_{\mathrm{block}})^{1/R}.
 \label{eq:blockmetric}
\end{equation}
The equivalent block failure probability $P_L^{\mathrm{round}}$ is the constant per-round rate that reproduces $q_{\mathrm{block}}$ through Eq.~\eqref{eq:blockmetric}.
Fig.~\ref{fig:ler_120_bb_codes} plots the normalized per-round metric $\epsilon_{\mathrm{norm}}=P_L^{\mathrm{round}}/k$.
The three failure rates defined here are related but not interchangeable: $q_{\mathrm{block}}$ is the measured shot-failure probability, $P_L^{\mathrm{round}}$ converts it to a per-round rate, and $\epsilon_{\mathrm{norm}}$ divides that rate by the number of logical qubits.
This division is a resource normalization, not a directly measured per-qubit failure rate.
For comparisons per logical qubit, we use $\epsilon_{\mathrm{norm}}$ (Fig.~\ref{fig:ler_120_bb_codes} and the surface-code benchmark below). For comparisons of an entire block storing $k$ logical qubits, we use $P_L^{\mathrm{round}}$ (the $p_{\mathrm{eff}}$ fit in Fig.~\ref{fig:scaling_120_bb_codes}).

At fixed physical error probability, the performance of the tested codes does not always improve as check weight increases.
For example, the W8 $[[120,18,12]]$ and W10 $[[120,18,14]]$ codes encode the same number of logical qubits, yet the weight-10 code has a higher LER at every sampled error probability despite its larger code distance.
The ordering can also reverse: the W6 and W7 codes both encode 8 logical qubits, but the W7 curve has a lower LER at the smaller sampled error probabilities.

The present results do not establish that decoding difficulty is independent of check weight.
We use a telescoping decoder with the final S4 stage disabled (Appendix~\ref{app:telescoping-decoder}).
At $p=0.005$, the decoder fails to converge more often than it returns a wrong block prediction for W10--W12 (Fig.~\ref{fig:F-failures}).
Decoding effort therefore remains an important consideration when comparing the codes.

Higher check weight can nevertheless substantially increase the encoding rate.
The W11 $[[120,24,12]]$ code encodes three times as many logical qubits as the W6 $[[120,8,12]]$ code for the same number of physical qubits.
To see whether the rise in LER tracks the additional CNOTs experienced by each data qubit, we compare the seven codes at a common effective data-qubit error rate. Their per-round block failure rates follow an approximate common trend.

\subsection{Logical error rates versus effective CNOT noise}

To account for the extra noise that each data qubit accumulates in a longer extraction circuit, we plot the LER against the effective data-qubit error rate $p_{\mathrm{eff}}$ of Eq.~\eqref{eq:effectiveexposure}.
The seven codes follow an approximate common trend when their per-round block failure rates are plotted against $p_{\mathrm{eff}}$.
The collapse does not, however, separate exposure from decoding difficulty.
At $p=0.005$, most failures for $w=10$--$12$ occur in shots where the decoder does not converge (Fig.~\ref{fig:F-failures}).
Decoder non-convergence contributes substantially to the observed LER at the highest weights under our fixed decoding budget.

To quantify direct noise exposure, we use the fact that each data qubit participates in $w$ CNOT gates per noisy round, while Hadamards act only on ancillas.
Composing the resulting single-qubit marginal depolarizing channels gives an effective physical error rate
\begin{equation}
 p_{\mathrm{eff}}=\frac34\left[1-\left(1-\frac{16p}{15}\right)^w\right]
 \simeq\frac45wp,\qquad wp\ll1.
 \label{eq:effectiveexposure}
\end{equation}
This rate quantifies direct noise exposure; it is not an approximate reduction of the full extraction circuit to independent data-qubit errors.
It neglects correlations induced by fault propagation, syndrome measurement faults, and decoding.
At fixed $p_{\mathrm{eff}}$, different weights require different values of $p$, so their ancilla reset and readout error probabilities also differ.

Fig.~\ref{fig:scaling_120_bb_codes} shows that the selected codes follow an approximate common trend.
A joint power-law fit to all 28 data points gives
\begin{equation}
 P_L^{\mathrm{round}}\approx 5.07\times10^{-6}
 \left(\frac{p_{\mathrm{eff}}}{0.02}\right)^{10.97},
 \label{eq:circuitfit}
\end{equation}
with a log-space coefficient of determination $R_{\log}^2=0.960$.
The fitted exponent summarizes the joint trend over the sampled window, which spans only a factor of five in $p_{\mathrm{eff}}$. It cannot be identified with an asymptotic $\lceil d_{\mathrm{circ}}/2\rceil$, because the fit combines codes with different $k$ and $d$ under a decoder whose non-convergence grows with $w$.

\subsection{Matching BB memories with surface-code patches}

\begin{figure}[t]
\centering
\includegraphics[width=\linewidth]{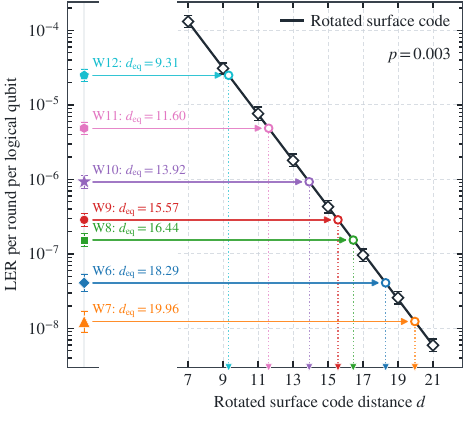}
\caption{
Equivalent rotated-surface-code distances for the selected $n=120$ BB codes at $p=0.003$.
Open diamonds show the joint surface-code LER per noisy round after MWPM decoding. A shot fails if either logical $X$ or logical $Z$ is decoded incorrectly.
The solid line is an unweighted least-squares fit of $\ln(\mathrm{LER})$ versus distance to all eight measurements.
Filled colored markers on the left show each BB code's per-round block LER divided by $k$.
Error bars for both families show pointwise 95\% Wilson intervals for the block failure fraction, transformed to the plotted scale.
Horizontal arrows map these target rates to open circles on the fitted surface-code line.
Vertical dotted lines project these intersections onto the distance axis, where colored triangles mark the continuous equivalent distance $d_{\mathrm{eq}}$.}
\label{fig:surface_equivalent_distance}
\end{figure}

All seven BB codes use 120 data qubits, but they encode different numbers of logical qubits. We compare them at $p=0.003$ by assigning one rotated surface-code patch to each encoded qubit and using the BB code's normalized LER to determine the patch size.
We use the same joint failure statistic for both code families. On each surface-code shot, we decode logical $X$ and $Z$ from the same fault realization and count the shot once if either prediction is wrong.
For both families we convert the fraction of failed shots to $P_L^{\mathrm{round}}$ using Eq.~\eqref{eq:blockmetric} with $R=d$, then divide by $k$. A surface-code patch stores one logical qubit, so its per-round block rate can be compared directly with each BB code's $\epsilon_{\mathrm{norm}}$.
We fit $\ln(\mathrm{LER})$ as a linear function of $d$ by unweighted least squares to the surface-code rates at the eight odd distances $d=7,9,\ldots,21$.
Inverting this global fit defines a continuous equivalent distance $d_{\mathrm{eq}}$ at which the fitted surface-code LER equals $\epsilon_{\mathrm{norm}}$.
To relate the fit to simulated surface-code patch sizes, we define a range $d_{\mathrm{eff}} = [d_-, d_+]$, where $d_-$ and $d_+$ are odd distances immediately below and above $d_{\mathrm{eq}}$.
A patch of distance $d$ uses $d^2$ data qubits, so the two layouts for $k$ logical qubits use $k d_-^2$ and $k d_+^2$ data qubits, respectively.

The two families use the same circuit-level noise model. We decode the surface code with minimum-weight perfect matching (MWPM) and the BB codes with the telescoping decoder of Appendix~\ref{app:telescoping-decoder}.
MWPM is a fast, standard surface-code decoder~\cite{higgott2022pymatching}, and its measured LERs span all seven BB targets (Appendix~\ref{app:surface_code}). Telescoping would require extra BP runs on difficult shots and might need retuning at each surface-code distance.
A fixed decoder lets us compare the estimated data-qubit ranges across BB check weights.

\begin{table}[t]
\centering
\caption{
Equivalent surface-code data-qubit counts for the selected $n=120$ BB codes at $p=0.003$.
$d_{\mathrm{eff}}=[d_-,d_+]$ lists the simulated odd surface code distances immediately below and above $d_{\mathrm{eq}}$. $N_{\mathrm{SC}}=[k d_-^2,k d_+^2]$ gives the data-qubit counts for $k$ patches at those distances. The shaded W8 entry has the largest count.}
\label{tab:surface_code_resources}

\begin{tabular*}{\linewidth}{@{\extracolsep{\fill}}lrrrc@{}}
\toprule
BB code & $k$ & $d_{\mathrm{eq}}$
        & $d_{\mathrm{eff}}$ range& \SCcell{$N_{\mathrm{SC}}$ range}\\
\midrule
W6  &  8 & 18.29 & $[17, 19]$ & \SCcell{$[2312, 2888]$} \\
W7  &  8 & 19.96 & $[19, 21]$ & \SCcell{$[2888, 3528]$} \\
W8  & 18 & 16.44 & $[15, 17]$ & \SCcell[blue!20]{$[4050, 5202]$} \\
W9  & 16 & 15.57 & $[15, 17]$ & \SCcell{$[3600, 4624]$} \\
W10 & 18 & 13.92 & $[13, 15]$ & \SCcell{$[3042, 4050]$} \\
W11 & 24 & 11.60 & $[11, 13]$ & \SCcell{$[2904, 4056]$} \\
W12 & 22 &  9.31 & $[9, 11]$  & \SCcell{$[1782, 2662]$} \\
\bottomrule
\end{tabular*}
\end{table}

As the check weight increases, the estimated number of surface-code data qubits needed to match each BB code's memory performance generally rises and then falls. Among the best codes we found at each weight for $n=120$, W8 offers the greatest resource advantage. This trend suggests that increasing the check weight can improve resource efficiency up to a sweet spot, whose location may vary with block length.

\space
\section{Hardware layouts and transport costs}
\label{sec:routing-and-resources}

This section asks what it costs to implement the selected codes on hardware.
We focus on neutral atoms, where atoms can be moved between gate layers, and on shuttling-based silicon spin qubits, where the same strip geometry can be realized.
We estimate the neutral-atom transport cost per syndrome-extraction round for seven BB codes on a common $60\times2$ strip and discuss how this geometry could carry over to other platforms.

\subsection{Transport costs on a neutral-atom strip}
\label{sec:bb120-neutral-atoms}

Neutral-atom processors encode qubits in internal atomic states and hold them in optical tweezers.
Movable tweezers controlled by crossed pairs of acousto-optic deflectors bring selected atom pairs together, while laser excitation to Rydberg states enables entangling gates.
Separating storage, entangling, and readout zones allows these operations to be performed while protecting idle qubits~\cite{bluvstein2026architecture}.

We count each crossed pair of acousto-optic deflectors as one AOD, which steers a single atom array in two dimensions.
Two AODs can move two arrays concurrently, and four can move four arrays.
The crossed AOD geometry imposes a basic constraint: within an array carried by one AOD, columns and rows move collectively.
If $i,j$ label an atom's initial column and row, its position during a move has the separable form
\begin{equation}
  \mathbf r_{ij}(t)=\bigl(X_t(i),Y_t(j)\bigr).
  \label{eq:aod-separable-motion}
\end{equation}
Thus the destination row depends only on the initial row $j$, and the destination column only on the initial column $i$.
Atoms initially in the same row share the same y-coordinate throughout the move, and atoms initially in the same column share the same x-coordinate.
A single pickup and move therefore cannot implement an arbitrary atom-by-atom rearrangement.
The separable form permits the row and column spacings to change; rigid translation is a more restrictive choice.

We favor rigid translations that preserve the spacing within each moving array, because compressing or expanding the AOD grid can cause heating through intermodulation between drive tones~\cite{bluvstein2026architecture}.
We therefore base our routing on rigid translations.

Under this rigid-translation restriction, Eq.~\eqref{eq:aod-separable-motion} becomes
\begin{equation}
  \mathbf r_{ij}(t)=\mathbf r_{ij}(0)+\boldsymbol\Delta(t),
  \qquad \boldsymbol\Delta(t)=(\Delta_x(t),\Delta_y(t)).
  \label{eq:aod-rigid-translation}
\end{equation}
The displacement is shared by all atoms in that array, so their relative positions remain fixed.
This motion fits naturally with the translation structure of BB checks in Eq.~\eqref{eq:checks}: each monomial $x^a y^b$ couples check ancillas to data qubits at a common cell offset.
For the seven selected codes, the corresponding pairing is
\begin{equation}
  (i,j)\longmapsto(i+a\bmod\ell,\;j+b\bmod m).
  \label{eq:bb-routing-translation}
\end{equation}
This map respects the separate dependence on the initial column and row.
Away from the boundaries, a native rectangular embedding with cell spacings $h_x,h_y$ realizes this offset through a common displacement $(a h_x,b h_y)$, together with any fixed offset between the ancilla and data registers.
Periodic wraparound complicates this picture: atoms crossing an edge need a different displacement from those that stay within the array, so a cyclic translation generally requires separate pickups or additional routing steps.
Open-boundary variants of BB codes may therefore be easier to implement from a routing perspective, because removing wraparound connections would simplify the required collective motion~\cite{liang2025planar,eberhardt2024pruning,liang2026gappedboundaries}.
To develop these promising variants, future work must design boundary checks that preserve stabilizer commutation and determine the resulting encoding rates and distances.

A narrow entangling zone makes efficient use of the available laser power and keeps all gate sites within a region of nearly uniform intensity.
The benefit of additional power is illustrated in Fig.~3(b) of Ref.~\cite{evered2026entangling}. After the ground--Rydberg coherence time is doubled and coupling to an unwanted Rydberg level is suppressed, a threefold increase in laser power reduces the projected gate error from roughly $0.10\%$ to $0.06\%$, the largest reduction among the steps shown.

The transverse intensity profile matters as well. Ref.~\cite{bluvstein2026architecture} reports about $1\%$ peak-to-peak intensity variation over a $60\,\mu\mathrm{m}$ transverse extent. Even this variation is appreciable when targeting high gate fidelity, because atoms at different intensities experience different Rabi frequencies during the same pulse. Placing gate sites in a narrow strip near the beam center reduces this spread. Experimentally, Ref.~\cite{evered2026entangling} demonstrated high-fidelity operation with a single row of gate sites, reporting a CZ fidelity of $99.854(4)\%$ averaged over eight sites without loss postselection. This result supports the use of a narrow strip of gate sites to reach high fidelity.

Several high-performing BB codes from our search have naturally elongated layouts, with one period, $\ell$ or $m$, much larger than the other.
For codes whose native cell grid is already one or two cells wide, the native layout is itself a strip.
For a uniform comparison, however, we map all seven codes to the same $60\times2$ strip.
At a site pitch of $12\,\mu\mathrm{m}$, the two-site-wide strip has a nominal length of $720\,\mu\mathrm{m}$, about four times the length of the $175\,\mu\mathrm{m}\times60\,\mu\mathrm{m}$ entangling zone in Ref.~\cite{bluvstein2026architecture}.
Uniform illumination and field of view over $720\,\mu\mathrm{m}$, rather than the demonstrated $175\,\mu\mathrm{m}$, remain open questions; a $1\times200$ native layout would be $2400\,\mu\mathrm{m}$ long.
The preferred choice of $(\ell,m)$ at larger code sizes is therefore not settled.

The $60\times2$ strip is not the native $\ell\times m$ cell grid.
Each code has $\ell m=60$ cells.
For a cell $(i,j)$ with native periods $(2,30)$, the physical row is $r=2j+i$.
The $(30,2)$ code uses $r=2i+j$, and the two cyclic $(1,60)$ codes use $r=j$.
In the data register, the two data qubits of each cell occupy the two transverse sites; in the ancilla register, the cell's $X$ and $Z$ ancillas occupy the corresponding two sites.
A monomial shifts cells by a common row displacement until one of its coordinates wraps around, as shown in Appendix~\ref{app:bb120-movement-optimality}.
Relabeling leaves the code and CNOT sequence unchanged but changes which qubits are geometrically adjacent, so we optimize the schedules directly on the strip (Table~\ref{tab:bb120-strip-moves}).
Because all seven codes have $60$ cells, they fit the same footprint.
The relabeling preserves the required cell translations, so the strip does not introduce new translation requirements.

As a concrete example, we use the seven selected $n=120$ BB codes and the $60\times2$ strip described above.
This is an illustrative choice, not a hardware requirement or an established optimum.
For this example we also use $60\times2$ storage and readout registers, giving a $60\times6$ device grid; the storage and readout shapes are not otherwise constrained.
Table~\ref{tab:bb120-strip-moves} reports the estimated transport time and the number of moves on the same route for each circuit in Table~\ref{tab:bb120-circuits}.
We minimize the transport time of a periodic round over routes in which each ancilla family occupies a full column at every movement endpoint.
The layout and gate order are fixed.
For each of the seven codes, a depth-$(w+1)$ syndrome-extraction round can be routed on the strip in at most $4w+2$ moves with two crossed AODs or $2w+2$ moves with four (Appendix~\ref{app:bb120-movement-optimality}).
These upper bounds depend only on the check weight $w$.

\begin{table}[tb]
  \centering
  \footnotesize
  \begin{tabular*}{\columnwidth}{@{\extracolsep{\fill}}lccrrrr@{}}
    \toprule
    Code & $w$ & $(\ell,m)$ & \multicolumn{2}{c}{Two crossed AODs}
      & \multicolumn{2}{c}{Four crossed AODs}\\
    \cmidrule(lr){4-5}\cmidrule(lr){6-7}
    & & & Moves & $T_{\mathrm{move}}$ (ms)
      & Moves & $T_{\mathrm{move}}$ (ms)\\
    \midrule
    $[[120,8,12]]$  & 6  & $(1,60)$ & 16 & 8.70  & 10 & 5.40\\
    $[[120,8,13]]$  & 7  & $(1,60)$ & 18 & 8.79  & 13 & 6.34\\
    $[[120,18,12]]$ & 8  & $(2,30)$ & 22 & 11.62 & 16 & 7.32\\
    $[[120,16,13]]$ & 9  & $(30,2)$ & 26 & 12.70 & 18 & 8.44\\
    $[[120,18,14]]$ & 10 & $(2,30)$ & 30 & 15.68 & 20 & 9.67\\
    $[[120,24,12]]$ & 11 & $(2,30)$ & 30 & 16.09 & 24 & 10.98\\
    $[[120,22,14]]$ & 12 & $(2,30)$ & 35 & 17.76 & 25 & 11.60\\
    \bottomrule
  \end{tabular*}
  \caption{Time-optimized routing per periodic syndrome round on the $60\times2$ strip.
  Each pair of columns gives the move count and transport time on the route that minimizes $T_{\mathrm{move}}$ within the searched configurations.
  Timing includes flights and trap transfers from deployment out of the readout zone through return to it.}
  \label{tab:bb120-strip-moves}
\end{table}

Our transport-time estimates follow earlier modeling of reconfigurable atom arrays~\cite{xu2024constant,zhao2026ultrahigh}.
We use the parameter choices adopted in Ref.~\cite{lu2026cornucopia}, motivated by coherent-transport experiments~\cite{Bluvstein2022Transport}: a lattice spacing of $12\,\mu\mathrm{m}$, a maximum acceleration magnitude of $0.0055\,\mu\mathrm{m}/\mu\mathrm{s}^{2}$, and $50\,\mu\mathrm{s}$ for each trap pickup or release.
We assume straight rest-to-rest translations, with symmetric acceleration and deceleration at the total acceleration limit.
Each array's flight time is calculated from its Euclidean displacement; arrays move concurrently, and the slowest flight sets the step duration.
Here, $T_{\mathrm{move}}$ includes only flight and trap transfers, with no additional cooling, settling, or detours.
For context, Ref.~\cite{lu2026cornucopia} quotes approximately $1\,\mu\mathrm{s}$ for a CNOT layer, including single-qubit operations, and $500\,\mu\mathrm{s}$ for parallel ancilla readout.
These contributions are excluded from the table, as are reset and reloading.

These estimates are movement-only.
They do not model transport-induced errors, motional heating, or atom loss, and they are not included in the circuit-level LER simulations, which assume noiseless idles.
Reference~\cite{bluvstein2026architecture} reports roughly $1\%$ loss from atom movement in a comparable architecture, so these effects would need to be controlled before the times here can be read as a hardware-level reliability estimate.
The numbers also assume ideal rest-to-rest motion with no speed cap, and they exclude cooling, settling, and reloading.
We have not yet compared memories at the same logical-qubit count, storage duration, and failure target; Table~\ref{tab:bb120-strip-moves} reports movement costs per round and does not establish a reliability advantage.

For comparison, the $[[252,130,6]]$ Cornucopia code uses 12 sequential layers of transversal CNOT gates per syndrome round and has a reported routing time of $10.41\,\mathrm{ms}$ with four crossed AODs~\cite{lu2026cornucopia}.
Our BB circuits use 7--13 entangling layers per round, with time-optimized four-AOD routing times ranging from $5.40$ to $11.60\,\mathrm{ms}$.
The two models use comparable numbers of AODs but group the moving atoms differently. Cornucopia uses two crossed AODs per cyclic shift to move the bulk and wraparound together, so four AODs support two shifts. Our model uses one AOD per array, so four arrays can move independently.
The timing comparison concerns transport alone.
The architectures also differ: our layout separates storage, entangling, and measurement regions, keeps data fixed during syndrome extraction, and includes ancilla deployment and transport to measurement.
Cornucopia rearranges both data and check blocks between entangling layers.
Its timing model assumes that readout overlaps with loading fresh check qubits and does not separately budget transport to a dedicated measurement region~\cite{lu2026cornucopia}.
Cornucopia's reported transport time falls within the range of our four-AOD estimates, with each result based on its own layout and ancilla schedule.

The $[[150,30,10]]$ Mitten code provides another reference point, with reported syndrome-extraction times of $8.83\,\mathrm{ms}$ using two crossed AOD pairs and $5.49\,\mathrm{ms}$ using four~\cite[Table~11]{bhardwaj2026}.
The four-AOD estimate pipelines successive syndrome-extraction rounds: the quoted $5.49\,\mathrm{ms}$ is the interval between successive rounds in that pipeline, rather than the duration of one isolated round~\cite[Appendix~J.A.2]{bhardwaj2026}.
Our $T_{\mathrm{move}}$ sums the movement steps within each periodic round without overlap between rounds.
The comparison therefore involves different scheduling assumptions, which must be accounted for when assessing the transport costs.

\subsection{Prospects for other hardware platforms}
\label{sec:other-platforms}

We have identified BB codes with narrow native layouts only one or two cells wide.
These codes may be suited to quasi-one-dimensional silicon spin-qubit architectures, where shuttling enables interactions between non-neighboring qubits.
In particular, the $60\times2$ strip matches the geometry of two-row silicon shuttling arrays proposed for quantum error correction~\cite{siegel2024shuttling}.
Neutral atoms and spin qubits can both move qubits during computation, making them natural platforms for exploiting the translation structure of BB codes.
Superconducting circuits have fixed connectivity and would require a different, SWAP-based routing analysis; trapped ions offer different connectivity and shuttling constraints.
A quantitative comparison across these platforms is beyond the scope of this work, but the strip geometry suggests that shuttling architectures are a natural next target.
\space
\section{Discussion and outlook}

We searched for BB codes with check weights from 6 to 14 and verified their distances using translation symmetry.
Several constructions improve both logical capacity and distance over selected benchmarks at the same check weight, using no more data qubits.
We perform circuit-level simulation for seven $n=120$ codes with different weights. At a physical error rate of $0.3\%$, the weight-8 code gave the largest estimated reduction in data-qubit overhead relative to the surface code.
We estimate that 18 rotated surface-code patches would need about $4{,}000$ to $5{,}000$ data qubits to match its normalized logical error rate (Table~\ref{tab:surface_code_resources}).

An open question is whether the observed gains persist at larger code sizes.
For the codes in Fig.~\ref{fig:comparison}, the rate--distance score $S=kd^2/n$ grows approximately linearly with $n$ at fixed check weight $w$, and the fitted slope grows approximately linearly with $w$.
A search over a common set of sizes chosen in advance could test both trends by reporting the best score found for every size and weight.
The Tanner-graph covering construction of Ref.~\cite{symons2025covers} offers another way to study this dependence. Starting from one of our higher-weight codes, it would let us track $k$ and $d$ separately as the code grows at fixed check weight.

The weight-8 and weight-10 codes illustrate why the measurement circuit matters. Both encode 18 logical qubits, with code distances 12 and 14, respectively. Their syndrome-extraction circuits both have distance 10 (Table~\ref{tab:bb120-circuits}), and the weight-10 code had the higher normalized logical error rate at all four physical error rates tested.
The seven codes had similar block logical error rates when their data qubits accumulated comparable two-qubit gate noise per round (Fig.~\ref{fig:scaling_120_bb_codes}). This suggests that the additional gates needed to measure heavier checks account for much of the observed increase in logical error rate.

Decoding introduces a further limitation. At $p=0.5\%$, most failures for weights 10 through 12 occurred when the decoder failed to converge. For the $[[144,12,12]]$ gross code, exact tensor-network contraction gives a maximum-likelihood decoder for independent bit flips and perfect syndrome measurements~\cite{xu2026steiner}. Extending this calculation to the weight-8 and weight-10 codes would show how closely a practical decoder approaches the optimal logical error rate under the same assumptions.

On neutral-atom hardware, the cost of syndrome extraction also depends on atom transport.
For our strip layouts, the upper bound on the number of collective moves per round grows linearly with check weight (Sec.~\ref{sec:routing-and-resources}). The duration of each move depends on how far the atoms travel.
For Cornucopia codes, the layout and measurement schedule were designed together to allow many atoms to move in parallel~\cite{lu2026cornucopia}.
A comparison of BB, Cornucopia, and surface-code memories that includes round duration, transport errors, and decoding time could determine how many data and ancilla qubits each needs at fixed logical capacity, storage time, and target failure probability.
\space
\section*{Acknowledgments}
We thank Boren Gu, Shouzhen Gu, Yingfei Gu, Andy Zeyi Liu, Di Luo, Chenshuo Ma, Lily Wang, Yifei Wang, and Zongyuan Wang for helpful discussions.

Y.-A. C. is supported by the National Natural Science Foundation of China
(Grant No.~12474491) and the Fundamental Research Funds for the Central Universities, Peking University.

\section*{Data and code availability}
Appendix~\ref{app:constructions} specifies the code construction for each point in Fig.~\ref{fig:comparison}(a).
\space
\onecolumngrid
\clearpage
\appendix
\addtocontents{toc}{\protect\appendixtocsectionsonly}
\section{Explicit code constructions}
\label{app:constructions}
\label{app:figure1registry}
\label{app:selection}

{
Table~\ref{tab:figure1registry} gives one construction for each of the 183 fitted coordinates in Fig.~\ref{fig:comparison}(a), including 23 at check weight 14. The same coordinates enter the fits in Fig.~\ref{fig:comparison}(b) and (c). The table also retains three benchmarks outside the fit. W13-20a is the preceding weight-13 $[[360,56,30]]$ construction with $S=140$. W14-22 attains the certified 320-qubit maximum and scores $S=137.20$, within $0.03$ score units of the fitted line. W14-24a is the $[[360,64,30]]$ benchmark. Within each check weight, the numbered rows follow increasing $n$.
\par}

\subsection{From a table row to stabilizer generators}
{
A row specifies two support sets, $\mathcal F$ and $\mathcal G$, on a finite cell group. The period tuple $(\ell,m,s)$ fixes the group and the corresponding polynomial relations,
\begin{equation}
 \Gamma=\mathbb Z^2/\langle(\ell,s),(0,m)\rangle,
 \qquad x^\ell y^s=1,\qquad y^m=1,\qquad N=\ell m=n/2.
 \label{eq:registrytorus}
\end{equation}
For $s=0$ the cell group is $C_\ell\times C_m$. A nonzero $s$ shifts the second coordinate when the first coordinate wraps. To reduce an exponent pair $(u,v)$, write $u=t\ell+i$ with $0\leq i<\ell$ and set $j=(v-ts)\bmod m$. This convention uses the signed twist printed in the table. When either period is 1, the group is cyclic.

The integer $q=im+j$ labels the cell $a(q)=(i,j)$, where $0\leq i<\ell$ and $0\leq j<m$. A data qubit in block $h\in\{0,1\}$ at that cell has index $hN+q$. The two support sets therefore define the binary polynomials
\begin{equation}
 f(x,y)=\sum_{q\in\mathcal F}x^{\lfloor q/m\rfloor}y^{q\bmod m},
 \qquad
 g(x,y)=\sum_{q\in\mathcal G}x^{\lfloor q/m\rfloor}y^{q\bmod m}.
 \label{eq:registrypolynomials}
\end{equation}
The supports are already reduced using Eq.~\eqref{eq:registrytorus}. Each term contributes once, and the defining check weight is $w=|\mathcal F|+|\mathcal G|$.

At cell $t$, the $X$ check uses translated copies of the two supports. The $Z$ check exchanges the supports and inverts their cell coordinates before translating. The generators are
\begin{equation}
 \begin{aligned}
 S_X(t)&=\prod_{q\in\mathcal F}X_{0,t+a(q)}\prod_{q\in\mathcal G}X_{1,t+a(q)},\\
 S_Z(t)&=\prod_{q\in\mathcal G}Z_{0,t-a(q)}\prod_{q\in\mathcal F}Z_{1,t-a(q)}.
 \end{aligned}
 \label{eq:registrystabilizers}
\end{equation}
The generators have eigenvalue $+1$ on the code space. With $(T_a)_{t,r}=1$ for $r=t+a$ and zero otherwise, the polynomial matrices are $F=\sum_{q\in\mathcal F}T_{a(q)}$ and $G=\sum_{q\in\mathcal G}T_{a(q)}$. Translating over all $N$ cells gives $H_X=(F\mid G)$ and $H_Z=(G^T\mid F^T)$. Their ranks determine $k$ through Eq.~\eqref{eq:bbrankdimension}.

For example, W14-02 uses $(\ell,m,s)=(3,15,0)$, with $\mathcal F=\{0,1,6,29,30,32,34\}$ and $\mathcal G=\{0,1,7,17,37,39,43\}$. Here $q=29$ represents $(1,14)$ and contributes $xy^{14}$ to $f$. The two polynomials are
\begin{equation}
 \begin{aligned}
 f&=1+y+y^6+xy^{14}+x^2(1+y^2+y^4),\\
 g&=1+y+y^7+xy^2+x^2(y^7+y^9+y^{13}),
 \end{aligned}
\end{equation}
with $x^3=y^{15}=1$. Equation~\eqref{eq:registrystabilizers} gives two rank-31 check matrices, so $k=90-31-31=28$. The distance is 10, yielding the weight-14 $[[90,28,10]]$ code.
\par}

\subsection{Distance and support parity}
{
The two odd supports of W14-02 allow the exact search to skip odd weights.

\begin{theorem}[Even distance]
\label{thm:evendistance}
Consider a binary BB code as in Eq.~\eqref{eq:checks}, on a finite abelian cell group and with $k>0$. If the reduced supports $\mathcal F$ and $\mathcal G$ both have odd cardinality, then every vector in $\ker H_X$ and $\ker H_Z$ has even Hamming weight. Consequently, $d_X$, $d_Z$, and $d$ are even.
\end{theorem}

\noindent\emph{Proof.}
Each translation matrix is a permutation matrix. The odd support sizes give odd row and column sums for $F$ and $G$. Writing $\mathbf1_N$ for the all-ones column vector gives
\begin{equation}
 \mathbf1_N^T H_X=\mathbf1_{2N}^T,\qquad
 \mathbf1_N^T H_Z=\mathbf1_{2N}^T.
 \label{eq:evenkernel}
\end{equation}
Thus $H_Xz=0$ implies $\mathbf1_{2N}^Tz=0$ over $\mathbb F_2$, so $\wt(z)$ is even. The argument for $\ker H_Z$ follows from the second identity.\hfill$\square$

Every distance in Table~\ref{tab:figure1registry} is exact. Appendix~\ref{app:distanceverification} describes how a logical operator at the stated weight and an exclusion of all smaller logical operators establish a distance. The accompanying verification files document the witnesses and proofs. The matrix reconstruction script checks the ranks, commutation, check weights, and sector exchange for all 396 registered constructions. The weight-6 rows use the first listed construction at each selected length in Tables~I--IV of Ref.~\cite{liang2025twisted}. We verify the exact distances of W6-14, W6-15, and W6-17 in this work.
\par}

\begingroup\small
\newcommand{\registryID}[2]{{#1}}
\newcommand{\retainedRegistryID}[2]{{#1}}
\newcommand{\scoremax}{\(\star\)\,}
\setlength{\tabcolsep}{2.6pt}
\setlength{\LTcapwidth}{\textwidth}
\renewcommand{\arraystretch}{1.12}
\begin{longtable}{@{}lcp{3.65cm}p{3.65cm}cr@{}}
\caption{
Constructions for the 183 fitted coordinates in Fig.~\ref{fig:comparison}(a) and three additional benchmarks W13-20a, W14-22, and W14-24a. For each construction, Eqs.~\eqref{eq:registrytorus}--\eqref{eq:registrystabilizers} give the stabilizer generators from the two support sets and the period tuple. The score $S=kd^2/n$ is rounded to two decimals. A star ($\star$) marks a proven maximum at fixed $n$ and $w$ in the binary two-block BB family on abelian cell groups with at most two generators.}\label{tab:figure1registry}\\
\toprule ID&$[[n,k,d]]$&$\mathcal F$&$\mathcal G$&$(\ell,m,s)$&$S$\\\midrule\endfirsthead
\multicolumn{6}{l}{\tablename~\thetable\ continued: {code constructions} (\(\star\) denotes a proven maximum at fixed $n,w$)}\\
\toprule ID&$[[n,k,d]]$&$\mathcal F$&$\mathcal G$&$(\ell,m,s)$&$S$\\\midrule\endhead
\midrule\multicolumn{6}{r}{Continued on next page}\\\endfoot
\bottomrule\endlastfoot
\multicolumn{6}{l}{\textbf{Check weight 6 (17 coordinates)}}\\*
\registryID{W6-01}{F001} & $[[90,8,10]]$ & $\{0,\allowbreak 15,\allowbreak 36\}$ & $\{0,\allowbreak 1,\allowbreak 5\}$ & $(3,15,-6)$ & \scoremax 8.89 \\
\registryID{W6-02}{F002} & $[[98,6,12]]$ & $\{0,\allowbreak 7,\allowbreak 44\}$ & $\{0,\allowbreak 1,\allowbreak 41\}$ & $(7,7,0)$ & \scoremax 8.82 \\
\registryID{W6-03}{F003} & $[[120,8,12]]$ & $\{0,\allowbreak 10,\allowbreak 45\}$ & $\{0,\allowbreak 1,\allowbreak 12\}$ & $(6,10,4)$ & \scoremax 9.60 \\
\registryID{W6-04}{F004} & $[[126,12,10]]$ & $\{0,\allowbreak 9,\allowbreak 55\}$ & $\{0,\allowbreak 1,\allowbreak 17\}$ & $(7,9,3)$ & \scoremax 9.52 \\
\registryID{W6-05}{F005} & $[[144,12,12]]$ & $\{0,\allowbreak 12,\allowbreak 69\}$ & $\{0,\allowbreak 1,\allowbreak 47\}$ & $(6,12,0)$ & \scoremax 12.00 \\
\registryID{W6-06}{Liang-154-1} & $[[154,6,16]]$ & $\{0,\allowbreak 18,\allowbreak 61\}$ & $\{0,\allowbreak 1,\allowbreak 73\}$ & $(1,77,16)$ & \scoremax 9.97 \\
\registryID{W6-07}{F006} & $[[180,8,16]]$ & $\{0,\allowbreak 15,\allowbreak 78\}$ & $\{0,\allowbreak 1,\allowbreak 59\}$ & $(6,15,6)$ & \scoremax 11.38 \\
\registryID{W6-08}{F007} & $[[210,10,16]]$ & $\{0,\allowbreak 21,\allowbreak 54\}$ & $\{0,\allowbreak 1,\allowbreak 51\}$ & $(5,21,10)$ & \scoremax 12.19 \\
\registryID{W6-09}{Liang-216-1} & $[[216,8,18]]$ & $\{0,\allowbreak 11,\allowbreak 54\}$ & $\{0,\allowbreak 1,\allowbreak 67\}$ & $(2,54,16)$ & \scoremax 12.00 \\
\registryID{W6-10}{F008} & $[[248,10,18]]$ & $\{0,\allowbreak 26,\allowbreak 62\}$ & $\{0,\allowbreak 1,\allowbreak 110\}$ & $(2,62,25)$ & \scoremax 13.06 \\
\registryID{W6-11}{F009} & $[[254,14,16]]$ & $\{0,\allowbreak 22,\allowbreak 102\}$ & $\{0,\allowbreak 1,\allowbreak 121\}$ & $(1,127,25)$ & \scoremax 14.11 \\
\registryID{W6-12}{Liang-288-1} & $[[288,12,18]]$ & $\{0,\allowbreak 12,\allowbreak 141\}$ & $\{0,\allowbreak 1,\allowbreak 47\}$ & $(12,12,0)$ & \scoremax 13.50 \\
\registryID{W6-13}{Liang-294-1} & $[[294,10,20]]$ & $\{0,\allowbreak 21,\allowbreak 92\}$ & $\{0,\allowbreak 1,\allowbreak 39\}$ & $(7,21,7)$ & \scoremax 13.61 \\
\registryID{W6-14}{Liang-310-1} & $[[310,10,22]]$ & $\{0,\allowbreak 31,\allowbreak 95\}$ & $\{0,\allowbreak 1,\allowbreak 46\}$ & $(5,31,11)$ & \scoremax 15.61 \\
\registryID{W6-15}{Liang-336-1} & $[[336,10,22]]$ & $\{0,\allowbreak 74,\allowbreak 84\}$ & $\{0,\allowbreak 1,\allowbreak 118\}$ & $(2,84,37)$ & \scoremax 14.40 \\
\registryID{W6-16}{Liang-340-1} & $[[340,16,18]]$ & $\{0,\allowbreak 30,\allowbreak 34\}$ & $\{0,\allowbreak 1,\allowbreak 136\}$ & $(5,34,-7)$ & \scoremax 15.25 \\
\registryID{W6-17}{Liang-360-1} & $[[360,12,24]]$ & $\{0,\allowbreak 30,\allowbreak 159\}$ & $\{0,\allowbreak 1,\allowbreak 119\}$ & $(6,30,6)$ & \scoremax 19.20 \\
\midrule
\multicolumn{6}{l}{\textbf{Check weight 7 (15 coordinates)}}\\*
\registryID{W7-01}{F010} & $[[90,12,9]]$ & $\{0,\allowbreak 1,\allowbreak 15\}$ & $\{0,\allowbreak 20,\allowbreak 28,\allowbreak 30\}$ & $(3,15,6)$ & \scoremax 10.80 \\
\registryID{W7-02}{F011} & $[[120,16,10]]$ & $\{0,\allowbreak 10,\allowbreak 45\}$ & $\{0,\allowbreak 9,\allowbreak 17,\allowbreak 50\}$ & $(6,10,4)$ & \scoremax 13.33 \\
\registryID{W7-03}{F012} & $[[124,10,13]]$ & $\{0,\allowbreak 30,\allowbreak 31\}$ & $\{0,\allowbreak 13,\allowbreak 34,\allowbreak 61\}$ & $(2,31,9)$ & \scoremax 13.63 \\
\registryID{W7-04}{F013} & $[[126,12,12]]$ & $\{0,\allowbreak 9,\allowbreak 54\}$ & $\{0,\allowbreak 18,\allowbreak 21,\allowbreak 26\}$ & $(7,9,2)$ & \scoremax 13.71 \\
\registryID{W7-05}{F014} & $[[168,14,14]]$ & $\{0,\allowbreak 1,\allowbreak 47\}$ & $\{0,\allowbreak 2,\allowbreak 15,\allowbreak 74\}$ & $(2,42,0)$ & \scoremax 16.33 \\
\registryID{W7-06}{F015} & $[[180,16,14]]$ & $\{0,\allowbreak 2,\allowbreak 34\}$ & $\{0,\allowbreak 6,\allowbreak 39,\allowbreak 81\}$ & $(3,30,0)$ & \scoremax 17.42 \\
\registryID{W7-07}{F016} & $[[192,12,17]]$ & $\{0,\allowbreak 1,\allowbreak 12\}$ & $\{0,\allowbreak 20,\allowbreak 24,\allowbreak 75\}$ & $(8,12,8)$ & \scoremax 18.06 \\
\registryID{W7-08}{F017} & $[[210,12,18]]$ & $\{0,\allowbreak 3,\allowbreak 15\}$ & $\{0,\allowbreak 1,\allowbreak 50,\allowbreak 66\}$ & $(1,105,0)$ & \scoremax 18.51 \\
\registryID{W7-09}{F018} & $[[224,18,16]]$ & $\{0,\allowbreak 1,\allowbreak 31\}$ & $\{0,\allowbreak 3,\allowbreak 21,\allowbreak 45\}$ & $(4,28,0)$ & \scoremax 20.57 \\
\registryID{W7-10}{F019} & $[[240,16,18]]$ & $\{0,\allowbreak 1,\allowbreak 64\}$ & $\{0,\allowbreak 5,\allowbreak 103,\allowbreak 114\}$ & $(2,60,0)$ & \scoremax 21.60 \\
\registryID{W7-11}{F020} & $[[254,14,21]]$ & $\{0,\allowbreak 1,\allowbreak 7\}$ & $\{0,\allowbreak 16,\allowbreak 61,\allowbreak 101\}$ & $(1,127,0)$ & \scoremax 24.31 \\
\registryID{W7-12}{W7-270-16-20} & $[[270,16,20]]$ & $\{0,\allowbreak 14,\allowbreak 68,\allowbreak 100\}$ & $\{0,\allowbreak 6,\allowbreak 48\}$ & $(3,45,0)$ & \scoremax 23.70 \\
\registryID{W7-13}{W7-294-16-21} & $[[294,16,21]]$ & $\{0,\allowbreak 34,\allowbreak 64,\allowbreak 72\}$ & $\{0,\allowbreak 2,\allowbreak 22\}$ & $(7,21,0)$ & \scoremax 24.00 \\
\registryID{W7-14}{W7-340-16-24} & $[[340,16,24]]$ & $\{0,\allowbreak 10,\allowbreak 50,\allowbreak 97\}$ & $\{0,\allowbreak 1,\allowbreak 16\}$ & $(1,170,0)$ & \scoremax 27.11 \\
\registryID{W7-15}{W7-360-24-21} & $[[360,24,21]]$ & $\{0,\allowbreak 56,\allowbreak 89,\allowbreak 104\}$ & $\{0,\allowbreak 9,\allowbreak 32\}$ & $(6,30,0)$ & \scoremax 29.40 \\
\midrule
\multicolumn{6}{l}{\textbf{Check weight 8 (13 coordinates)}}\\*
\registryID{W8-01}{F022} & $[[84,14,10]]$ & $\{0,\allowbreak 2,\allowbreak 10\}$ & $\{0,\allowbreak 2,\allowbreak 13,\allowbreak 16,\allowbreak 25\}$ & $(1,42,0)$ & \scoremax 16.67 \\
\registryID{W8-02}{F024} & $[[120,18,12]]$ & $\{0,\allowbreak 1,\allowbreak 3,\allowbreak 35\}$ & $\{0,\allowbreak 4,\allowbreak 13,\allowbreak 53\}$ & $(2,30,0)$ & \scoremax 21.60 \\
\registryID{W8-03}{F025} & $[[146,18,14]]$ & $\{0,\allowbreak 1,\allowbreak 9\}$ & $\{0,\allowbreak 2,\allowbreak 23,\allowbreak 56,\allowbreak 68\}$ & $(73,1,0)$ & \scoremax 24.16 \\
\registryID{W8-04}{F026} & $[[170,18,16]]$ & $\{0,\allowbreak 1,\allowbreak 5,\allowbreak 20\}$ & $\{0,\allowbreak 52,\allowbreak 58,\allowbreak 75\}$ & $(17,5,4)$ & \scoremax 27.11 \\
\registryID{W8-05}{W8-186-20-16} & $[[186,20,16]]$ & $\{0,\allowbreak 3,\allowbreak 36\}$ & $\{0,\allowbreak 19,\allowbreak 23,\allowbreak 39,\allowbreak 44\}$ & $(1,93,0)$ & \scoremax 27.53 \\
\registryID{W8-06}{F027} & $[[204,22,17]]$ & $\{0,\allowbreak 1,\allowbreak 6,\allowbreak 22\}$ & $\{0,\allowbreak 13,\allowbreak 31,\allowbreak 78\}$ & $(1,102,0)$ & \scoremax 31.17 \\
\registryID{W8-07}{F028} & $[[224,24,18]]$ & $\{0,\allowbreak 1,\allowbreak 6,\allowbreak 32\}$ & $\{0,\allowbreak 3,\allowbreak 46,\allowbreak 93\}$ & $(4,28,0)$ & \scoremax 34.71 \\
\registryID{W8-08}{F029} & $[[240,22,20]]$ & $\{0,\allowbreak 1,\allowbreak 62,\allowbreak 85\}$ & $\{0,\allowbreak 11,\allowbreak 64,\allowbreak 111\}$ & $(2,60,0)$ & \scoremax 36.67 \\
\registryID{W8-09}{W8-288-20-24} & $[[288,20,24]]$ & $\{0,\allowbreak 4,\allowbreak 9,\allowbreak 73\}$ & $\{0,\allowbreak 21,\allowbreak 49,\allowbreak 112\}$ & $(2,72,0)$ & \scoremax 40.00 \\
\registryID{W8-10}{W8-306-22-24} & $[[306,22,24]]$ & $\{0,\allowbreak 1,\allowbreak 6,\allowbreak 22\}$ & $\{0,\allowbreak 24,\allowbreak 55,\allowbreak 88\}$ & $(1,153,0)$ & \scoremax 41.41 \\
\registryID{W8-11}{W8-336-22-26} & $[[336,22,26]]$ & $\{0,\allowbreak 1,\allowbreak 45,\allowbreak 92\}$ & $\{0,\allowbreak 4,\allowbreak 19,\allowbreak 119\}$ & $(1,168,0)$ & \scoremax 44.26 \\
\registryID{W8-12}{W8-356-26-25} & $[[356,26,25]]$ & $\{0,\allowbreak 1,\allowbreak 3,\allowbreak 80\}$ & $\{0,\allowbreak 17,\allowbreak 56,\allowbreak 131\}$ & $(1,178,0)$ & \scoremax 45.65 \\
\registryID{W8-13}{W8-360-20-30} & $[[360,20,30]]$ & $\{0,\allowbreak 3,\allowbreak 28,\allowbreak 92\}$ & $\{0,\allowbreak 11,\allowbreak 48,\allowbreak 130\}$ & $(2,90,0)$ & \scoremax 50.00 \\
\midrule
\multicolumn{6}{l}{\textbf{Check weight 9 (21 coordinates)}}\\*
\registryID{W9-01}{F030} & $[[90,16,10]]$ & $\{0,\allowbreak 1,\allowbreak 24,\allowbreak 29\}$ & $\{0,\allowbreak 1,\allowbreak 12,\allowbreak 22,\allowbreak 40\}$ & $(3,15,0)$ & \scoremax 17.78 \\
\registryID{W9-02}{W9-96-12-12} & $[[96,12,12]]$ & $\{0,\allowbreak 1,\allowbreak 3,\allowbreak 13\}$ & $\{0,\allowbreak 4,\allowbreak 21,\allowbreak 24,\allowbreak 44\}$ & $(4,12,0)$ & \scoremax 18.00 \\
\registryID{W9-03}{F031} & $[[102,20,10]]$ & $\{0,\allowbreak 1,\allowbreak 6,\allowbreak 22\}$ & $\{0,\allowbreak 1,\allowbreak 13,\allowbreak 26,\allowbreak 28\}$ & $(1,51,0)$ & \scoremax 19.61 \\
\registryID{W9-04}{F032} & $[[120,16,13]]$ & $\{0,\allowbreak 13,\allowbreak 47\}$ & $\{0,\allowbreak 2,\allowbreak 6,\allowbreak 12,\allowbreak 33,\allowbreak 57\}$ & $(30,2,0)$ & \scoremax 22.53 \\
\registryID{W9-05}{F033} & $[[126,16,14]]$ & $\{0,\allowbreak 1,\allowbreak 4,\allowbreak 36\}$ & $\{0,\allowbreak 5,\allowbreak 19,\allowbreak 30,\allowbreak 42\}$ & $(1,63,0)$ & \scoremax 24.89 \\
\registryID{W9-06}{F034} & $[[146,18,15]]$ & $\{0,\allowbreak 1,\allowbreak 7,\allowbreak 25\}$ & $\{0,\allowbreak 1,\allowbreak 32,\allowbreak 34,\allowbreak 46\}$ & $(1,73,0)$ & \scoremax 27.74 \\
\registryID{W9-07}{F035} & $[[160,24,14]]$ & $\{0,\allowbreak 1,\allowbreak 6,\allowbreak 20\}$ & $\{0,\allowbreak 2,\allowbreak 9,\allowbreak 46,\allowbreak 68\}$ & $(4,20,0)$ & \scoremax 29.40 \\
\registryID{W9-08}{F036} & $[[168,24,15]]$ & $\{0,\allowbreak 1,\allowbreak 3,\allowbreak 50\}$ & $\{0,\allowbreak 7,\allowbreak 19,\allowbreak 32,\allowbreak 75\}$ & $(2,42,0)$ & \scoremax 32.14 \\
\registryID{W9-09}{F037} & $[[186,20,18]]$ & $\{0,\allowbreak 1,\allowbreak 18,\allowbreak 32\}$ & $\{0,\allowbreak 4,\allowbreak 23,\allowbreak 72,\allowbreak 77\}$ & $(1,93,0)$ & \scoremax 34.84 \\
\registryID{W9-10}{F038} & $[[204,20,19]]$ & $\{0,\allowbreak 1,\allowbreak 6,\allowbreak 22\}$ & $\{0,\allowbreak 8,\allowbreak 55,\allowbreak 67,\allowbreak 91\}$ & $(1,102,0)$ & \scoremax 35.39 \\
\registryID{W9-11}{F039} & $[[210,20,20]]$ & $\{0,\allowbreak 1,\allowbreak 40,\allowbreak 56\}$ & $\{0,\allowbreak 2,\allowbreak 84,\allowbreak 98,\allowbreak 101\}$ & $(1,105,0)$ & \scoremax 38.10 \\
\registryID{W9-12}{F040} & $[[224,18,22]]$ & $\{0,\allowbreak 9,\allowbreak 43,\allowbreak 74\}$ & $\{0,\allowbreak 6,\allowbreak 51,\allowbreak 90,\allowbreak 108\}$ & $(4,28,0)$ & \scoremax 38.89 \\
\registryID{W9-13}{F041} & $[[234,24,20]]$ & $\{0,\allowbreak 5,\allowbreak 56,\allowbreak 70\}$ & $\{0,\allowbreak 1,\allowbreak 45,\allowbreak 86,\allowbreak 105\}$ & $(1,117,0)$ & \scoremax 41.03 \\
\registryID{W9-14}{F042} & $[[248,20,23]]$ & $\{0,\allowbreak 1,\allowbreak 7,\allowbreak 85\}$ & $\{0,\allowbreak 1,\allowbreak 20,\allowbreak 64,\allowbreak 110\}$ & $(2,62,0)$ & \scoremax 42.66 \\
\registryID{W9-15}{F043} & $[[252,24,22]]$ & $\{0,\allowbreak 11,\allowbreak 92,\allowbreak 112\}$ & $\{0,\allowbreak 3,\allowbreak 36,\allowbreak 57,\allowbreak 62\}$ & $(1,126,0)$ & \scoremax 46.10 \\
\registryID{W9-16}{W9-280-22-25} & $[[280,22,25]]$ & $\{0,\allowbreak 5,\allowbreak 22,\allowbreak 72\}$ & $\{0,\allowbreak 8,\allowbreak 37,\allowbreak 46,\allowbreak 84\}$ & $(2,70,0)$ & \scoremax 49.11 \\
\registryID{W9-17}{W9-294-24-25} & $[[294,24,25]]$ & $\{0,\allowbreak 1,\allowbreak 62,\allowbreak 63\}$ & $\{0,\allowbreak 8,\allowbreak 27,\allowbreak 44,\allowbreak 56\}$ & $(7,21,0)$ & \scoremax 51.02 \\
\registryID{W9-18}{W9-300-24-26} & $[[300,24,26]]$ & $\{0,\allowbreak 47,\allowbreak 118,\allowbreak 132\}$ & $\{0,\allowbreak 16,\allowbreak 3,\allowbreak 55,\allowbreak 75\}$ & $(5,30,0)$ & \scoremax 54.08 \\
\registryID{W9-19}{W9-320-24-27-A} & $[[320,24,27]]$ & $\{0,\allowbreak 5,\allowbreak 6,\allowbreak 41\}$ & $\{0,\allowbreak 9,\allowbreak 27,\allowbreak 113,\allowbreak 126\}$ & $(4,40,0)$ & \scoremax 54.68 \\
\registryID{W9-20}{W9-336-28-28} & $[[336,28,28]]$ & $\{0,\allowbreak 1,\allowbreak 6,\allowbreak 109\}$ & $\{0,\allowbreak 8,\allowbreak 27,\allowbreak 45,\allowbreak 160\}$ & $(2,84,0)$ & \scoremax 65.33 \\
\registryID{W9-21}{W9-360-28-29} & $[[360,28,29]]$ & $\{0,\allowbreak 4,\allowbreak 39,\allowbreak 61\}$ & $\{0,\allowbreak 5,\allowbreak 115,\allowbreak 156,\allowbreak 174\}$ & $(6,30,0)$ & \scoremax 65.41 \\
\midrule
\multicolumn{6}{l}{\textbf{Check weight 10 (20 coordinates)}}\\*
\registryID{W10-01}{W10-84-12-12} & $[[84,12,12]]$ & $\{0,\allowbreak 6,\allowbreak 32\}$ & $\{0,\allowbreak 1,\allowbreak 2,\allowbreak 4,\allowbreak 8,\allowbreak 21,\allowbreak 33\}$ & $(1,42,0)$ & \scoremax 20.57 \\
\registryID{W10-02}{F044} & $[[90,20,10]]$ & $\{0,\allowbreak 1,\allowbreak 3,\allowbreak 10,\allowbreak 15\}$ & $\{0,\allowbreak 1,\allowbreak 19,\allowbreak 21,\allowbreak 24\}$ & $(1,45,0)$ & \scoremax 22.22 \\
\registryID{W10-03}{F045} & $[[96,16,12]]$ & $\{0,\allowbreak 1,\allowbreak 6,\allowbreak 18,\allowbreak 32\}$ & $\{0,\allowbreak 1,\allowbreak 12,\allowbreak 20,\allowbreak 33\}$ & $(4,12,0)$ & \scoremax 24.00 \\
\registryID{W10-04}{F046} & $[[108,20,12]]$ & $\{0,\allowbreak 1,\allowbreak 7,\allowbreak 30,\allowbreak 46\}$ & $\{0,\allowbreak 3,\allowbreak 7,\allowbreak 18,\allowbreak 40\}$ & $(3,18,0)$ & \scoremax 26.67 \\
\registryID{W10-05}{F047} & $[[112,22,12]]$ & $\{0,\allowbreak 15,\allowbreak 33,\allowbreak 44\}$ & $\{0,\allowbreak 1,\allowbreak 12,\allowbreak 24,\allowbreak 32,\allowbreak 49\}$ & $(4,14,0)$ & \scoremax 28.29 \\
\registryID{W10-06}{F048} & $[[120,18,14]]$ & $\{0,\allowbreak 1,\allowbreak 3,\allowbreak 35\}$ & $\{0,\allowbreak 1,\allowbreak 12,\allowbreak 26,\allowbreak 35,\allowbreak 43\}$ & $(2,30,0)$ & \scoremax 29.40 \\
\registryID{W10-07}{F049} & $[[128,20,14]]$ & $\{0,\allowbreak 1,\allowbreak 3,\allowbreak 18\}$ & $\{0,\allowbreak 1,\allowbreak 23,\allowbreak 28,\allowbreak 51,\allowbreak 61\}$ & $(4,16,0)$ & \scoremax 30.62 \\
\registryID{W10-08}{F050} & $[[160,32,14]]$ & $\{0,\allowbreak 1,\allowbreak 7,\allowbreak 29,\allowbreak 43\}$ & $\{0,\allowbreak 2,\allowbreak 21,\allowbreak 53,\allowbreak 69\}$ & $(4,20,0)$ & \scoremax 39.20 \\
\registryID{W10-09}{W10-168-26-16-E} & $[[168,26,16]]$ & $\{0,\allowbreak 1,\allowbreak 3,\allowbreak 50\}$ & $\{0,\allowbreak 5,\allowbreak 14,\allowbreak 24,\allowbreak 46,\allowbreak 72\}$ & $(2,42,0)$ & \scoremax 39.62 \\
\registryID{W10-10}{F052} & $[[180,24,18]]$ & $\{0,\allowbreak 1,\allowbreak 20,\allowbreak 60,\allowbreak 87\}$ & $\{0,\allowbreak 5,\allowbreak 22,\allowbreak 45,\allowbreak 54\}$ & $(3,30,0)$ & \scoremax 43.20 \\
\registryID{W10-11}{F053} & $[[204,24,20]]$ & $\{0,\allowbreak 1,\allowbreak 31,\allowbreak 56,\allowbreak 70\}$ & $\{0,\allowbreak 2,\allowbreak 59,\allowbreak 83,\allowbreak 94\}$ & $(1,102,0)$ & \scoremax 47.06 \\
\registryID{W10-12}{W10-224-30-20-E} & $[[224,30,20]]$ & $\{0,\allowbreak 11,\allowbreak 30,\allowbreak 99\}$ & $\{0,\allowbreak 1,\allowbreak 3,\allowbreak 13,\allowbreak 28,\allowbreak 105\}$ & $(4,28,0)$ & \scoremax 53.57 \\
\registryID{W10-13}{W10-240-28-22} & $[[240,28,22]]$ & $\{0,\allowbreak 6,\allowbreak 108,\allowbreak 118\}$ & $\{0,\allowbreak 2,\allowbreak 7,\allowbreak 39,\allowbreak 54,\allowbreak 61\}$ & $(2,60,0)$ & \scoremax 56.47 \\
\registryID{W10-14}{W10-248-26-24-A} & $[[248,26,24]]$ & $\{0,\allowbreak 9,\allowbreak 81,\allowbreak 96\}$ & $\{0,\allowbreak 1,\allowbreak 4,\allowbreak 20,\allowbreak 71,\allowbreak 78\}$ & $(2,62,0)$ & \scoremax 60.39 \\
\registryID{W10-15}{F055} & $[[254,28,24]]$ & $\{0,\allowbreak 9,\allowbreak 27,\allowbreak 44,\allowbreak 87\}$ & $\{0,\allowbreak 1,\allowbreak 15,\allowbreak 88,\allowbreak 120\}$ & $(1,127,0)$ & \scoremax 63.50 \\
\registryID{W10-16}{W10-280-28-26} & $[[280,28,26]]$ & $\{0,\allowbreak 2,\allowbreak 23,\allowbreak 71,\allowbreak 89\}$ & $\{0,\allowbreak 7,\allowbreak 31,\allowbreak 43,\allowbreak 109\}$ & $(2,70,0)$ & \scoremax 67.60 \\
\registryID{W10-17}{W10-288-36-24} & $[[288,36,24]]$ & $\{0,\allowbreak 1,\allowbreak 28,\allowbreak 60\}$ & $\{0,\allowbreak 3,\allowbreak 50,\allowbreak 55,\allowbreak 79,\allowbreak 116\}$ & $(12,12,0)$ & \scoremax 72.00 \\
\registryID{W10-18}{W10-320-32-28-A} & $[[320,32,28]]$ & $\{0,\allowbreak 1,\allowbreak 3,\allowbreak 42,\allowbreak 119\}$ & $\{0,\allowbreak 6,\allowbreak 78,\allowbreak 109,\allowbreak 132\}$ & $(4,40,0)$ & \scoremax 78.40 \\
\registryID{W10-19}{W10-336-34-28-A} & $[[336,34,28]]$ & $\{0,\allowbreak 7,\allowbreak 128,\allowbreak 143\}$ & $\{0,\allowbreak 4,\allowbreak 70,\allowbreak 75,\allowbreak 139,\allowbreak 162\}$ & $(2,84,0)$ & \scoremax 79.33 \\
\registryID{W10-20}{W10-360-32-32} & $[[360,32,32]]$ & $\{0,\allowbreak 1,\allowbreak 3,\allowbreak 30,\allowbreak 56\}$ & $\{0,\allowbreak 11,\allowbreak 76,\allowbreak 93,\allowbreak 132\}$ & $(6,30,0)$ & \scoremax 91.02 \\
\midrule
\multicolumn{6}{l}{\textbf{Check weight 11 (30 coordinates)}}\\*
\registryID{W11-01}{W11-84-14-11} & $[[84,14,11]]$ & $\{0,\allowbreak 1,\allowbreak 2,\allowbreak 7,\allowbreak 34\}$ & $\{0,\allowbreak 1,\allowbreak 3,\allowbreak 29,\allowbreak 32,\allowbreak 40\}$ & $(1,42,0)$ & \scoremax 20.17 \\
\registryID{W11-02}{F056} & $[[90,20,10]]$ & $\{0,\allowbreak 1,\allowbreak 20,\allowbreak 27,\allowbreak 39\}$ & $\{0,\allowbreak 1,\allowbreak 3,\allowbreak 17,\allowbreak 31,\allowbreak 43\}$ & $(3,15,0)$ & \scoremax 22.22 \\
\registryID{W11-03}{F057} & $[[96,16,12]]$ & $\{0,\allowbreak 8,\allowbreak 23,\allowbreak 34,\allowbreak 43\}$ & $\{0,\allowbreak 1,\allowbreak 5,\allowbreak 28,\allowbreak 30,\allowbreak 40\}$ & $(12,4,0)$ & \scoremax 24.00 \\
\registryID{W11-04}{W11-112-24-11} & $[[112,24,11]]$ & $\{0,\allowbreak 3,\allowbreak 31,\allowbreak 38,\allowbreak 44\}$ & $\{0,\allowbreak 1,\allowbreak 14,\allowbreak 17,\allowbreak 23,\allowbreak 47\}$ & $(2,28,0)$ & \scoremax 25.93 \\
\registryID{W11-05}{F058} & $[[120,24,12]]$ & $\{0,\allowbreak 6,\allowbreak 17,\allowbreak 33,\allowbreak 46\}$ & $\{0,\allowbreak 4,\allowbreak 16,\allowbreak 39,\allowbreak 49,\allowbreak 58\}$ & $(2,30,0)$ & \scoremax 28.80 \\
\registryID{W11-06}{W11-124-30-11} & $[[124,30,11]]$ & $\{0,\allowbreak 4,\allowbreak 26,\allowbreak 32,\allowbreak 56\}$ & $\{0,\allowbreak 2,\allowbreak 17,\allowbreak 21,\allowbreak 35,\allowbreak 40\}$ & $(1,62,0)$ & \scoremax 29.27 \\
\registryID{W11-07}{F059} & $[[126,24,13]]$ & $\{0,\allowbreak 1,\allowbreak 4,\allowbreak 14,\allowbreak 58\}$ & $\{0,\allowbreak 2,\allowbreak 8,\allowbreak 11,\allowbreak 34,\allowbreak 46\}$ & $(1,63,0)$ & \scoremax 32.19 \\
\registryID{W11-08}{F060} & $[[146,18,17]]$ & $\{0,\allowbreak 1,\allowbreak 10,\allowbreak 22,\allowbreak 54\}$ & $\{0,\allowbreak 2,\allowbreak 13,\allowbreak 49,\allowbreak 63,\allowbreak 67\}$ & $(1,73,0)$ & \scoremax 35.63 \\
\registryID{W11-09}{F061} & $[[150,28,14]]$ & $\{0,\allowbreak 19,\allowbreak 32,\allowbreak 54,\allowbreak 66\}$ & $\{0,\allowbreak 2,\allowbreak 15,\allowbreak 20,\allowbreak 33,\allowbreak 39\}$ & $(5,15,0)$ & \scoremax 36.59 \\
\registryID{W11-10}{F062} & $[[156,24,16]]$ & $\{0,\allowbreak 5,\allowbreak 36,\allowbreak 43,\allowbreak 58\}$ & $\{0,\allowbreak 4,\allowbreak 13,\allowbreak 22,\allowbreak 45,\allowbreak 72\}$ & $(1,78,0)$ & \scoremax 39.38 \\
\registryID{W11-11}{F063} & $[[168,28,16]]$ & $\{0,\allowbreak 5,\allowbreak 18,\allowbreak 45,\allowbreak 61\}$ & $\{0,\allowbreak 1,\allowbreak 16,\allowbreak 18,\allowbreak 35,\allowbreak 53\}$ & $(2,42,0)$ & \scoremax 42.67 \\
\registryID{W11-12}{F064} & $[[178,22,19]]$ & $\{0,\allowbreak 1,\allowbreak 20,\allowbreak 33,\allowbreak 79\}$ & $\{0,\allowbreak 6,\allowbreak 16,\allowbreak 31,\allowbreak 42,\allowbreak 80\}$ & $(1,89,0)$ & \scoremax 44.62 \\
\registryID{W11-13}{W11-180-28-17} & $[[180,28,17]]$ & $\{0,\allowbreak 2,\allowbreak 10,\allowbreak 52,\allowbreak 64\}$ & $\{0,\allowbreak 1,\allowbreak 35,\allowbreak 54,\allowbreak 76,\allowbreak 83\}$ & $(3,30,0)$ & \scoremax 44.96 \\
\registryID{W11-14}{F065} & $[[186,34,16]]$ & $\{0,\allowbreak 1,\allowbreak 3,\allowbreak 32,\allowbreak 57\}$ & $\{0,\allowbreak 1,\allowbreak 17,\allowbreak 37,\allowbreak 65,\allowbreak 87\}$ & $(1,93,0)$ & \scoremax 46.80 \\
\registryID{W11-15}{F066} & $[[192,24,20]]$ & $\{0,\allowbreak 1,\allowbreak 9,\allowbreak 35,\allowbreak 66\}$ & $\{0,\allowbreak 4,\allowbreak 42,\allowbreak 51,\allowbreak 75,\allowbreak 88\}$ & $(4,24,0)$ & \scoremax 50.00 \\
\registryID{W11-16}{F067} & $[[210,32,19]]$ & $\{0,\allowbreak 6,\allowbreak 30,\allowbreak 55,\allowbreak 69\}$ & $\{0,\allowbreak 1,\allowbreak 2,\allowbreak 20,\allowbreak 61,\allowbreak 98\}$ & $(1,105,0)$ & \scoremax 55.01 \\
\registryID{W11-17}{W11-224-30-21} & $[[224,30,21]]$ & $\{0,\allowbreak 5,\allowbreak 91,\allowbreak 98,\allowbreak 109\}$ & $\{0,\allowbreak 1,\allowbreak 23,\allowbreak 67,\allowbreak 106,\allowbreak 108\}$ & $(2,56,0)$ & \scoremax 59.06 \\
\registryID{W11-18}{F068} & $[[234,32,21]]$ & $\{0,\allowbreak 8,\allowbreak 22,\allowbreak 72,\allowbreak 94\}$ & $\{0,\allowbreak 1,\allowbreak 60,\allowbreak 74,\allowbreak 89,\allowbreak 115\}$ & $(3,39,0)$ & \scoremax 60.31 \\
\registryID{W11-19}{W11-240-32-22} & $[[240,32,22]]$ & $\{0,\allowbreak 4,\allowbreak 63,\allowbreak 68,\allowbreak 117\}$ & $\{0,\allowbreak 1,\allowbreak 8,\allowbreak 47,\allowbreak 94,\allowbreak 105\}$ & $(2,60,0)$ & \scoremax 64.53 \\
\registryID{W11-20}{W11-248-40-21} & $[[248,40,21]]$ & $\{0,\allowbreak 3,\allowbreak 24,\allowbreak 32,\allowbreak 115\}$ & $\{0,\allowbreak 11,\allowbreak 34,\allowbreak 46,\allowbreak 92,\allowbreak 111\}$ & $(2,62,0)$ & \scoremax 71.13 \\
\registryID{W11-21}{F069} & $[[258,32,24]]$ & $\{0,\allowbreak 1,\allowbreak 11,\allowbreak 72,\allowbreak 102\}$ & $\{0,\allowbreak 6,\allowbreak 30,\allowbreak 59,\allowbreak 114,\allowbreak 122\}$ & $(1,129,0)$ & \scoremax 71.44 \\
\registryID{W11-22}{W11-264-40-22} & $[[264,40,22]]$ & $\{0,\allowbreak 1,\allowbreak 10,\allowbreak 83,\allowbreak 90\}$ & $\{0,\allowbreak 1,\allowbreak 21,\allowbreak 62,\allowbreak 86,\allowbreak 124\}$ & $(2,66,0)$ & \scoremax 73.33 \\
\registryID{W11-23}{W11-288-28-28} & $[[288,28,28]]$ & $\{0,\allowbreak 2,\allowbreak 7,\allowbreak 33,\allowbreak 49\}$ & $\{0,\allowbreak 11,\allowbreak 24,\allowbreak 70,\allowbreak 111,\allowbreak 125\}$ & $(6,24,0)$ & \scoremax 76.22 \\
\registryID{W11-24}{W11-294-36-26} & $[[294,36,26]]$ & $\{0,\allowbreak 1,\allowbreak 3,\allowbreak 23,\allowbreak 53\}$ & $\{0,\allowbreak 8,\allowbreak 57,\allowbreak 71,\allowbreak 80,\allowbreak 136\}$ & $(7,21,0)$ & \scoremax 82.78 \\
\registryID{W11-25}{W11-300-32-28} & $[[300,32,28]]$ & $\{0,\allowbreak 9,\allowbreak 69,\allowbreak 94,\allowbreak 106\}$ & $\{0,\allowbreak 5,\allowbreak 45,\allowbreak 54,\allowbreak 85,\allowbreak 112\}$ & $(5,30,0)$ & \scoremax 83.63 \\
\registryID{W11-26}{W11-302-60-21} & $[[302,60,21]]$ & $\{0,\allowbreak 5,\allowbreak 45,\allowbreak 56,\allowbreak 63\}$ & $\{0,\allowbreak 2,\allowbreak 17,\allowbreak 33,\allowbreak 127,\allowbreak 130\}$ & $(1,151,0)$ & \scoremax 87.62 \\
\registryID{W11-27}{W11-330-36-29} & $[[330,36,29]]$ & $\{0,\allowbreak 1,\allowbreak 8,\allowbreak 27,\allowbreak 134\}$ & $\{0,\allowbreak 3,\allowbreak 57,\allowbreak 62,\allowbreak 100,\allowbreak 113\}$ & $(1,165,0)$ & \scoremax 91.75 \\
\registryID{W11-28}{W11-336-40-28} & $[[336,40,28]]$ & $\{0,\allowbreak 1,\allowbreak 39,\allowbreak 113,\allowbreak 114\}$ & $\{0,\allowbreak 4,\allowbreak 71,\allowbreak 91,\allowbreak 123,\allowbreak 128\}$ & $(2,84,0)$ & \scoremax 93.33 \\
\registryID{W11-29}{W11-342-36-30} & $[[342,36,30]]$ & $\{0,\allowbreak 1,\allowbreak 9,\allowbreak 96,\allowbreak 108\}$ & $\{0,\allowbreak 3,\allowbreak 101,\allowbreak 122,\allowbreak 138,\allowbreak 161\}$ & $(1,171,0)$ & \scoremax 94.74 \\
\registryID{W11-30}{W11-360-40-31} & $[[360,40,31]]$ & $\{0,\allowbreak 5,\allowbreak 30,\allowbreak 38,\allowbreak 64\}$ & $\{0,\allowbreak 1,\allowbreak 78,\allowbreak 102,\allowbreak 130,\allowbreak 139\}$ & $(6,30,0)$ & \scoremax 106.78 \\
\midrule
\multicolumn{6}{l}{\textbf{Check weight 12 (24 coordinates)}}\\*
\registryID{W12-01}{W12-84-01} & $[[84,14,12]]$ & $\{0,\allowbreak 2,\allowbreak 13,\allowbreak 16,\allowbreak 25\}$ & $\{0,\allowbreak 3,\allowbreak 4,\allowbreak 8,\allowbreak 9,\allowbreak 16,\allowbreak 28\}$ & $(1,42,0)$ & \scoremax 24.00 \\
\registryID{W12-02}{F071} & $[[90,24,10]]$ & $\{0,\allowbreak 1,\allowbreak 2,\allowbreak 18,\allowbreak 36\}$ & $\{0,\allowbreak 1,\allowbreak 9,\allowbreak 16,\allowbreak 20,\allowbreak 22,\allowbreak 33\}$ & $(3,15,0)$ & \scoremax 26.67 \\
\registryID{W12-03}{F072} & $[[96,20,12]]$ & $\{0,\allowbreak 3,\allowbreak 13,\allowbreak 24,\allowbreak 36,\allowbreak 40\}$ & $\{0,\allowbreak 2,\allowbreak 19,\allowbreak 25,\allowbreak 29,\allowbreak 39\}$ & $(4,12,0)$ & \scoremax 30.00 \\
\registryID{W12-04}{F073} & $[[112,26,12]]$ & $\{0,\allowbreak 2,\allowbreak 9,\allowbreak 13,\allowbreak 38,\allowbreak 43\}$ & $\{0,\allowbreak 1,\allowbreak 8,\allowbreak 10,\allowbreak 15,\allowbreak 34\}$ & $(2,28,0)$ & \scoremax 33.43 \\
\registryID{W12-05}{F074} & $[[120,22,14]]$ & $\{0,\allowbreak 5,\allowbreak 32,\allowbreak 53\}$ & $\{0,\allowbreak 1,\allowbreak 3,\allowbreak 9,\allowbreak 41,\allowbreak 51,\allowbreak 55,\allowbreak 58\}$ & $(2,30,0)$ & \scoremax 35.93 \\
\registryID{W12-06}{F075} & $[[124,32,12]]$ & $\{0,\allowbreak 1,\allowbreak 3,\allowbreak 16,\allowbreak 37,\allowbreak 40\}$ & $\{0,\allowbreak 4,\allowbreak 10,\allowbreak 17,\allowbreak 39,\allowbreak 55\}$ & $(1,62,0)$ & \scoremax 37.16 \\
\registryID{W12-07}{F076} & $[[126,24,14]]$ & $\{0,\allowbreak 2,\allowbreak 15,\allowbreak 42,\allowbreak 54\}$ & $\{0,\allowbreak 1,\allowbreak 9,\allowbreak 17,\allowbreak 25,\allowbreak 30,\allowbreak 37\}$ & $(1,63,0)$ & \scoremax 37.33 \\
\registryID{W12-08}{W12-128-26-14} & $[[128,26,14]]$ & $\{0,\allowbreak 1,\allowbreak 12,\allowbreak 21\}$ & $\{0,\allowbreak 3,\allowbreak 16,\allowbreak 22,\allowbreak 33,\allowbreak 39,\allowbreak 42,\allowbreak 57\}$ & $(4,16,0)$ & \scoremax 39.81 \\
\registryID{W12-09}{F078} & $[[144,24,16]]$ & $\{0,\allowbreak 5,\allowbreak 26,\allowbreak 46,\allowbreak 71\}$ & $\{0,\allowbreak 1,\allowbreak 15,\allowbreak 19,\allowbreak 31,\allowbreak 36,\allowbreak 47\}$ & $(6,12,0)$ & \scoremax 42.67 \\
\registryID{W12-10}{F079} & $[[160,32,16]]$ & $\{0,\allowbreak 1,\allowbreak 18,\allowbreak 62,\allowbreak 69\}$ & $\{0,\allowbreak 1,\allowbreak 9,\allowbreak 23,\allowbreak 40,\allowbreak 47,\allowbreak 50\}$ & $(4,20,0)$ & \scoremax 51.20 \\
\registryID{W12-11}{W12-168-28-18} & $[[168,28,18]]$ & $\{0,\allowbreak 1,\allowbreak 3,\allowbreak 30,\allowbreak 37,\allowbreak 53\}$ & $\{0,\allowbreak 1,\allowbreak 11,\allowbreak 43,\allowbreak 49,\allowbreak 68\}$ & $(2,42,0)$ & \scoremax 54.00 \\
\registryID{W12-12}{F082} & $[[186,34,18]]$ & $\{0,\allowbreak 1,\allowbreak 3,\allowbreak 32,\allowbreak 57\}$ & $\{0,\allowbreak 2,\allowbreak 8,\allowbreak 18,\allowbreak 21,\allowbreak 56,\allowbreak 73\}$ & $(1,93,0)$ & \scoremax 59.23 \\
\registryID{W12-13}{F083} & $[[196,30,20]]$ & $\{0,\allowbreak 3,\allowbreak 61,\allowbreak 70,\allowbreak 97\}$ & $\{0,\allowbreak 2,\allowbreak 5,\allowbreak 17,\allowbreak 22,\allowbreak 69,\allowbreak 74\}$ & $(7,14,0)$ & \scoremax 61.22 \\
\registryID{W12-14}{F084} & $[[200,32,20]]$ & $\{0,\allowbreak 11,\allowbreak 23,\allowbreak 49,\allowbreak 87\}$ & $\{0,\allowbreak 1,\allowbreak 14,\allowbreak 23,\allowbreak 33,\allowbreak 52,\allowbreak 93\}$ & $(10,10,0)$ & \scoremax 64.00 \\
\registryID{W12-15}{W12-224-34-22} & $[[224,34,22]]$ & $\{0,\allowbreak 1,\allowbreak 2,\allowbreak 5,\allowbreak 32,\allowbreak 96\}$ & $\{0,\allowbreak 7,\allowbreak 72,\allowbreak 80,\allowbreak 85,\allowbreak 96\}$ & $(4,28,0)$ & \scoremax 73.46 \\
\registryID{W12-16}{W12-248-36-24} & $[[248,36,24]]$ & $\{0,\allowbreak 1,\allowbreak 2,\allowbreak 30,\allowbreak 69,\allowbreak 74\}$ & $\{0,\allowbreak 3,\allowbreak 46,\allowbreak 52,\allowbreak 78,\allowbreak 123\}$ & $(2,62,0)$ & \scoremax 83.61 \\
\registryID{W12-17}{W12-252-38-24} & $[[252,38,24]]$ & $\{25,\allowbreak 74,\allowbreak 83,\allowbreak 98,\allowbreak 120,\allowbreak 121\}$ & $\{17,\allowbreak 19,\allowbreak 22,\allowbreak 33,\allowbreak 116,\allowbreak 120\}$ & $(1,126,0)$ & \scoremax 86.86 \\
\registryID{W12-18}{W12-264-40-24} & $[[264,40,24]]$ & $\{0,\allowbreak 1,\allowbreak 10,\allowbreak 83,\allowbreak 90\}$ & $\{0,\allowbreak 3,\allowbreak 37,\allowbreak 75,\allowbreak 81,\allowbreak 95,\allowbreak 119\}$ & $(2,66,0)$ & \scoremax 87.27 \\
\registryID{W12-19}{W12-288-48-24} & $[[288,48,24]]$ & $\{0,\allowbreak 2,\allowbreak 56,\allowbreak 75,\allowbreak 141\}$ & $\{0,\allowbreak 7,\allowbreak 16,\allowbreak 38,\allowbreak 51,\allowbreak 84,\allowbreak 137\}$ & $(4,36,0)$ & \scoremax 96.00 \\
\registryID{W12-20}{W12-306-40-28} & $[[306,40,28]]$ & $\{0,\allowbreak 1,\allowbreak 22,\allowbreak 74,\allowbreak 136\}$ & $\{0,\allowbreak 2,\allowbreak 34,\allowbreak 61,\allowbreak 65,\allowbreak 98,\allowbreak 148\}$ & $(3,51,0)$ & \scoremax 102.48 \\
\registryID{W12-21}{W12-312-50-26-A} & $[[312,50,26]]$ & $\{0,\allowbreak 2,\allowbreak 22,\allowbreak 83,\allowbreak 107,\allowbreak 148\}$ & $\{0,\allowbreak 2,\allowbreak 23,\allowbreak 29,\allowbreak 93,\allowbreak 154\}$ & $(2,78,0)$ & \scoremax 108.33 \\
\registryID{W12-22}{W12-336-50-28} & $[[336,50,28]]$ & $\{0,\allowbreak 1,\allowbreak 3,\allowbreak 5,\allowbreak 70,\allowbreak 123\}$ & $\{0,\allowbreak 8,\allowbreak 37,\allowbreak 89,\allowbreak 108,\allowbreak 143\}$ & $(2,84,0)$ & \scoremax 116.67 \\
\registryID{W12-23}{W12-342-42-31} & $[[342,42,31]]$ & $\{0,\allowbreak 1,\allowbreak 9,\allowbreak 53,\allowbreak 89,\allowbreak 151\}$ & $\{0,\allowbreak 2,\allowbreak 45,\allowbreak 50,\allowbreak 151,\allowbreak 160\}$ & $(1,171,0)$ & \scoremax 118.02 \\
\registryID{W12-24}{W12-360-46-32} & $[[360,46,32]]$ & $\{0,\allowbreak 1,\allowbreak 4,\allowbreak 31,\allowbreak 98,\allowbreak 129\}$ & $\{0,\allowbreak 5,\allowbreak 16,\allowbreak 65,\allowbreak 78,\allowbreak 104\}$ & $(6,30,0)$ & \scoremax 130.84 \\
\multicolumn{6}{l}{\textbf{Check weight 13 (20 coordinates)}}\\*
\registryID{W13-01}{W13-84-20-10} & $[[84,20,10]]$ & $\{0,\allowbreak 1,\allowbreak 2,\allowbreak 5,\allowbreak 27,\allowbreak 34\}$ & $\{0,\allowbreak 2,\allowbreak 13,\allowbreak 19,\allowbreak 25,\allowbreak 34,\allowbreak 37\}$ & $(1,42,0)$ & \scoremax 23.81 \\
\registryID{W13-02}{W13-90-20-11} & $[[90,20,11]]$ & $\{0,\allowbreak 1,\allowbreak 5,\allowbreak 9,\allowbreak 33,\allowbreak 40\}$ & $\{0,\allowbreak 1,\allowbreak 11,\allowbreak 15,\allowbreak 19,\allowbreak 22,\allowbreak 32\}$ & $(3,15,0)$ & \scoremax 26.89 \\
\registryID{W13-03}{F087} & $[[98,24,11]]$ & $\{0,\allowbreak 1,\allowbreak 5,\allowbreak 17,\allowbreak 27,\allowbreak 29\}$ & $\{0,\allowbreak 1,\allowbreak 5,\allowbreak 14,\allowbreak 28,\allowbreak 34,\allowbreak 42\}$ & $(7,7,0)$ & \scoremax 29.63 \\
\registryID{W13-04}{F088} & $[[126,28,13]]$ & $\{0,\allowbreak 2,\allowbreak 32,\allowbreak 51,\allowbreak 54,\allowbreak 57\}$ & $\{0,\allowbreak 4,\allowbreak 17,\allowbreak 25,\allowbreak 31,\allowbreak 39,\allowbreak 57\}$ & $(1,63,0)$ & \scoremax 37.56 \\
\registryID{W13-05}{F090} & $[[160,32,16]]$ & $\{0,\allowbreak 3,\allowbreak 27,\allowbreak 57,\allowbreak 68,\allowbreak 75\}$ & $\{0,\allowbreak 3,\allowbreak 11,\allowbreak 33,\allowbreak 44,\allowbreak 58,\allowbreak 77\}$ & $(4,20,0)$ & \scoremax 51.20 \\
\registryID{W13-06}{W13-168-36-16} & $[[168,36,16]]$ & $\{0,\allowbreak 1,\allowbreak 38,\allowbreak 49,\allowbreak 51,\allowbreak 76\}$ & $\{0,\allowbreak 1,\allowbreak 7,\allowbreak 8,\allowbreak 43,\allowbreak 53,\allowbreak 65\}$ & $(2,42,0)$ & \scoremax 54.86 \\
\registryID{W13-07}{F092} & $[[186,40,17]]$ & $\{0,\allowbreak 1,\allowbreak 2,\allowbreak 19,\allowbreak 29,\allowbreak 44\}$ & $\{0,\allowbreak 5,\allowbreak 31,\allowbreak 41,\allowbreak 47,\allowbreak 80,\allowbreak 86\}$ & $(1,93,0)$ & \scoremax 62.15 \\
\registryID{W13-08}{F093} & $[[210,40,19]]$ & $\{0,\allowbreak 1,\allowbreak 22,\allowbreak 63,\allowbreak 89\}$ & $\{0,\allowbreak 1,\allowbreak 9,\allowbreak 20,\allowbreak 44,\allowbreak 48,\allowbreak 73,\allowbreak 96\}$ & $(1,105,0)$ & \scoremax 68.76 \\
\registryID{W13-09}{W13-224-36-22} & $[[224,36,22]]$ & $\{0,\allowbreak 3,\allowbreak 29,\allowbreak 51,\allowbreak 61,\allowbreak 98\}$ & $\{0,\allowbreak 4,\allowbreak 22,\allowbreak 31,\allowbreak 86,\allowbreak 97,\allowbreak 103\}$ & $(2,56,0)$ & \scoremax 77.79 \\
\registryID{W13-10}{W13-240-40-22} & $[[240,40,22]]$ & $\{0,\allowbreak 1,\allowbreak 47,\allowbreak 95,\allowbreak 112,\allowbreak 114\}$ & $\{0,\allowbreak 2,\allowbreak 7,\allowbreak 35,\allowbreak 38,\allowbreak 81,\allowbreak 105\}$ & $(2,60,0)$ & \scoremax 80.67 \\
\registryID{W13-11}{W13-248-40-23} & $[[248,40,23]]$ & $\{0,\allowbreak 19,\allowbreak 27,\allowbreak 41,\allowbreak 70,\allowbreak 90\}$ & $\{0,\allowbreak 33,\allowbreak 45,\allowbreak 49,\allowbreak 51,\allowbreak 62,\allowbreak 93\}$ & $(2,62,0)$ & \scoremax 85.32 \\
\registryID{W13-12}{W13-254-P0} & $[[254,42,23]]$ & $\{0,\allowbreak 1,\allowbreak 2,\allowbreak 21,\allowbreak 50,\allowbreak 63\}$ & $\{0,\allowbreak 2,\allowbreak 10,\allowbreak 78,\allowbreak 84,\allowbreak 112,\allowbreak 124\}$ & $(1,127,0)$ & \scoremax 87.47 \\
\registryID{W13-13}{W13-266-36-26} & $[[266,36,26]]$ & $\{0,\allowbreak 1,\allowbreak 2,\allowbreak 10,\allowbreak 30,\allowbreak 51\}$ & $\{0,\allowbreak 2,\allowbreak 42,\allowbreak 45,\allowbreak 49,\allowbreak 78,\allowbreak 103\}$ & $(1,133,0)$ & \scoremax 91.49 \\
\registryID{W13-14}{W13-288-48-25-A} & $[[288,48,25]]$ & $\{0,\allowbreak 1,\allowbreak 3,\allowbreak 40,\allowbreak 123,\allowbreak 142\}$ & $\{0,\allowbreak 1,\allowbreak 15,\allowbreak 26,\allowbreak 48,\allowbreak 55,\allowbreak 125\}$ & $(4,36,0)$ & \scoremax 104.17 \\
\registryID{W13-15}{W13-294-40-28} & $[[294,40,28]]$ & $\{0,\allowbreak 1,\allowbreak 4,\allowbreak 21,\allowbreak 26,\allowbreak 125\}$ & $\{0,\allowbreak 2,\allowbreak 10,\allowbreak 102,\allowbreak 118,\allowbreak 141,\allowbreak 145\}$ & $(7,21,0)$ & \scoremax 106.67 \\
\registryID{W13-16}{W13-306-40-29} & $[[306,40,29]]$ & $\{0,\allowbreak 2,\allowbreak 7,\allowbreak 101,\allowbreak 119,\allowbreak 130,\allowbreak 136\}$ & $\{0,\allowbreak 6,\allowbreak 19,\allowbreak 41,\allowbreak 62,\allowbreak 79\}$ & $(3,51,0)$ & \scoremax 109.93 \\
\registryID{W13-17}{W13-312-48-28} & $[[312,48,28]]$ & $\{0,\allowbreak 7,\allowbreak 23,\allowbreak 40,\allowbreak 57,\allowbreak 155\}$ & $\{0,\allowbreak 4,\allowbreak 59,\allowbreak 97,\allowbreak 108,\allowbreak 113,\allowbreak 150\}$ & $(2,78,0)$ & \scoremax 120.62 \\
\registryID{W13-18}{W13-330-48-29} & $[[330,48,29]]$ & $\{0,\allowbreak 1,\allowbreak 34,\allowbreak 40,\allowbreak 80,\allowbreak 90\}$ & $\{0,\allowbreak 1,\allowbreak 59,\allowbreak 86,\allowbreak 101,\allowbreak 143,\allowbreak 147\}$ & $(1,165,0)$ & \scoremax 122.33 \\
\registryID{W13-19}{W13-336-48-30-A} & $[[336,48,30]]$ & $\{0,\allowbreak 3,\allowbreak 32,\allowbreak 37,\allowbreak 54,\allowbreak 103\}$ & $\{0,\allowbreak 1,\allowbreak 6,\allowbreak 67,\allowbreak 114,\allowbreak 157,\allowbreak 159\}$ & $(2,84,0)$ & \scoremax 128.57 \\
\registryID{W13-20}{W13-360-44-34} & $[[360,44,34]]$ & $\{0,\allowbreak 1,\allowbreak 5,\allowbreak 32,\allowbreak 100,\allowbreak 129\}$ & $\{0,\allowbreak 7,\allowbreak 59,\allowbreak 67,\allowbreak 79,\allowbreak 98,\allowbreak 155\}$ & $(6,30,0)$ & 141.29 \\
\retainedRegistryID{W13-20a}{W13-360-56-30} & $[[360,56,30]]$ & $\{0,\allowbreak 1,\allowbreak 4,\allowbreak 30,\allowbreak 60,\allowbreak 85\}$ & $\{0,\allowbreak 3,\allowbreak 73,\allowbreak 106,\allowbreak 145,\allowbreak 151,\allowbreak 159\}$ & $(6,30,0)$ & 140.00 \\
\midrule
\multicolumn{6}{l}{\textbf{Check weight 14 ({23 fitted coordinates and two additional constructions})}}\\*
\registryID{W14-01}{W14-84-16-12} & $[[84,16,12]]$ & $\{0,\allowbreak 1,\allowbreak 2,\allowbreak 3,\allowbreak 11,\allowbreak 14,\allowbreak 16,\allowbreak 27,\allowbreak 37\}$ & $\{0,\allowbreak 1,\allowbreak 16,\allowbreak 25,\allowbreak 35\}$ & $(1,42,0)$ & \scoremax 27.43 \\
\registryID{W14-02}{W14-03} & $[[90,28,10]]$ & $\{0,\allowbreak 1,\allowbreak 6,\allowbreak 29,\allowbreak 30,\allowbreak 32,\allowbreak 34\}$ & $\{0,\allowbreak 1,\allowbreak 7,\allowbreak 17,\allowbreak 37,\allowbreak 39,\allowbreak 43\}$ & $(3,15,0)$ & \scoremax 31.11 \\
\registryID{W14-03}{W14-96-22-12} & $[[96,22,12]]$ & $\{0,\allowbreak 2,\allowbreak 5,\allowbreak 19,\allowbreak 30,\allowbreak 34\}$ & $\{0,\allowbreak 1,\allowbreak 2,\allowbreak 4,\allowbreak 14,\allowbreak 26,\allowbreak 35,\allowbreak 36\}$ & $(4,12,0)$ & \scoremax 33.00 \\
\registryID{W14-04}{W14-98-24-12} & $[[98,24,12]]$ & $\{0,\allowbreak 2,\allowbreak 4,\allowbreak 22,\allowbreak 24,\allowbreak 34,\allowbreak 40\}$ & $\{0,\allowbreak 1,\allowbreak 20,\allowbreak 22,\allowbreak 31,\allowbreak 34,\allowbreak 36\}$ & $(7,7,0)$ & \scoremax 35.27 \\
\registryID{W14-05}{W14-112-30-12} & $[[112,30,12]]$ & $\{0,\allowbreak 8,\allowbreak 17,\allowbreak 30,\allowbreak 31,\allowbreak 32\}$ & $\{0,\allowbreak 8,\allowbreak 23,\allowbreak 32,\allowbreak 39,\allowbreak 41,\allowbreak 44,\allowbreak 45\}$ & $(2,28,0)$ & \scoremax 38.57 \\
\registryID{W14-06}{W14-120-26-14} & $[[120,26,14]]$ & $\{0,\allowbreak 1,\allowbreak 7,\allowbreak 11,\allowbreak 57,\allowbreak 59\}$ & $\{0,\allowbreak 3,\allowbreak 8,\allowbreak 11,\allowbreak 23,\allowbreak 32,\allowbreak 50,\allowbreak 53\}$ & $(2,30,0)$ & \scoremax 42.47 \\
\registryID{W14-07}{W14-08} & $[[126,28,14]]$ & $\{0,\allowbreak 1,\allowbreak 4,\allowbreak 25,\allowbreak 56\}$ & $\{0,\allowbreak 2,\allowbreak 6,\allowbreak 14,\allowbreak 26,\allowbreak 36,\allowbreak 47,\allowbreak 52,\allowbreak 56\}$ & $(1,63,0)$ & \scoremax 43.56 \\
\registryID{W14-08}{W14-136-34-14} & $[[136,34,14]]$ & $\{0,\allowbreak 7,\allowbreak 16,\allowbreak 20,\allowbreak 29,\allowbreak 36\}$ & $\{0,\allowbreak 10,\allowbreak 11,\allowbreak 26,\allowbreak 29,\allowbreak 38,\allowbreak 41,\allowbreak 48\}$ & $(2,34,0)$ & \scoremax 49.00 \\
\registryID{W14-09}{W14-144-28-16} & $[[144,28,16]]$ & $\{0,\allowbreak 1,\allowbreak 11,\allowbreak 13,\allowbreak 34,\allowbreak 38,\allowbreak 41,\allowbreak 52,\allowbreak 70\}$ & $\{0,\allowbreak 3,\allowbreak 13,\allowbreak 48,\allowbreak 53\}$ & $(6,12,0)$ & \scoremax 49.78 \\
\registryID{W14-10}{W14-150-32-16} & $[[150,32,16]]$ & $\{0,\allowbreak 2,\allowbreak 9,\allowbreak 27,\allowbreak 38,\allowbreak 59,\allowbreak 60\}$ & $\{0,\allowbreak 2,\allowbreak 8,\allowbreak 19,\allowbreak 39,\allowbreak 49,\allowbreak 68\}$ & $(5,15,0)$ & \scoremax 54.61 \\
\registryID{W14-11}{W14-160-36-16} & $[[160,36,16]]$ & $\{0,\allowbreak 2,\allowbreak 23,\allowbreak 35,\allowbreak 53,\allowbreak 67\}$ & $\{0,\allowbreak 1,\allowbreak 3,\allowbreak 15,\allowbreak 16,\allowbreak 22,\allowbreak 38,\allowbreak 67\}$ & $(4,20,0)$ & \scoremax 57.60 \\
\registryID{W14-12}{W14-168-32-18-A} & $[[168,32,18]]$ & $\{0,\allowbreak 5,\allowbreak 18,\allowbreak 27,\allowbreak 35,\allowbreak 43,\allowbreak 44\}$ & $\{0,\allowbreak 9,\allowbreak 10,\allowbreak 11,\allowbreak 16,\allowbreak 66,\allowbreak 70\}$ & $(2,42,0)$ & \scoremax 61.71 \\
\registryID{W14-13}{W14-186-40-18} & $[[186,40,18]]$ & $\{0,\allowbreak 1,\allowbreak 2,\allowbreak 30,\allowbreak 47,\allowbreak 55,\allowbreak 66\}$ & $\{0,\allowbreak 4,\allowbreak 24,\allowbreak 43,\allowbreak 57,\allowbreak 65,\allowbreak 86\}$ & $(1,93,0)$ & 69.68 \\
\registryID{W14-14}{W14-210-42-20} & $[[210,42,20]]$ & $\{4,\allowbreak 26,\allowbreak 59,\allowbreak 64,\allowbreak 66,\allowbreak 80,\allowbreak 103\}$ & $\{2,\allowbreak 11,\allowbreak 38,\allowbreak 42,\allowbreak 75,\allowbreak 97,\allowbreak 99\}$ & $(1,105,0)$ & 80.00 \\
\registryID{W14-15}{W14-224-40-22} & $[[224,40,22]]$ & $\{0,\allowbreak 36,\allowbreak 63,\allowbreak 65,\allowbreak 68,\allowbreak 84\}$ & $\{0,\allowbreak 1,\allowbreak 19,\allowbreak 34,\allowbreak 36,\allowbreak 52,\allowbreak 82,\allowbreak 96\}$ & $(4,28,0)$ & 86.43 \\
\registryID{W14-16}{W14-248-44-24} & $[[248,44,24]]$ & {$\{1,\allowbreak 33,\allowbreak 62,\allowbreak 70,\allowbreak 75,\allowbreak 96\}$} & {$\{17,\allowbreak 20,\allowbreak 31,\allowbreak 44,\allowbreak 72,\allowbreak 74,\allowbreak 97,\allowbreak 116\}$} & $(2,62,0)$ & {102.19} \\
\registryID{W14-17}{W14-264-42-26} & $[[264,42,26]]$ & {$\{0,\allowbreak 13,\allowbreak 31,\allowbreak 56,\allowbreak 70,\allowbreak 125\}$} & {$\{0,\allowbreak 3,\allowbreak 17,\allowbreak 26,\allowbreak 44,\allowbreak 69,\allowbreak 84,\allowbreak 126\}$} & $(2,66,0)$ & \scoremax {107.55} \\
\registryID{W14-18}{W14-288-58-24} & $[[288,58,24]]$ & $\{0,\allowbreak 3,\allowbreak 26,\allowbreak 69,\allowbreak 104,\allowbreak 128\}$ & $\{0,\allowbreak 6,\allowbreak 28,\allowbreak 57,\allowbreak 70,\allowbreak 104,\allowbreak 122,\allowbreak 139\}$ & $(4,36,0)$ & 116.00 \\
\registryID{W14-19}{W14-294-54-26} & $[[294,54,26]]$ & $\{0,\allowbreak 1,\allowbreak 3,\allowbreak 21,\allowbreak 23,\allowbreak 68,\allowbreak 79\}$ & $\{0,\allowbreak 7,\allowbreak 23,\allowbreak 34,\allowbreak 42,\allowbreak 80,\allowbreak 93\}$ & $(7,21,0)$ & 124.16 \\
\registryID{W14-20}{W14-300-48-28} & $[[300,48,28]]$ & $\{0,\allowbreak 1,\allowbreak 24,\allowbreak 28,\allowbreak 110,\allowbreak 127,\allowbreak 130\}$ & $\{0,\allowbreak 38,\allowbreak 65,\allowbreak 77,\allowbreak 81,\allowbreak 95,\allowbreak 144\}$ & $(5,30,0)$ & \scoremax 125.44 \\
\registryID{W14-21}{W14-312-48-30} & $[[312,48,30]]$ & {$\{0,\allowbreak 1,\allowbreak 40,\allowbreak 58,\allowbreak 92,\allowbreak 93,\allowbreak 100\}$} & {$\{0,\allowbreak 30,\allowbreak 42,\allowbreak 100,\allowbreak 123,\allowbreak 127,\allowbreak 132\}$} & $(2,78,0)$ & \scoremax {138.46} \\
\retainedRegistryID{W14-22}{W14-320-56-28-A} & $[[320,56,28]]$ & $\{0,\allowbreak 15,\allowbreak 22,\allowbreak 24,\allowbreak 85,\allowbreak 88,\allowbreak 126\}$ & $\{24,\allowbreak 35,\allowbreak 90,\allowbreak 108,\allowbreak 142,\allowbreak 155,\allowbreak 156\}$ & $(4,40,0)$ & \scoremax 137.20 \\
\registryID{W14-23}{W14-340-50-32} & $[[340,50,32]]$ & {$\{0,\allowbreak 3,\allowbreak 17,\allowbreak 114,\allowbreak 124,\allowbreak 133\}$} & {$\{0,\allowbreak 1,\allowbreak 21,\allowbreak 66,\allowbreak 70,\allowbreak 98,\allowbreak 113,\allowbreak 158\}$} & $(1,170,0)$ & {150.59} \\
\registryID{W14-24}{W14-360-58-32} & $[[360,58,32]]$ & $\{0,\allowbreak 16,\allowbreak 47,\allowbreak 52,\allowbreak 79,\allowbreak 141\}$ & $\{0,\allowbreak 8,\allowbreak 10,\allowbreak 17,\allowbreak 56,\allowbreak 59,\allowbreak 75,\allowbreak 170\}$ & $(6,30,0)$ & 164.98 \\
\retainedRegistryID{W14-24a}{W14-360-64-30} & $[[360,64,30]]$ & $\{0,\allowbreak 6,\allowbreak 10,\allowbreak 34,\allowbreak 67,\allowbreak 141,\allowbreak 179\}$ & $\{0,\allowbreak 59,\allowbreak 76,\allowbreak 95,\allowbreak 104,\allowbreak 126,\allowbreak 168\}$ & $(6,30,0)$ & 160.00 \\
\end{longtable}

\endgroup

\subsection{Scope of the score comparisons}
{
An exact distance fixes the score $S=kd^2/n$ of the given construction. A star in Table~\ref{tab:figure1registry} certifies that this score is maximal at the stated $n$ and exact $w$. The comparison covers all logical dimensions and support splits on abelian cell groups with at most two generators.

The figure selection uses the fitted score $a_wn+b_w$. For $w=7,\ldots,14$, the selected codes satisfy $S>0.94(a_wn+b_w)$.
The weight-6 benchmarks were screened before adding the endpoint at $n=360$. Three fall below the cutoff after refitting. The analysis scripts give the full selection and fitting procedures.
\par}

\begin{table}[htb]
\caption{{Coefficients of the ordinary least-squares fits $S=a_wn+b_w$ in Fig.~\ref{fig:comparison}(a).
Here $M_w$ is the number of plotted points at weight $w$.
The coefficients and $R^2$ are rounded to four significant figures.}}
\label{tab:figure1fits}
\centering
\small
{
\begin{tabular}{rrrrr}
\toprule
$w$ & $M_w$ & $a_w$ & $b_w$ & $R^2$ \\
\midrule
6 & 17 & 0.02870 & 6.175 & 0.8708 \\
7 & 15 & 0.06678 & 5.289 & 0.9831 \\
8 & 13 & 0.1108 & 8.190 & 0.9852 \\
9 & 21 & 0.1737 & 1.658 & 0.9862 \\
10 & 20 & 0.2448 & -0.2963 & 0.9955 \\
11 & 30 & 0.3040 & -7.728 & 0.9935 \\
12 & 24 & 0.3711 & -8.570 & 0.9963 \\
13 & 20 & 0.4129 & -13.99 & 0.9913 \\
14 & 23 & 0.4795 & -16.22 & 0.9923 \\
\bottomrule
\end{tabular}
}
\end{table}
\space
\section{Rate--distance bound at weight four}
\label{app:algebra}
\label{app:weightfour}

{We prove the bound in Eq.~\eqref{eq:weightfourbound} for the rate--distance score of weight-four BB codes with $k>0$. Up to exchanging the blocks, the support sizes can split as $0+4$, $1+3$, or $2+2$.
\par}

{In the $0+4$ case, $F=0$, so a single-qubit $Z$ operator in the first block commutes with every $X$ check. The condition $k>0$ implies that $\operatorname{rank}G<|\Gamma|$, so the $Z$ stabilizer row space $\operatorname{row}(G^T\mid 0)$ does not contain every first-block unit vector. At least one of these operators is therefore logical, giving $d=1$ and $S=k/n\leq1$. The same conclusion holds for the $4+0$ split by exchanging the blocks.
\par}

In the $1+3$ case, $F$ has exactly one nonzero entry in each row and each column, so it is an invertible permutation matrix.
Thus, both $H_X$ and $H_Z$ have full row rank:
\begin{equation}
    \operatorname{rank}H_X=\operatorname{rank}H_Z=|\Gamma|.
\end{equation}
The number of encoded logical qubits is therefore
\begin{equation}
    k=n-\operatorname{rank}H_X-\operatorname{rank}H_Z
     =2|\Gamma|-2|\Gamma|=0.
\end{equation}
The same argument applies to the $3+1$ case.
{It remains to treat the $2+2$ case, which decomposes into toric codes.
\par}

Let $f_1,f_2\in\Gamma$ label the two distinct monomials of $f$, and similarly let $g=g_1+g_2$.
Then
\begin{equation}
 F=L[f_1]+L[f_2],\quad G=L[g_1]+L[g_2].
\end{equation}
Now we construct an auxiliary graph with $X$ checks on the vertices and qubits on the edges.
For the $X_r$ check, it has horizontal support at qubits labeled by $r+f_1$ and $r+f_2$, and vertical support at $r+g_1$ and $r+g_2$, forming a vertex operator.
Similarly, the $Z$ check $Z_z$ has its horizontal support at qubits labeled by $z-g_1$ and $z-g_2$, and vertical support at $z-f_1$ and $z-f_2$.
Let $a=f_2-f_1$ and $b=g_2-g_1$ be the relative displacements between the two monomials in each block.
The four edge qubits in the support of $Z_z$ form the boundary of a plaquette, with vertex sequence
\begin{equation}
 X_v\longrightarrow X_{v+a}\longrightarrow X_{v+a+b}\longrightarrow X_{v+b}\longrightarrow X_v,
 \quad v=z-f_2-g_2.
\end{equation}
The subgroup
\be K=\{ia+jb:i,j\in\mathbb Z\}\subseteq\Gamma\ee consists of the vertices reachable from the origin.
Starting instead at a vertex $v$ gives the $K$-coset $v+K$.
These sets partition $\Gamma$ into
\be c=\frac{|\Gamma|}{|K|} \ee
components.
Each component is a toric code encoding two logical qubits on a lattice with $|K|$ vertices, and the full code has
\begin{equation}
 n=2c|K|,\qquad k=2c.
\end{equation}
The code distance $d$ equals the code distance of each individual toric code, which is the weight of the smallest nontrivial logical operator that winds around the torus~\cite{kitaev2003anyons}.
{
For odd distance $d=2r+1$, a diamond of radius $r$ contains no two vertices identified by a nonzero period.
For even distance $d=2r$, the same holds for the union of two radius-$(r-1)$ diamonds centered at adjacent vertices.
Counting the vertices in these regions gives
\par}
\begin{equation}
 |K|\geq
 \begin{cases}
  1+4\displaystyle\sum_{t=1}^{r}t=(d^2+1)/2,
    & d=2r+1,\\[3pt]
  2r+4\displaystyle\sum_{t=1}^{r-1}t=d^2/2,
    & d=2r.
 \end{cases}
\end{equation}
Thus $|K|\geq d^2/2$, and
\begin{equation}
 \frac{kd^2}{n}=\frac{(2c)d^2}{2c|K|}=\frac{d^2}{|K|}\leq2.
 \label{eq:weightfourbound}
\end{equation}
{The corresponding bounds for cyclic generalized bicycle codes were derived by Wang and Pryadko~\cite{wang2022distance}.}

\space
\section{Code search and exact distance verification}
\label{app:methods}

\subsection{Algebraic candidate generation}
\label{app:candidategeneration}

{
At fixed length $n$ and check weight $w$, we seek sparse support pairs with positive logical dimension $k$ and a large score $S=kd^2/n$.
To find new codes, we construct supports in a common quotient, modify known codes, or test supports on other cell groups.
In each case we determine $k$ before committing to a distance search. The weight-6 benchmarks in Fig.~\ref{fig:comparison} come from Ref.~\cite{liang2025twisted}.
The procedure builds on the algebraic framework for translation-invariant stabilizer codes~\cite{haah2013,liang2025twisted,liang2024extracting}.

Use the cell group $\Gamma$ and support polynomials $f,g$ of Sec.~\ref{sec:bbcodes}, with $N=|\Gamma|=lm=n/2$ and group algebra $A=\FF[\Gamma]$.
The possible cell groups are isomorphic to $\mathbb Z_a\times\mathbb Z_b$ with $a\mid b$ and $ab=N$, including the cyclic case $a=1$.
Each search selects group types and support sizes $w_f+w_g=w$ with $w_f,w_g\geq2$ according to its target.
A one-term support is a unit in $A$ and gives $k=0$.
If one support is empty and $k>0$, the corresponding block contains a weight-one logical operator.
Write $m_u$ for the monomial at cell $u\in\Gamma$, with $m_0=1$.

The algebraic constraint follows from the syndrome map $\sigma=H_Xe=F\a+G\b$, where $e=(\a,\b)^T\in\FF^{2N}$.
Assigning entries at $(u,v)$ to coefficients of $x^{-u}y^{-v}$ makes this map polynomial multiplication.
Its image is the ideal
\begin{equation}
 \lan f,g\ran=\{fa+gb:a,b\in A\},
\end{equation}
of dimension $\rank H_X$.
Thus Eq.~\eqref{eq:bbdimension} becomes
\begin{equation}
 k=2\dim_{\FF}\bigl(A/\lan f,g\ran\bigr).
 \label{eq:searchdimension}
\end{equation}
This lets us constrain $k$ before estimating the distance.

\paragraph{Generating candidates in a common quotient.}
Choose a proper ideal $J\subsetneq A$ and seek sparse $f,g\in J$.
Both polynomials then vanish in the nonzero quotient $\mathcal Q=A/J$, giving
\begin{equation}
 \begin{aligned}
 \lan f,g\ran\subseteq J&\Longrightarrow A/\lan f,g\ran\twoheadrightarrow\mathcal Q,\\
 k&\geq2\dim_{\FF}\mathcal Q>0.
 \end{aligned}
 \label{eq:candidatequotient}
\end{equation}
The target ideal $J$ need not equal $\lan f,g\ran$.
For a cyclic group of order $N$, we choose a nonconstant divisor $h(z)$ of $z^N+1$ and require $f,g$ to vanish modulo $h$.
Then $k\geq2\deg h$, while the exact dimension is $k=2\deg\gcd(f,g,z^N+1)$.
We sample powers and products of irreducible period factors, retaining their multiplicities; for noncyclic groups, we use factors along coordinate and other group directions.

To find sparse polynomials in $J$, let $v_u$ be the binary coordinate vector of $m_u$ in $\mathcal Q$.
For a support of $r$ terms, anchor one position at the origin and split the other $r-1$ positions into disjoint sets $L,R\subseteq\Gamma\setminus\{0\}$:
\begin{equation}
 \begin{aligned}
 |L|&=\lfloor(r-1)/2\rfloor,\qquad |R|=r-1-|L|,\\
 \bigoplus_{u\in L}v_u
 &=v_0\oplus\bigoplus_{u\in R}v_u.
 \end{aligned}
 \label{eq:candidatematch}
\end{equation}
The XOR equality makes $1+\sum_{u\in L\cup R}m_u$ vanish in $\mathcal Q$.
We store left-half signatures in a lookup table and match right-half signatures XOR $v_0$.
Distinct positions may have equal residues; repeated positions are rejected because their terms cancel.
Anchoring preserves ideal membership because translation is multiplication by a unit.
Some searches sample both halves. Others enumerate all combinations for a half when they fit within its budget and sample larger sets.
The sampled searches limit the number of supports stored for each signature and the number of matches returned, so they can miss valid supports.
We draw supports of sizes $w_f,w_g$ from the same quotient; they may share offsets because they act on different data blocks.

A variant first samples $f$ and uses $\mathcal Q_f=A/\lan f\ran$ or a further quotient $A/(\lan f\ran+J_0)$, where $J_0$ supplies additional target relations.
If the chosen quotient is nonzero, the same zero-relation search finds $g$ in $\lan f\ran$ or $\lan f\ran+J_0$, respectively.
The searches at weights ten, twelve, and fourteen use this framework.
We also use known codes as seeds. In a cyclic weight-14 search, we compute the common divisor $h=\gcd(f,g,z^N+1)$ of an existing pair. We keep one support and generate a replacement for the other that vanishes modulo $h$. The new pair therefore encodes at least as many logical qubits as the seed.
At selected weight--length pairs with weights seven and nine, we combine quotient-based proposals with independent sampling of two anchored supports or a common-factor construction $f=pa$, $g=pb$.
The common-factor construction places both polynomials in $\lan p\ran$; all proposals undergo the finite-code checks below.

\paragraph{Modifying existing candidates.}
To explore further supports from a candidate pair, we use
\begin{equation}
 (f,g)\mapsto(f+hg,g),
 \qquad
 (f,g)\mapsto(f,g+hf).
 \label{eq:searchmoves}
\end{equation}
Taking $h\in A$ to be a monomial or a sum of two monomials adds one or two translates of one support to the other.
In a weight-12 search we also add up to three translates of a power $f^{2^j}$ to $g$, with $j=0,1,2,3$, and repeat the search with the blocks exchanged.
Each addition is a multiple of the fixed polynomial and preserves $\lan f,g\ran$, hence $k$. The resulting pair can have a different weight, connectivity, or distance.
For example, $\lan f+hg,g\ran=\lan f,g\ran$ because $f=(f+hg)+hg$.
For weights seven and nine, we also replace terms by a set with the same sum of residues in the target quotient.
This keeps the modified polynomials in $J$ but need not preserve $\lan f,g\ran$ or $k$.

\paragraph{Changing periods and lifting supports.}
To explore other lengths, we test existing supports with different cyclic periods, as in the weight-12 search. At weights 9 and 14, we also use a quotient map from a larger cell group onto the original one. Choosing a preimage for each support term gives a candidate on the larger group.
Changing the period changes the finite code, so weights, connectivity, and $k$ must be recomputed on the new group.

We reduce the supports using the periodic identifications and binary cancellation. We retain connected candidates of the requested weight with $k>0$.
The differences within each support, taken together, must generate $\Gamma$ for the code to be connected. We determine $k$ exactly from the finite check matrices or, for cyclic groups, from the polynomial gcd above.
To reduce duplicate tests, we use independent translations of the two supports, block exchange, and simultaneous inversion. Some searches also identify pairs related by other automorphisms of the cell group.
In the weight-14 searches that cap the dimension of the chosen quotient, Eq.~\eqref{eq:candidatequotient} still permits the full code to have a larger $k$ than twice that cap.
At selected lengths we enumerate all candidates in a specified family, such as the support pairs in a given dimension sector. A proof of optimality at fixed $(n,w)$ must also bound the scores attainable in every remaining family.
Appendix~\ref{app:candidatescreening} describes how we screen candidates for the exact distance calculation in Appendix~\ref{app:distanceverification}.
\par}

\subsection{Heuristic distance screening}
\label{app:candidatescreening}

{
We screen the candidates from Appendix~\ref{app:candidategeneration} to allocate distance-search effort and select codes for exact certification.

\paragraph{Finding upper bounds.}
We use random information sets (RIS) to find low-weight logical operators~\cite{pryadko2022,webster2026distance}.
After checking $H_Xz=0$ and $z\notin\row H_Z$, we retain the lightest verified witness, of weight $U$.
This gives $d\leq U$ and $S\leq S_U=kU^2/n$; failing to find a lighter witness gives no lower bound on $d$.

\paragraph{Allocating trials and testing score targets.}
The cumulative RIS budgets are $512$, $5{,}000$, $50{,}000$, $200{,}000$, and $B=2{,}000{,}000$ trials.
Let $R_w(m)$ be the largest current upper-bound score among weight-$w$ candidates of length $m$ that have reached $B$ trials, or zero if none have.
We continue refining a candidate of length $n$ while
\[
  S_U\geq T_w(n),\qquad T_w(n)=\max_{m\leq n}R_w(m).
\]
Ties are retained; a strict shortfall stops further RIS trials.
Candidates reaching $B$ can update $R_w$; lighter witnesses can change the reference scores and rankings.
This comparison is heuristic because both sides use upper bounds.

For targeted searches at weights nine and twelve, a candidate at a plotted length must improve on the verified score.
At an unplotted length, we seek a score above both the best known shorter-length score at the same weight and $95\%$ of the fitted value.
Final figure selection follows Appendix~\ref{app:selection}.
For any fixed target $S_*$, a witness satisfying $kU^2\leq nS_*$ rules out strict improvement by that candidate.
For example, at weight thirteen and $n=330$, the verified $[[330,48,29]]$ code gives $nS_*=48\cdot29^2$; a $k=40$ candidate needs $d\geq32$, so $U\leq31$ rules it out.

\paragraph{Passing to exact certification.}
Selected candidates pass to Appendix~\ref{app:distanceverification}, where a verified witness and exhaustive exclusion of lighter logical operators establish the exact distance.
Proving a maximum at fixed $(n,w)$ additionally requires a certified attaining code and bounds covering every competing group, support split, and logical dimension in the stated family.
Table~\ref{tab:figure1registry} lists the resulting constructions up to 360 data qubits, including their periods and supports.
\par}
\subsection{Exact distance verification}
\label{app:distanceverification}
\label{app:projectionlift}

{
Let $z_*$ be a candidate $Z$ logical operator from the screening in Appendix~\ref{app:candidatescreening}. On the finite check matrices of the selected construction, we verify
\begin{equation}
 H_Xz_*=0,\qquad z_*\notin\row H_Z.
 \label{eq:searchwitness}
\end{equation}
We test row-space membership by binary row reduction. The witness weight $U=\wt(z_*)$ gives $d_Z\le U$. To establish equality, we must exclude every nontrivial $Z$ logical operator of weight at most $D=U-1$. If both check kernels contain only even-weight vectors, as verified on the finite matrices, we may use $D=U-2$ for even $U\ge4$ (Theorem~\ref{thm:evendistance}). In general, interchanging $X$ and $Z$ gives $d_X$, and $d=\min(d_X,d_Z)$. For the BB constructions considered here, the weight-preserving sector exchange of Sec.~\ref{sec:bbcodes} gives $d_X=d_Z$, so one sector suffices.
\par}

Hu and Zhang used artificial intelligence to develop structure-specific distance-certification searches, including searches adapted to the translation symmetries of bicycle codes~\cite{hu2026agent}.
We likewise used artificial intelligence to assist in developing our distance-certification method, which exploits translation symmetry through parity projection and exhaustive lifting.

{

In $H_X$, rows index $X$ checks and columns index physical qubits. Algorithm~\ref{alg:projectionlift} reduces the check matrix, solves for projected parity patterns, and then solves the original constraints for their physical lifts. Lemma~\ref{lem:distance_reduction} justifies the matrix reduction, and the completeness argument below establishes the exact-distance certificate. All matrix sums and products are over $\mathbb F_2$.
\par}

{
Recall from Sec.~\ref{sec:bbcodes} that $\Gamma=\mathbb Z^2/\lan(l,s),(0,m)\ran$ is the finite group of lattice cells under translation, with $N=|\Gamma|=lm=n/2$ and boundary twist $s$. Choose a subgroup $T\le\Gamma$, with $q=|T|$. Partition the rows and the columns within each data block by these translations, which leave the block label unchanged. Choose one representative $r_i$ or $c_j$ from each row or column group and define
\begin{equation}
 \begin{aligned}
 R_i&=\{r_i+\tau:\tau\in T\},&
 C_j&=\{c_j+\tau:\tau\in T\},\\
 Q_{i,r}&=\mathbf{1}_{r\in R_i},&
 P_{j,c}&=\mathbf{1}_{c\in C_j}.
 \end{aligned}
 \label{eq:distance_grouping}
\end{equation}
Here $i,j$ label row and column groups, $r,c$ label original rows and columns, and $\mathbf{1}$ is the indicator.
Each $R_i$ and $C_j$ contains $q$ original row or column indices, respectively, giving $N/q$ row groups and $2N/q$ column groups.
The matrices $Q\in\mathbb F_2^{(N/q)\times N}$ and $P\in\mathbb F_2^{(2N/q)\times2N}$ give row-group sums through $QH_X$ and column-group sums through $H_XP^{\mathsf T}$, respectively. The construction in Lemma~\ref{lem:distance_reduction} changes the matrix sizes as
\[
 \underbrace{H_X}_{N\times 2N}
 \xrightarrow{\text{column parity}}
 \underbrace{H_XP^{\mathsf T}}_{N\times(2N/q)}
 \xrightarrow{\text{one row per }R_i}
 \underbrace{\widetilde H_X}_{(N/q)\times(2N/q)}.
\]

Related parity projections for quasi-cyclic codes and their weight bounds appear in Ref.~\cite{usatyuk2024cyclicprojection}.

\begin{bboptlemma}[Column parity under translations]
\label{lem:distance_reduction}
Assume $[H_X]_{r+\tau,c+\tau}=[H_X]_{r,c}$ for $\tau\in T$. Then $H_XP^{\mathsf T}$ has identical rows within each $R_i$. Keeping one row per group defines $\widetilde H_X=(h_{i,j})$, which satisfies
\begin{equation}
 H_XP^{\mathsf T}=Q^{\mathsf T}\widetilde H_X,\qquad
 QH_X=\widetilde H_XP.
 \label{eq:distance_intertwining}
\end{equation}
For $p=Pz$,
\begin{equation}
 H_Xz=0\quad\Longrightarrow\quad
 \widetilde H_Xp=0,\qquad \wt(p)\le\wt(z).
 \label{eq:orbitparitycheck}
\end{equation}
\end{bboptlemma}

\begin{proof}
For $r\in R_i$ and $c\in C_j$, we have $C_j=c+T$ and $R_i=r-T$. Translation invariance gives
\begin{equation}
 \bigoplus_{c'\in C_j}[H_X]_{r,c'}
 =\bigoplus_{\tau\in T}[H_X]_{r-\tau,c}
 =\bigoplus_{r'\in R_i}[H_X]_{r',c}.
 \label{eq:distance_columnmerge}
\end{equation}
The left sum is independent of $c$, and the right sum of $r$; hence both equal $h_{i,j}$. This proves the identical rows and both matrix identities. The second identity yields $\widetilde H_XPz=QH_Xz$. Each nonzero parity bit requires at least one nonzero physical bit, proving the weight bound.
\end{proof}
The argument depends only on the translation group, so it applies to any period lattice, including twisted boundaries. Numerical index gaps need not be constant.

\par}

{
Algorithm~\ref{alg:projectionlift} makes the two linear solves explicit: the first generates projected parity patterns, and the second recovers their physical lifts. It is written over $\mathbb F_2$; the implementation variants discussed below reduce the enumeration or use alternative coordinates for the same lifting constraints.
\par}

\newcounter{distancealgorithm}
\noindent\begin{minipage}{\linewidth}
{\small
\hrule\smallskip
\refstepcounter{distancealgorithm}\label{alg:projectionlift}
\textbf{Algorithm \thedistancealgorithm.\quad Exact-distance verification by projection and lifting}\par
\textbf{Input}\quad Binary checks $H_X,H_Z$, a translation subgroup $T$, and a verified $Z$ logical operator $z_*$ of weight $U$.\\
\textbf{Output}\quad A lighter $Z$ logical operator or a certificate that $d_Z=U$.\par
\begin{enumerate}[label=\arabic*.,ref=\arabic*,leftmargin=2.5em,nosep]
\item\label{step:distance_cutoff} Set $D\gets U-1$ (or $U-2$ under the even-weight condition above).
\item Form $R_i,C_j,P,Q$ using Eq.~\eqref{eq:distance_grouping}.
\item\label{step:distance_reduce} Compute $H_XP^{\mathsf T}$ and retain row $r_i$ from each $R_i$ to obtain $\widetilde H_X$.
\item\label{step:distance_reducedsolve} \textbf{First solve:} row-reduce $\widetilde H_Xp=0$ and obtain a kernel basis $u_1,\ldots,u_\mu$.
\item\label{step:distance_projectedloop} \textbf{for} every $\beta\in\mathbb F_2^\mu$, including $\beta=0$, \textbf{do}
\item\label{step:distance_projectedfilter} \hspace*{1em}Set $p\gets\sum_{\ell=1}^\mu\beta_\ell u_\ell$. \textbf{If} $\wt(p)>D$, \textbf{continue}.
\item\label{step:distance_odd} \hspace*{1em}Set $O\gets\{j:p_j=1\}$.
\item\label{step:distance_even} \hspace*{1em}\textbf{for} every $E\subseteq\{j:p_j=0\}$ with $|O|+2|E|\le D$, including $E=\varnothing$, \textbf{do}
\item\label{step:distance_support} \hspace*{2em}Set $S\gets\bigcup_{j\in O\cup E}C_j$.
\item\label{step:distance_physicalsolve} \hspace*{2em}\textbf{Second solve:} row-reduce $\begin{pmatrix}H_X[:,S]\\P[:,S]\end{pmatrix}z_S=\begin{pmatrix}0\\p\end{pmatrix}$. \textbf{If} inconsistent, \textbf{continue}.
\item\label{step:distance_physicalbasis} \hspace*{2em}Obtain a particular solution $z_S^{(0)}$ and a homogeneous basis $v_1,\ldots,v_\nu$.
\item\label{step:distance_liftloop} \hspace*{2em}\textbf{for} every $\alpha\in\mathbb F_2^\nu$ \textbf{do}
\item\label{step:distance_reconstruct} \hspace*{3em}Set $z_S\gets z_S^{(0)}+\sum_{\ell=1}^\nu\alpha_\ell v_\ell$ and extend by zeros to obtain $z$.
\item\label{step:distance_filter} \hspace*{3em}\textbf{If} $\wt(z)>D$ or $z_{C_j}=0$ for some $j\in E$, \textbf{continue}.
\item\label{step:distance_logical} \hspace*{3em}\textbf{If} $z\notin\row H_Z$, \textbf{return} $z$.
\item \hspace*{2em}\textbf{end for}
\item \hspace*{1em}\textbf{end for}
\item \textbf{end for}
\item\label{step:distance_certificate} \textbf{return} the certificate $d_Z=U$ after all loops have completed.
\end{enumerate}
\smallskip\hrule
}\end{minipage}\par

{
Steps~\ref{step:distance_reduce}--\ref{step:distance_projectedfilter} construct the smaller matrix and perform the first solve. Here $\mu=\dim\ker\widetilde H_X$, so expanding its kernel basis generates every projected solution; only those with $\wt(p)\le D$ proceed to lifting. The zero pattern must be included. Even when $\wt(p)=0$, a physical lift $z$ may be nonzero, with an even number of selected qubits in each occupied column group.

Some verifiers replace this kernel expansion by two-block solves. Write $\widetilde H_X=(\widetilde H_A\mid\widetilde H_B)$ and $p=(p_A,p_B)$. Enumerate the block with fewer nonzero parity bits and solve for the other block:
\begin{equation}
 \begin{array}{lll}
 \text{choose }p_A,&\widetilde H_Bp_B=\widetilde H_Ap_A,&\wt(p_A)\le\wt(p_B),\\
 \text{choose }p_B,&\widetilde H_Ap_A=\widetilde H_Bp_B,&\wt(p_B)<\wt(p_A).
 \end{array}
 \label{eq:distance_twoblocks}
\end{equation}
The chosen block has weight at most $\lfloor D/2\rfloor$. In each pass, reuse the row reduction of the opposite block, enumerate all its affine solutions, and retain $\wt(p_A)+\wt(p_B)\le D$ with the indicated tie rule.
Together, the two passes cover every reduced solution of total weight at most $D$, without overlap; a chosen block may be zero while the other is nonzero. Other implementations generate $P(\ker H_X)$ directly by projecting a basis of the original kernel. This subspace of $\ker\widetilde H_X$ contains every physically liftable parity pattern, so it also preserves completeness.

Steps~\ref{step:distance_odd}--\ref{step:distance_support} expand each parity pattern into choices of occupied column groups. The groups in $O$ have odd parity. The set $E\subseteq\{j:p_j=0\}$ selects the even-parity column groups that the lift must occupy, requiring $z_{C_j}\ne0$ for each $j\in E$. Here $z$ represents a candidate $Z$ logical operator on the original physical qubits. The choice $E=\varnothing$ is also allowed. Each group in $O$ contributes at least one nonzero bit and each group in $E$ at least two. Hence only choices satisfying
\begin{equation}
 |O|+2|E|\le D
 \label{eq:distance_groupbudget}
\end{equation}
can contain an admissible lift. For each such choice, $S=\bigcup_{j\in O\cup E}C_j$ contains all allowed physical columns.

Steps~\ref{step:distance_physicalsolve}--\ref{step:distance_reconstruct} perform the second solve on these original columns:
\begin{equation}
 \begin{pmatrix}H_X[:,S]\\P[:,S]\end{pmatrix}z_S
 =\begin{pmatrix}0\\p\end{pmatrix},\qquad z_{S^c}=0.
 \label{eq:orbitphysicallift}
\end{equation}
Here $[:,S]$ selects columns in $S$. The first block enforces the original checks, the second fixes the group parities, and zero extension sets all other physical bits to zero. Inconsistent systems are discarded. For a consistent system, binary row reduction gives a particular solution $z_S^{(0)}$ and a basis $v_1,\ldots,v_\nu$ of its homogeneous solution space.
All physical assignments for this $(p,E)$ are obtained from
\begin{equation}
 z_S=z_S^{(0)}+\sum_{\ell=1}^\nu\alpha_\ell v_\ell,
 \qquad \alpha\in\mathbb F_2^\nu.
 \label{eq:distance_alllifts}
\end{equation}
To certify exclusion, all affine solutions must be considered or rigorously excluded; a single particular solution does not suffice. If $\nu=0$, the particular solution is the only one. The archived verifiers can implement this solve in local layer or finite-field coordinates, including $\mathbb F_4$ for three-column groups and $\mathbb F_{16}$ for five-column groups; Eq.~\eqref{eq:orbitphysicallift} states the physical constraints in a common binary form.

Steps~\ref{step:distance_filter}--\ref{step:distance_logical} retain only
\begin{equation}
 z_{C_j}\ne0\quad(j\in E),\qquad
 \wt(z)\le D,\qquad z\notin\row H_Z.
 \label{eq:distance_liftfilters}
\end{equation}
The quantity $|O|+2|E|$ only bounds the physical weight from below, so the actual weight must still be checked after lifting. A returned vector is a lighter witness; only completion of every loop yields an exact-distance certificate.

If the search returns a lighter logical operator, lower $U$ to its weight and repeat Algorithm~\ref{alg:projectionlift}.

To verify completeness, take any $z$ with $H_Xz=0$ and $\wt(z)\le D$. Equation~\eqref{eq:orbitparitycheck} gives $p=Pz\in\ker\widetilde H_X$ with $\wt(p)\le D$, so the first solve enumerates $p$. For its occupied even groups $E=\{j:p_j=0,\ z_{C_j}\ne0\}$, we have
\[
 |O|+2|E|\le\wt(z)\le D,\qquad z_{S^c}=0.
\]
Thus this $E$ is enumerated, and $z_S$ satisfies the lifting constraints in Eq.~\eqref{eq:orbitphysicallift}. It appears among the affine solutions in Eq.~\eqref{eq:distance_alllifts} and passes the occupancy and weight tests. This includes $p=0$ and $E=\varnothing$. The final row-space test accepts $z$ exactly when it is a nontrivial logical operator. Conversely, every returned vector satisfies the original checks and the filters in Eq.~\eqref{eq:distance_liftfilters}. Exhausting the search therefore excludes all nontrivial $Z$ logical operators of weight at most $D$, giving $d_Z\ge U$ with the cutoff conditions stated above. The verified witness gives $d_Z\le U$, hence $d_Z=U$; the stated sector exchange then gives $d=U$.

Simultaneous translations of the two data blocks preserve weight and both stabilizer row spaces, and bijectively map physical lifts between translated patterns $p$. It therefore suffices to lift one representative of each translation class when testing for the existence of a low-weight logical operator. When identifying translated choices of $E$ at fixed $p$, only translations leaving $p$ unchanged may be used. These symmetry reductions preserve the exclusion result without enumerating every translated physical vector.
\par}

{
The projection-and-lifting verifiers use groups of two, three, four, five, or seven columns, depending on the construction. For each construction, the accompanying verification records provide logical witnesses, replay instructions, and the scope of the completed exclusion searches.
\par}
\space

{The verification records for Table~\ref{tab:figure1registry} associate each construction with an attaining logical operator and an exhaustive exclusion at the corresponding cutoff. We match these records by the two supports and the signed periods, since different constructions can share the same parameters. The record audit checks the inputs and coverage of completed searches. Replaying a search repeats the exclusion computation.
\par}

\space
\section{Literature benchmarks}
\label{app:fixedweight}

{
The comparisons in Fig.~\ref{fig:fixedweight} and against Bicycle Race hold the maximum check weight fixed. A broader literature sample records the rate and distance tradeoffs of other code families across check weights.
\par}

\subsection{Comparison at weights nine and twelve}

{
We match codes by their maximum binary check weight $w=\max(w_X,w_Z)$, with $w_X$ and $w_Z$ the largest row weights of $H_X$ and $H_Z$, respectively.
Fig.~\ref{fig:fixedweight} combines 45 BB points from Table~\ref{tab:figure1registry} with 39 literature records with at most $4{,}000$ data qubits.
Table~\ref{tab:fixedweight} lists the 16 literature benchmarks at weight $9$ and the 23 at weight $12$. Of these, nine and six, respectively, use fewer than 300 data qubits.
The comparison uses a representative selection of published instances. Each score or score bound follows the distance value or bound given by its source, and decimal bounds are rounded outward. We count repeated reports of the same record once and retain separate records that share a parameter tuple.
\par}

{
The sample includes lifted-product codes over $\mathbb Z_\ell\rtimes\mathbb Z_m$ (ZSZ-LP) and coset lifted-product codes (Coset LP).
Other labels stand for codes based on affine permutation matrices (APM), circulant permutation matrices (CPM), pair partitions (PP), hypergraph products (HGP), and dual-containing quasi-dyadic matrices (DC-QD).
\par}

{
The selection combines the weight-$9$ and weight-$12$ entries in the literature snapshot, rows B13, B15, and B23 of Table~\ref{tab:literaturebenchmark}, and twelve additional CSS instances from arXiv:2609.30069v1 of Ref.~\cite{lee2026design}.
The additions comprise eight rows with $L=12$ from Table~VIII, the $n=1068$ and $n=3684$ examples in Fig.~6 and Appendix E.2, and both weight-$9$ CSS parents in Table~V.
For the circulant matrices, $L$ is the row weight and $J$ the column weight. All ten rows with $L=12$ in Table~VIII are represented, including C20 and B23, which were already in the comparison. B23 lists both sources for the reported parameters. C82, with $n=320$, $k=64$, and $d\leq12$, is a separate construction from C71, which has $d=14$.
We exclude the non-CSS codes in Table~VII and the folded partners in Table~V. We also omit the $n=948$ point in Fig.~10 because its logical dimension is unspecified.
For the $n=1068$ benchmark we retain the lower bound $d\geq26$, and for the $n=3684$ benchmark we use the source's reported value $d=24$.
The displayed distances for W9-15 and W12-13 through W12-14, and the distance for the supplementary record F085, follow their corresponding verification records.
\par}

\begingroup\small
\setlength{\tabcolsep}{5pt}
\setlength{\LTcapwidth}{\textwidth}
\renewcommand{\arraystretch}{1.04}
\begin{longtable}{lclrrlll}
\caption{{External benchmarks in Fig.~\ref{fig:fixedweight}. C01--C71 retain the literature snapshot identifiers, and C72--C83 identify records added for this comparison. The three B identifiers also appear in Table~\ref{tab:literaturebenchmark}.}}\label{tab:fixedweight}\\
\toprule ID & $w$ & Family & $n$ & $k$ & Distance & $S$ or bound & Source\\\midrule\endfirsthead
\toprule ID & $w$ & Family & $n$ & $k$ & Distance & $S$ or bound & Source\\\midrule\endhead
\midrule\multicolumn{8}{r}{Continued on next page}\\\endfoot
\bottomrule\endlastfoot
C34 & 9 & Bicycle Race & 120 & 24 & $d=10$ & $20.00$ & \cite{lee2026bicycle} \\
C35 & 9 & Bicycle Race & 126 & 16 & $d=14$ & $24.89$ & \cite{lee2026bicycle} \\
C01 & 9 & Mitten & 150 & 30 & $d=10$ & $20.00$ & \cite{bhardwaj2026} \\
C05 & 9 & ZSZ-LP & 160 & 32 & $d=10$ & $20.00$ & \cite{hong2026zszh} \\
C02 & 9 & Mitten & 200 & 40 & $d=12$ & $28.80$ & \cite{bhardwaj2026} \\
C33 & 9 & Coset LP & 224 & 12 & $d\leq21$ & $\leq23.63$ & \cite{rajpurohit2026coset} \\
C06 & 9 & ZSZ-LP & 240 & 48 & $d=12$ & $28.80$ & \cite{hong2026zszh} \\
C31 & 9 & Coset LP & 252 & 16 & $d=18$ & $20.57$ & \cite{rajpurohit2026coset} \\
C32 & 9 & Coset LP & 288 & 16 & $d=20$ & $22.22$ & \cite{rajpurohit2026coset} \\
C70 & 9 & Mitten & 300 & 60 & $d=14$ & $39.20$ & \cite{bhardwaj2026} \\
C71 & 9 & ZSZ-LP & 320 & 64 & $d=14$ & $39.20$ & \cite{hong2026zszh} \\
C82 & 9 & ZSZ-LP & 320 & 64 & $d\leq12$ & $\leq28.80$ & \cite{lee2026design} \\
C03 & 9 & Mitten & 540 & 108 & $d=18$ & $64.80$ & \cite{bhardwaj2026} \\
C83 & 9 & ZSZ-LP & 550 & 110 & $d\leq18$ & $\leq64.80$ & \cite{lee2026design} \\
C07 & 9 & ZSZ-LP & 775 & 155 & $d\leq22$ & $\leq96.80$ & \cite{hong2026zszh} \\
C04 & 9 & Mitten & 975 & 195 & $d\leq24$ & $\leq115.20$ & \cite{bhardwaj2026} \\
C08 & 12 & GALA & 132 & 30 & $d=12$ & $32.73$ & \cite{yang2026gala} \\
B13 & 12 & HGP & 242 & 98 & $d=3$ & $3.64$ & \cite{quintavalle2023} \\
C11 & 12 & Cornucopia & 252 & 130 & $d=6$ & $18.57$ & \cite{lu2026cornucopia} \\
C63 & 12 & DC-QD & 256 & 128 & $d\leq6$ & $\leq18.00$ & \cite{baldelli2026dual} \\
B23 & 12 & CPM / PP & 276 & 98 & $d=14$ & $69.59$ & \cite{okada2026pairpartition,lee2026design} \\
B15 & 12 & HGP & 288 & 98 & $d=4$ & $5.44$ & \cite{quintavalle2023} \\
C72 & 12 & CPM / PP & 372 & 130 & $d=16$ & $89.46$ & \cite{lee2026design} \\
C73 & 12 & CPM / PP & 444 & 154 & $d=18$ & $112.38$ & \cite{lee2026design} \\
C74 & 12 & CPM / PP & 492 & 170 & $d=20$ & $138.21$ & \cite{lee2026design} \\
C75 & 12 & CPM / PP & 516 & 178 & $d=20$ & $137.98$ & \cite{lee2026design} \\
C09 & 12 & GALA & 672 & 336 & $d=12$ & $72.00$ & \cite{yang2026gala} \\
C76 & 12 & CPM / PP & 708 & 242 & $d=22$ & $165.44$ & \cite{lee2026design} \\
C77 & 12 & CPM / PP & 876 & 298 & $d=22$ & $164.65$ & \cite{lee2026design} \\
C12 & 12 & Cornucopia & 1044 & 526 & $d=12$ & $72.55$ & \cite{lu2026cornucopia} \\
C80 & 12 & CPM / PP & 1068 & 362 & $d\geq26$ & $\geq229.13$ & \cite{lee2026design} \\
C14 & 12 & APM & 1152 & 580 & $d\leq12$ & $\leq72.50$ & \cite{zhao2026ultrahigh} \\
C78 & 12 & CPM / PP & 1356 & 682 & $d=14$ & $98.58$ & \cite{lee2026design} \\
C20 & 12 & CPM / PP & 2004 & 1006 & $d=16$ & $128.51$ & \cite{lee2026design} \\
C10 & 12 & GALA & 2232 & 1120 & $d=16$ & $128.46$ & \cite{yang2026gala} \\
C13 & 12 & Cornucopia & 2304 & 1156 & $d=16$ & $128.44$ & \cite{lu2026cornucopia} \\
C15 & 12 & APM & 2304 & 1156 & $d\leq14$ & $\leq98.35$ & \cite{zhao2026ultrahigh} \\
C79 & 12 & CPM / PP & 2676 & 1342 & $d=18$ & $162.48$ & \cite{lee2026design} \\
C81 & 12 & CPM / PP & 3684 & 1234 & $d=24$ & $192.94$ & \cite{lee2026design} \\
\end{longtable}
\endgroup

\subsection{Comparison with Bicycle Race}

{
We compare the 66 BB points at weights $6$ through $9$ with the Bicycle Race database at the same check weight, using the reported distances in snapshot \texttt{aed705a}~\cite{lee2026database}.
The weight-$6$ points come from Ref.~\cite{liang2025twisted}. The remaining 49 come from our search.
Table~\ref{tab:bicyclerace-snapshot} counts distinct database triples $(n,k,d)$ at each weight and identifies how many displayed codes have a database counterpart that uses no more data qubits, encodes at least as many logical qubits, and has at least as large a reported distance, with at least one strict inequality.
The snapshot has no entries at weights $10$ through $14$.
\par}

\begin{table}[ht]
\centering
\begin{tabular}{rrrr}\toprule
$w$ & Displayed BB codes & Distinct database triples & \shortstack{BB codes improved on\\by a database entry}\\\midrule
6 & 17 &  56 & 0\\
7 & 15 & 268 & 1\\
8 & 13 & 203 & 0\\
9 & 21 & 462 & 0\\\bottomrule
\end{tabular}
\caption{{Comparison with the Bicycle Race snapshot at matched check weight. The last column counts displayed BB codes strictly improved on by at least one database entry.}}
\label{tab:bicyclerace-snapshot}
\end{table}

\subsection{Benchmarks across check weights}
\label{app:literaturebenchmark}

{
Table~\ref{tab:literaturebenchmark} collects 27 published instances across several check weights. It samples different constructions and distance evidence. The matched-weight results in Fig.~\ref{fig:fixedweight} use the selection described above.
We use the versions of the cited sources checked on October 16, 2026.
\par}

{
The bicycle-code entries are examples A1--A5 in Appendix B of Panteleev and Kalachev (PK)~\cite{pk2021}, rows 1, 2, and 9 of Table~1, row 1 of Table~2, and row 3 of Table~3 of Lu, Yang, and Guo (Lu)~\cite{lu2026weight8}, and the $n=144$ example in Table~7 of Symons, Rajput, and Browne (SRB)~\cite{symons2025covers}.
We also include the six $n<300$ hypergraph-product examples in Table~2 of Quintavalle, Webster, and Vasmer (QWV)~\cite{quintavalle2023}, the two $n<300$ weight-reduced codes in Table~IV of Sabo \emph{et al.}~\cite{sabo2024}, and the four undaggered $n<300$ entries in Table~I of version 4 of Okada and Kasai (OK)~\cite{okada2026pairpartition}.
The last four entries come from Proposition 4.1 of Liu~\cite{liu2026group} and the three BCH memory examples in the supplement of Brun \emph{et al.}~\cite{brun2015}.
\par}

\begingroup\small
\setlength{\tabcolsep}{5pt}
\setlength{\LTcapwidth}{\textwidth}
\renewcommand{\arraystretch}{1.08}
\begin{longtable}{llrrlrrl}
\caption{{Broader sample of CSS benchmarks. The score $S$ follows the stated distance or bound, with decimal bounds rounded outward. The hypergraph-product distances and the BCH lower bounds have the independent checks described below.}}\label{tab:literaturebenchmark}\\
\toprule ID & Source & $n$ & $k$ & Distance & $w_X$ & $w_Z$ & $S$ or bound\\\midrule\endfirsthead
\toprule ID & Source & $n$ & $k$ & Distance & $w_X$ & $w_Z$ & $S$ or bound\\\midrule\endhead
\midrule\multicolumn{8}{r}{Continued on next page}\\\endfoot
\bottomrule\endlastfoot
B01 & PK & 254 & 28 & $14\leq d\leq20$ & 10 & 10 & $[21.60,44.10]$ \\
B02 & PK & 126 & 28 & $d=8$ & 10 & 10 & $14.22$ \\
B03 & PK & 48 & 6 & $d=8$ & 8 & 8 & $8.00$ \\
B04 & PK & 46 & 2 & $d=9$ & 8 & 8 & $3.52$ \\
B05 & PK & 180 & 10 & $15\leq d\leq18$ & 8 & 8 & $[12.50,18.00]$ \\
B06 & Lu & 144 & 16 & $d=10$ & 8 & 8 & $11.11$ \\
B07 & Lu & 144 & 10 & $d=12$ & 8 & 8 & $10.00$ \\
B08 & Lu & 144 & 6 & $d\geq15$ & 8 & 8 & $\geq9.37$ \\
B09 & Lu & 72 & 14 & $d=8$ & 8 & 8 & $12.44$ \\
B10 & Lu & 200 & 20 & $d=9$ & 8 & 8 & $8.10$ \\
B11 & SRB & 144 & 14 & $d=14$ & 8 & 8 & $19.06$ \\
B12 & QWV & 98 & 32 & $d=3$ & 8 & 8 & $2.94$ \\
B13 & QWV & 242 & 98 & $d=3$ & 12 & 12 & $3.64$ \\
B14 & QWV & 98 & 18 & $d=4$ & 8 & 8 & $2.94$ \\
B15 & QWV & 288 & 98 & $d=4$ & 12 & 12 & $5.44$ \\
B16 & QWV & 200 & 18 & $d=5$ & 8 & 8 & $2.25$ \\
B17 & QWV & 242 & 32 & $d=5$ & 16 & 16 & $3.31$ \\
B18 & Sabo & 175 & 19 & $d\leq10$ & 7 & 7 & $\leq10.86$ \\
B19 & Sabo & 225 & 21 & $d\leq12$ & 7 & 7 & $\leq13.44$ \\
B20 & OK & 232 & 62 & $d=12$ & 8 & 8 & $38.48$ \\
B21 & OK & 248 & 66 & $d=12$ & 8 & 8 & $38.32$ \\
B22 & OK & 296 & 78 & $d=12$ & 8 & 8 & $37.95$ \\
B23 & OK & 276 & 98 & $d=14$ & 12 & 12 & $69.59$ \\
B24 & Liu & 144 & 16 & $d=12$ & 8 & 8 & $16.00$ \\
B25 & Brun & 89 & 23 & $d\geq9$ & 32 & 32 & $\geq20.93$ \\
B26 & Brun & 127 & 57 & $d\geq11$ & 48 & 48 & $\geq54.30$ \\
B27 & Brun & 255 & 143 & $d\geq15$ & 96 & 96 & $\geq126.17$ \\
\end{longtable}
\endgroup

{
We verify the ranks, row weights, and CSS commutation of the reconstructed matrices. For the bicycle entries, the published supports and periods give $H_X=(F\mid G)$ and $H_Z=(G^T\mid F^T)$, with the left and right regular actions on $A_4\times C_6$ for the nonabelian example. For the lifted-product definitions we retain the source's monomial base matrices and lift sizes, and for the Okada--Kasai codes we use the published arrays $E_X,E_Z$. In the latter convention, an exponent $e$ connects local row $a$ to column $a-e\pmod P$.
\par}

{
The hypergraph-product entries use full-row-rank classical seeds $H$. Setting $B=H^T H$ gives checks
\begin{equation}
H_X=(B\otimes I\mid I\otimes B^T),\qquad
H_Z=(I\otimes B\mid B^T\otimes I).
\end{equation}
We enumerate the six classical kernels and use the symmetric product theorem to determine the listed quantum distances.
\par}

{
For each BCH example, let $g(x)$ be the classical generator in the Brun supplement, $h(x)=(x^n+1)/g(x)$, and $h^*(x)=x^{\deg h}h(x^{-1})$.
The coefficient vectors of $x^j h^*(x)$ for $0\leq j<\deg g$ form both $H_X$ and $H_Z$.
Polynomial division, rank, and self-orthogonality checks verify the CSS construction.
We check consecutive roots of each source polynomial in the corresponding finite field, obtaining $d\geq9$, $d\geq11$, and $d\geq15$ from the BCH bound~\cite{grassl1999bch}. The three resulting check matrices have row weights $32$, $48$, and $96$, respectively.
\par}

{
For the remaining entries, the distance evidence comes from the cited sources. The literature audit records the matrix checks, reported distance evidence, and resulting score bounds.
\par}
\space
\space
\section{Circuit construction, noise, and decoding}
\label{app:ler_simulation}

\subsection{Circuit construction and selection}
\label{app:circuits}

Table~\ref{tab:F-supports} gives the boundary parameters $(\ell,m,s)$ and the ordered monomials of $f$ and $g$ for each of the seven $n=120$ BB codes.
At weights 6 and 9, the memory simulations use alternative constructions with the same $[[n,k,d]]$ as the representatives in Table~\ref{tab:figure1registry}.
The order labels the corresponding translations $A_i$ and $B_j$ in Table~\ref{tab:F-circuits}, with $x^\ell y^s=1$ and $y^m=1$.
For an $X$ check, $A_i$ addresses the left data block and $B_j$ the right.
For a $Z$ check, the data blocks are exchanged and the translations are inverted, as in $H_X=(F\mid G)$ and $H_Z=(G^T\mid F^T)$.
Each of the 60 ancillas of a given check type follows the same layer sequence translated to its own cell.

\begin{table}[htbp]
\centering\footnotesize\setlength{\tabcolsep}{4pt}
\caption{Code parameters and ordered polynomial supports.
Summing each ordered list over $\mathbb Z_2$ gives $f$ or $g$.}
\label{tab:F-supports}
\begin{tabular}{llll}\toprule
$[[n,k,d]]$ & $(\ell,m,s)$ & Ordered $f$ monomials & Ordered $g$ monomials\\\midrule
$[[120,8,12]]$ & $(1,60,0)$ & $1,y,y^{4}$ & $1,y^{9},y^{22}$ \\
$[[120,8,13]]$ & $(1,60,0)$ & $1,y,y^{4}$ & $1,y^{5},y^{21},y^{37}$ \\
$[[120,18,12]]$ & $(2,30,0)$ & $1,y,y^{3},xy^{5}$ & $1,y^{4},y^{13},xy^{23}$ \\
$[[120,16,13]]$ & $(30,2,0)$ & $1,x,x^{4}y$ & $1,x^{5}y,x^{6},x^{11},x^{15},x^{17}y$ \\
$[[120,18,14]]$ & $(2,30,0)$ & $1,y,y^{3},xy^{5}$ & $1,y,y^{12},y^{26},xy^{5},xy^{13}$ \\
$[[120,24,12]]$ & $(2,30,0)$ & $1,y^{6},y^{17},xy^{3},xy^{16}$ & $1,y^{4},y^{16},xy^{9},xy^{19},xy^{28}$ \\
$[[120,22,14]]$ & $(2,30,0)$ & $1,y^{5},xy^{2},xy^{23}$ & $1,y,y^{3},y^{9},xy^{11},xy^{21},xy^{25},xy^{28}$ \\
\bottomrule\end{tabular}
\end{table}

\begin{table}[htbp]
\centering\footnotesize\setlength{\tabcolsep}{5pt}
\caption{Selected syndrome-extraction circuits.
Numbered columns within each circuit indicate parallel CNOT layers, with the $X$ and $Z$ sequences aligned vertically.
$\circ$ denotes an empty ancilla slot; pale dashes mark layers beyond that circuit's depth.
Depth excludes preparation and measurement.}
\label{tab:F-circuits}
\begin{tabular}{lccl}\toprule
$[[n,k,d]]$ & Weight & Depth & Circuit\\
 & & & {\setlength{\tabcolsep}{0pt}\begin{tabular}{@{}l*{13}{c}@{}}\makebox[20pt][l]{\textcolor{black!55}{\scriptsize Layer}} & \makebox[18pt][c]{\textcolor{black!55}{\scriptsize 1}} & \makebox[18pt][c]{\textcolor{black!55}{\scriptsize 2}} & \makebox[18pt][c]{\textcolor{black!55}{\scriptsize 3}} & \makebox[18pt][c]{\textcolor{black!55}{\scriptsize 4}} & \makebox[18pt][c]{\textcolor{black!55}{\scriptsize 5}} & \makebox[18pt][c]{\textcolor{black!55}{\scriptsize 6}} & \makebox[18pt][c]{\textcolor{black!55}{\scriptsize 7}} & \makebox[18pt][c]{\textcolor{black!55}{\scriptsize 8}} & \makebox[18pt][c]{\textcolor{black!55}{\scriptsize 9}} & \makebox[18pt][c]{\textcolor{black!55}{\scriptsize 10}} & \makebox[18pt][c]{\textcolor{black!55}{\scriptsize 11}} & \makebox[18pt][c]{\textcolor{black!55}{\scriptsize 12}} & \makebox[18pt][c]{\textcolor{black!55}{\scriptsize 13}}\end{tabular}}\\\midrule
$[[120,8,12]]$ & 6 & 7 & {\setlength{\tabcolsep}{0pt}\begin{tabular}{@{}l*{13}{c}@{}}\makebox[20pt][l]{$\boldsymbol{X}$} & \makebox[18pt][c]{$B_{1}$} & \makebox[18pt][c]{$B_{3}$} & \makebox[18pt][c]{$A_{3}$} & \makebox[18pt][c]{$A_{2}$} & \makebox[18pt][c]{$A_{1}$} & \makebox[18pt][c]{$B_{2}$} & \makebox[18pt][c]{\textcolor{black!55}{$\circ$}} & \makebox[18pt][c]{\textcolor{black!25}{--}} & \makebox[18pt][c]{\textcolor{black!25}{--}} & \makebox[18pt][c]{\textcolor{black!25}{--}} & \makebox[18pt][c]{\textcolor{black!25}{--}} & \makebox[18pt][c]{\textcolor{black!25}{--}} & \makebox[18pt][c]{\textcolor{black!25}{--}} \\ \makebox[20pt][l]{$\boldsymbol{Z}$} & \makebox[18pt][c]{\textcolor{black!55}{$\circ$}} & \makebox[18pt][c]{$B_{2}$} & \makebox[18pt][c]{$A_{2}$} & \makebox[18pt][c]{$A_{1}$} & \makebox[18pt][c]{$A_{3}$} & \makebox[18pt][c]{$B_{1}$} & \makebox[18pt][c]{$B_{3}$} & \makebox[18pt][c]{\textcolor{black!25}{--}} & \makebox[18pt][c]{\textcolor{black!25}{--}} & \makebox[18pt][c]{\textcolor{black!25}{--}} & \makebox[18pt][c]{\textcolor{black!25}{--}} & \makebox[18pt][c]{\textcolor{black!25}{--}} & \makebox[18pt][c]{\textcolor{black!25}{--}}\end{tabular}} \\
\addlinespace[3pt]
$[[120,8,13]]$ & 7 & 8 & {\setlength{\tabcolsep}{0pt}\begin{tabular}{@{}l*{13}{c}@{}}\makebox[20pt][l]{$\boldsymbol{X}$} & \makebox[18pt][c]{$A_{3}$} & \makebox[18pt][c]{\textcolor{black!55}{$\circ$}} & \makebox[18pt][c]{$B_{3}$} & \makebox[18pt][c]{$B_{2}$} & \makebox[18pt][c]{$A_{1}$} & \makebox[18pt][c]{$B_{1}$} & \makebox[18pt][c]{$B_{4}$} & \makebox[18pt][c]{$A_{2}$} & \makebox[18pt][c]{\textcolor{black!25}{--}} & \makebox[18pt][c]{\textcolor{black!25}{--}} & \makebox[18pt][c]{\textcolor{black!25}{--}} & \makebox[18pt][c]{\textcolor{black!25}{--}} & \makebox[18pt][c]{\textcolor{black!25}{--}} \\ \makebox[20pt][l]{$\boldsymbol{Z}$} & \makebox[18pt][c]{$A_{2}$} & \makebox[18pt][c]{$B_{4}$} & \makebox[18pt][c]{$B_{1}$} & \makebox[18pt][c]{\textcolor{black!55}{$\circ$}} & \makebox[18pt][c]{$A_{1}$} & \makebox[18pt][c]{$B_{2}$} & \makebox[18pt][c]{$B_{3}$} & \makebox[18pt][c]{$A_{3}$} & \makebox[18pt][c]{\textcolor{black!25}{--}} & \makebox[18pt][c]{\textcolor{black!25}{--}} & \makebox[18pt][c]{\textcolor{black!25}{--}} & \makebox[18pt][c]{\textcolor{black!25}{--}} & \makebox[18pt][c]{\textcolor{black!25}{--}}\end{tabular}} \\
\addlinespace[3pt]
$[[120,18,12]]$ & 8 & 9 & {\setlength{\tabcolsep}{0pt}\begin{tabular}{@{}l*{13}{c}@{}}\makebox[20pt][l]{$\boldsymbol{X}$} & \makebox[18pt][c]{$B_{1}$} & \makebox[18pt][c]{$A_{3}$} & \makebox[18pt][c]{$A_{2}$} & \makebox[18pt][c]{$B_{2}$} & \makebox[18pt][c]{$B_{3}$} & \makebox[18pt][c]{\textcolor{black!55}{$\circ$}} & \makebox[18pt][c]{$A_{1}$} & \makebox[18pt][c]{$A_{4}$} & \makebox[18pt][c]{$B_{4}$} & \makebox[18pt][c]{\textcolor{black!25}{--}} & \makebox[18pt][c]{\textcolor{black!25}{--}} & \makebox[18pt][c]{\textcolor{black!25}{--}} & \makebox[18pt][c]{\textcolor{black!25}{--}} \\ \makebox[20pt][l]{$\boldsymbol{Z}$} & \makebox[18pt][c]{$B_{4}$} & \makebox[18pt][c]{$A_{1}$} & \makebox[18pt][c]{$A_{4}$} & \makebox[18pt][c]{$B_{2}$} & \makebox[18pt][c]{$B_{3}$} & \makebox[18pt][c]{$A_{3}$} & \makebox[18pt][c]{\textcolor{black!55}{$\circ$}} & \makebox[18pt][c]{$A_{2}$} & \makebox[18pt][c]{$B_{1}$} & \makebox[18pt][c]{\textcolor{black!25}{--}} & \makebox[18pt][c]{\textcolor{black!25}{--}} & \makebox[18pt][c]{\textcolor{black!25}{--}} & \makebox[18pt][c]{\textcolor{black!25}{--}}\end{tabular}} \\
\addlinespace[3pt]
$[[120,16,13]]$ & 9 & 10 & {\setlength{\tabcolsep}{0pt}\begin{tabular}{@{}l*{13}{c}@{}}\makebox[20pt][l]{$\boldsymbol{X}$} & \makebox[18pt][c]{$B_{1}$} & \makebox[18pt][c]{$A_{3}$} & \makebox[18pt][c]{$B_{2}$} & \makebox[18pt][c]{$B_{3}$} & \makebox[18pt][c]{$A_{2}$} & \makebox[18pt][c]{\textcolor{black!55}{$\circ$}} & \makebox[18pt][c]{$B_{4}$} & \makebox[18pt][c]{$B_{5}$} & \makebox[18pt][c]{$A_{1}$} & \makebox[18pt][c]{$B_{6}$} & \makebox[18pt][c]{\textcolor{black!25}{--}} & \makebox[18pt][c]{\textcolor{black!25}{--}} & \makebox[18pt][c]{\textcolor{black!25}{--}} \\ \makebox[20pt][l]{$\boldsymbol{Z}$} & \makebox[18pt][c]{$B_{6}$} & \makebox[18pt][c]{$A_{1}$} & \makebox[18pt][c]{$B_{5}$} & \makebox[18pt][c]{$B_{4}$} & \makebox[18pt][c]{$A_{2}$} & \makebox[18pt][c]{$B_{3}$} & \makebox[18pt][c]{\textcolor{black!55}{$\circ$}} & \makebox[18pt][c]{$B_{2}$} & \makebox[18pt][c]{$A_{3}$} & \makebox[18pt][c]{$B_{1}$} & \makebox[18pt][c]{\textcolor{black!25}{--}} & \makebox[18pt][c]{\textcolor{black!25}{--}} & \makebox[18pt][c]{\textcolor{black!25}{--}}\end{tabular}} \\
\addlinespace[3pt]
$[[120,18,14]]$ & 10 & 11 & {\setlength{\tabcolsep}{0pt}\begin{tabular}{@{}l*{13}{c}@{}}\makebox[20pt][l]{$\boldsymbol{X}$} & \makebox[18pt][c]{$B_{3}$} & \makebox[18pt][c]{$B_{4}$} & \makebox[18pt][c]{$A_{1}$} & \makebox[18pt][c]{$A_{3}$} & \makebox[18pt][c]{$B_{5}$} & \makebox[18pt][c]{$B_{1}$} & \makebox[18pt][c]{$B_{2}$} & \makebox[18pt][c]{$A_{4}$} & \makebox[18pt][c]{$A_{2}$} & \makebox[18pt][c]{$B_{6}$} & \makebox[18pt][c]{\textcolor{black!55}{$\circ$}} & \makebox[18pt][c]{\textcolor{black!25}{--}} & \makebox[18pt][c]{\textcolor{black!25}{--}} \\ \makebox[20pt][l]{$\boldsymbol{Z}$} & \makebox[18pt][c]{\textcolor{black!55}{$\circ$}} & \makebox[18pt][c]{$B_{6}$} & \makebox[18pt][c]{$A_{2}$} & \makebox[18pt][c]{$A_{4}$} & \makebox[18pt][c]{$B_{1}$} & \makebox[18pt][c]{$B_{2}$} & \makebox[18pt][c]{$B_{5}$} & \makebox[18pt][c]{$A_{3}$} & \makebox[18pt][c]{$A_{1}$} & \makebox[18pt][c]{$B_{4}$} & \makebox[18pt][c]{$B_{3}$} & \makebox[18pt][c]{\textcolor{black!25}{--}} & \makebox[18pt][c]{\textcolor{black!25}{--}}\end{tabular}} \\
\addlinespace[3pt]
$[[120,24,12]]$ & 11 & 12 & {\setlength{\tabcolsep}{0pt}\begin{tabular}{@{}l*{13}{c}@{}}\makebox[20pt][l]{$\boldsymbol{X}$} & \makebox[18pt][c]{$B_{5}$} & \makebox[18pt][c]{$A_{1}$} & \makebox[18pt][c]{$A_{4}$} & \makebox[18pt][c]{$B_{1}$} & \makebox[18pt][c]{\textcolor{black!55}{$\circ$}} & \makebox[18pt][c]{$B_{3}$} & \makebox[18pt][c]{$B_{6}$} & \makebox[18pt][c]{$A_{2}$} & \makebox[18pt][c]{$B_{2}$} & \makebox[18pt][c]{$A_{3}$} & \makebox[18pt][c]{$A_{5}$} & \makebox[18pt][c]{$B_{4}$} & \makebox[18pt][c]{\textcolor{black!25}{--}} \\ \makebox[20pt][l]{$\boldsymbol{Z}$} & \makebox[18pt][c]{$B_{4}$} & \makebox[18pt][c]{$A_{5}$} & \makebox[18pt][c]{$A_{3}$} & \makebox[18pt][c]{$B_{6}$} & \makebox[18pt][c]{$A_{2}$} & \makebox[18pt][c]{$B_{3}$} & \makebox[18pt][c]{$B_{2}$} & \makebox[18pt][c]{\textcolor{black!55}{$\circ$}} & \makebox[18pt][c]{$B_{1}$} & \makebox[18pt][c]{$A_{4}$} & \makebox[18pt][c]{$A_{1}$} & \makebox[18pt][c]{$B_{5}$} & \makebox[18pt][c]{\textcolor{black!25}{--}}\end{tabular}} \\
\addlinespace[3pt]
$[[120,22,14]]$ & 12 & 13 & {\setlength{\tabcolsep}{0pt}\begin{tabular}{@{}l*{13}{c}@{}}\makebox[20pt][l]{$\boldsymbol{X}$} & \makebox[18pt][c]{$B_{7}$} & \makebox[18pt][c]{$B_{2}$} & \makebox[18pt][c]{$A_{4}$} & \makebox[18pt][c]{$B_{6}$} & \makebox[18pt][c]{$B_{3}$} & \makebox[18pt][c]{$A_{2}$} & \makebox[18pt][c]{$A_{1}$} & \makebox[18pt][c]{$B_{4}$} & \makebox[18pt][c]{$B_{8}$} & \makebox[18pt][c]{$A_{3}$} & \makebox[18pt][c]{$B_{1}$} & \makebox[18pt][c]{$B_{5}$} & \makebox[18pt][c]{\textcolor{black!55}{$\circ$}} \\ \makebox[20pt][l]{$\boldsymbol{Z}$} & \makebox[18pt][c]{$B_{1}$} & \makebox[18pt][c]{$B_{5}$} & \makebox[18pt][c]{$A_{3}$} & \makebox[18pt][c]{$B_{8}$} & \makebox[18pt][c]{$B_{4}$} & \makebox[18pt][c]{$A_{2}$} & \makebox[18pt][c]{$A_{1}$} & \makebox[18pt][c]{$B_{6}$} & \makebox[18pt][c]{$B_{3}$} & \makebox[18pt][c]{$A_{4}$} & \makebox[18pt][c]{\textcolor{black!55}{$\circ$}} & \makebox[18pt][c]{$B_{2}$} & \makebox[18pt][c]{$B_{7}$}\end{tabular}} \\
\bottomrule\end{tabular}
\end{table}

For each code, we first generate CNOT schedules of depth $w+1$ with a constraint programming solver based on Boolean satisfiability (CP-SAT).
The constraints enforce all required ancilla--data couplings, at most one CNOT per qubit in each layer, and the relative-order parity condition for the CNOTs on the shared data qubits of each overlapping $X/Z$ check pair.
We verify with Stim~\cite{gidney2021} that the resulting circuits extract the intended stabilizers.
The broad batches for weights 7, 8, and 10--12 each contain 10,000 valid schedules.
We then use two criteria to screen candidate schedules before fault searches.
A residual-distance profile groups the data errors left by single ancilla faults by the minimum number of additional single-qubit data errors needed to complete each one to a nontrivial logical operator~\cite{strikis2026syndrome}.
Proximity counts the fewest additional circuit faults needed to complete a seed fault to an undetectable logical fault set, allowing any fault type represented in the detector error model~\cite{proxima}.
We rank candidates by their residual-distance profiles and retain at most 500 from the top tier.
We then rank these schedules by proximity using neighborhoods of radius $K=2$ in the fault-class graph and initially evaluate five schedules per code from the top tier.

For each code, we compute the exact circuit-level distances of the five highest-ranked syndrome-extraction schedules and select the schedule with the largest distance, breaking ties arbitrarily. Table~\ref{tab:F-circuits} lists the selected schedules.

\subsection{Circuit distances and memory simulations}
\label{app:memory_experiments}

To compute the exact circuit level distance, we first construct an undecomposed detector error model for the chosen fault locations and round boundaries for the selected schedule~\cite{derks2025detector}.
Each fault contributes one column to the binary matrices $D$ and $O$, recording which detectors and logical observables it flips, respectively. A two-qubit Pauli fault at a CNOT counts once.
The exact circuit-level distance $d_{\mathrm{circ}}$ is the minimum weight of a binary fault vector $e$ such that $De=0$ and $Oe\ne 0$, with both products taken modulo two.
We use decoding probes~\cite{roffe2020decoding} and sQetch trials~\cite{bhardwaj2026} to find candidate fault sets.
To establish the minimum, we verify an undetectable logical fault set in the circuit and rule out every lighter solution in both memory bases by rank-based dynamic programming or a complete fault search~\cite{cheng2026certifying}.

Following the memory benchmark of Bravyi et al.~\cite{bravyi2024}, we sample logical $X$ and $Z$ faults from the same realization of the circuit faults.
In our Stim circuit, we prepare each encoded qubit $i$ in a Bell pair with a noiseless reference ancilla $a_i$.
For the memory experiment, each memory shot consists of $R=d$ noisy syndrome-extraction rounds followed by two noiseless closing rounds, where $d$ is the code distance.
In the noisy rounds, each CNOT has depolarizing error probability $p$, and each preparation or readout of a syndrome ancilla has flip probability $p$. We use noiseless idles and sample $p=0.002,0.003,0.004,0.005$.
After the closing rounds, we make ideal measurements of the two Bell parities $\bar X_i X_{a_i}$ and $\bar Z_i Z_{a_i}$.
These parities commute, and we compare each final sign with the sign measured at preparation on the same shot. The initial $X$ parity can be random, but a change of sign identifies a logical flip.
A shot counts as one block failure if the decoder predicts any of the $2k$ logical flips incorrectly.
We convert the observed fraction of failed shots to an equivalent per-round block failure probability using Eq.~\eqref{eq:blockmetric} and divide by $k$ for Fig.~\ref{fig:ler_120_bb_codes}.

Note that Stim can also track the logical flips directly in the Pauli frame without introducing the reference ancillas.
For $P=X,Z$, a final Pauli error $E$ on the data flips the Bell parity $\bar P_i P_{a_i}$ exactly when $E$ anticommutes with $\bar P_i$, since the reference ancilla is noiseless.
Checking these commutation signs therefore gives the same $2k$ logical flip bits as the Bell measurements for every realization of the faults.

\subsection{Telescoping decoder}
\label{app:telescoping-decoder}

We use three stages of the telescoping decoder~\cite{bhardwaj2026} for all seven BB memories.
S1 makes a first pass with up to 10 hybrid BP iterations on the detectors for the initialization basis.
For cases that S1 leaves unresolved, S2 runs relay BP~\cite{mueller2025relay} on the detector graph transformed by graph augmentation and rewiring for inference (GARI)~\cite{maan2026decoding}.
If S2 cannot accept a logical prediction, S3 tries five standalone BP variants (S3-A), six relay variants (S3-B), and finally 12 BP configurations with iteration limits of 200--1,000 (S3-C).
The exact-decoding stage S4 is disabled. We record a nonconvergence if any logical component remains unresolved after S3.

S2 and S3-B use the relay BP memory settings in the default telescoping decoder~\cite{yarn2026}.
The first run (leg) uses a fixed memory strength $\gamma_j(0)=0.10$ for every variable $j$. Each later leg $r$ starts from the preceding leg's final marginal beliefs and draws $\gamma_j(r)$ independently for each variable, uniformly on $[-0.24,0.66]$ (center $\gamma_{\mathrm{center}}=0.21$, full width $\gamma_{\mathrm{width}}=0.90$).
This interval matches the one M\"uller et al.~\cite{mueller2025relay} selected for the $[[144,12,12]]$ gross code at $p=0.003$ in their original Relay-BP study.
Our relays allow 80 iterations in the first leg and up to 40 further legs. S2 allows 60 iterations per later leg, as in Ref.~\cite{mueller2025relay}, and uses a constant min-sum scale $\alpha=1$. It accepts a prediction if the first three converged legs agree.
S3-B allows 100 iterations per later leg, with min-sum scale $\alpha_t=0.9(1-e^{-t/5})$ starting at $t=1$ in each leg. It accepts the first logical prediction to collect three votes across converged legs and variants.
To compare check weights under a common decoding protocol, we used the same relay BP settings for all seven codes, although tuning them separately for each weight might lower the LER.

\begin{figure}[htbp]
\centering
\includegraphics[width=0.67\linewidth]{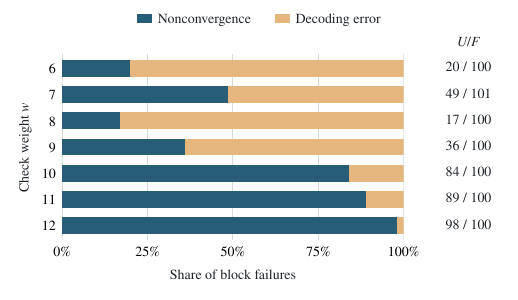}
\caption{Block failures at $p=0.005$ by check weight. Each bar shows the fractions due to nonconvergence and decoding errors. The counts at right give the number of nonconverged shots $U$ and the total number of failed shots $F$.}
\label{fig:F-failures}
\end{figure}

Fig.~\ref{fig:F-failures} shows how the two types of block failure vary with check weight at $p=0.005$.
For W6--W9, most failures are decoding errors. For W10--W12, nonconvergence accounts for 84\%, 89\%, and 98\% of failures, respectively. All shots contribute to the block failure rate in Eq.~\eqref{eq:blockmetric}.
Fig.~\ref{fig:ler_120_bb_codes} reports nominal pointwise 95\% Wilson score intervals in the plotted normalization.
Coverage under the failure-count stopping rule would require a separate justification.

\subsection{Rotated surface-code simulations}
\label{app:surface_code}

For each odd distance $d=7,9,\ldots,21$, we simulate a rotated surface-code patch at $p=0.003$ under the same noise model as the BB memories. Each shot contains $d$ noisy extraction rounds and one noiseless closing round. Ideal stabilizer measurements establish the initial syndrome and check the final syndrome.
We track the signs of logical $X$ and $Z$ in the Pauli frame of the same shot. The sampled circuit retains correlations between physical errors. We use PyMatching~\cite{higgott2022pymatching} to decode the $X$ and $Z$ matching graphs separately, with correlation-aware matching disabled.

Let $F_X$ and $F_Z$ count shots with a wrong prediction for the corresponding logical observable, and let $F_{XZ}$ count shots with both predictions wrong. As for the BB memories, a shot contributes at most one block failure, giving $F=F_X+F_Z-F_{XZ}$.
We use a fixed sample size at each distance. Of the 849 failed shots across all eight distances, none had both predictions wrong.
We apply Eq.~\eqref{eq:blockmetric} with $R=d$ to the joint failure fraction $F/N_{\mathrm{shots}}$ and to the endpoints of its pointwise 95\% Wilson interval. Since $k=1$, this gives the normalized rate and error bars plotted in Fig.~\ref{fig:surface_equivalent_distance}.

We chose MWPM for the surface-code benchmark because it is a standard decoder that uses the same matching rule at every patch distance~\cite{Dennis2002Topological,higgott2022pymatching}.
On a distance-11 surface code, M\"uller et al.~\cite{mueller2025relay} found that PyMatching achieved a comparable LER to their five-solution relay BP decoder and ran substantially faster on a CPU.
The telescoping decoder used for the BB codes would incur the additional cost of repeated BP runs on difficult shots, and its memory strengths and iteration limits may need retuning as $d$ changes.
With matching, the measured per-round LER falls from $1.32\times10^{-4}$ at $d=7$ to $5.94\times10^{-9}$ at $d=21$, spanning all seven normalized BB rates in Fig.~\ref{fig:surface_equivalent_distance}.

\space
\section{Collective atom transport: bounds and timing}
\label{app:bb120-movement-optimality}

For each of the seven circuits in Table~\ref{tab:F-circuits} we minimize the estimated transport time of one periodic syndrome-extraction round on the strip of Sec.~\ref{sec:bb120-neutral-atoms}.
We also bound the number of collective moves and compare the count on each time-optimized route with an independent lower bound.

\subsection{Strip layout and movement rules}

For a BB code with $n=2\ell m$ data qubits, the strip has $\ell m$ rows, one for each cell.
The two entangling columns hold the two data blocks, which stay fixed throughout the round.
For $[[120,8,12]]$ the cell $(0,j)$ occupies row $j$, and for $[[120,16,13]]$ the cell $(i,j)$ occupies row $2i+j$.
The construction uses four additional full-length columns outside the entangling region, provided here by the storage and readout registers.
We fix the CZ layer order and the Hadamard protocol for the circuit $C$.
With $K\in\{2,4\}$ crossed AODs, a step can translate up to $K$ arrays concurrently, one per AOD.
The pickups must be disjoint, and each pickup includes every ancilla at its selected intersections, even when the selected rows are sparse.
The grid and occupancy constraints apply at both endpoints of each step.
During a CZ layer, the entangling region must be clear of ancillas that do not participate in that layer.
Each Hadamard pulse acts on all atoms at the addressed site, so a data-only Hadamard requires that site to be clear of ancillas.
We write $M_K^\star(C)$ for the fewest steps in one round, including ancilla deployment and transport to readout, with the terminal data-readout exchange treated separately.

\subsection{Movement bounds on an untwisted strip}

Let $D$ be the number of interaction layers in circuit $C$.
Consider first the $X$ ancillas.
In an active layer the same monomial specifies the data block and cell offset $t$ for every ancilla in the family (Table~\ref{tab:F-circuits}).
The ancilla for cell $g$ visits the data qubit at $g+t$, so the family fills one column with one ancilla per row.
The $Z$ family has the same property with its own offset.
For an idle family we may choose a column outside the entangling region and keep its previous row order, or choose its initial order if it starts idle.

\emph{Routing one family between layers.}
Write $(u,v)$ for cell coordinates ordered along the strip so that $r=qu+v$, where $p$ and $q$ are the periods of $u$ and $v$.
First place one ancilla at each site of the $p\times q$ rectangle and keep its identity fixed.
If $(a,b)$ is the difference between successive cell offsets, the ancilla at $(u,v)$ must reach $((u+a)\bmod p,(v+b)\bmod q)$, with $0\le a<p$ and $0\le b<q$.
Table~\ref{tab:bb120-periodic-pickups} gives two simultaneous pickups for each of two successive steps.
For each fixed $v$, the last $a$ sites wrap to $u=0,\ldots,a-1$ and the first $p-a$ sites fill the remaining positions.
After release, the ancilla that started at $(u,v)$ occupies $((u+a)\bmod p,v)$.
The AODs now pick up new groups according to $v$ and shift this coordinate to $(v+b)\bmod q$, preserving the new $u$ coordinate.
Each pickup selects a rectangular set of sites, and each step permutes the sites, so the two groups have distinct destinations.
An empty group requires no pickup.

\begin{table}[htbp]
  \centering
  \small
  \begin{tabular}{@{}l ccc ccc@{}}
    \toprule
    & \multicolumn{3}{c}{AOD 1 (no wrap)} & \multicolumn{3}{c}{AOD 2 (wrap)}\\
    \cmidrule(lr){2-4}\cmidrule(lr){5-7}
    Step & Pick up & Rectangle $(\Delta u,\Delta v)$ & Strip $\Delta r$
         & Pick up & Rectangle $(\Delta u,\Delta v)$ & Strip $\Delta r$\\
    \midrule
    1 & $u<p-a$ & $(a,0)$ & $qa$
      & $u\ge p-a$ & $(a-p,0)$ & $q(a-p)$\\
    2 & $v<q-b$ & $(0,b)$ & $b$
      & $v\ge q-b$ & $(0,b-q)$ & $b-q$\\
    \bottomrule
  \end{tabular}
  \caption{A periodic shift of one ancilla family with two crossed AODs.
  Both AODs move concurrently in each step. Pickup conditions refer to the sites occupied at the start of that step.
  The displacements are in lattice sites for the rectangular layout and in rows for the strip order $r=qu+v$.}
  \label{tab:bb120-periodic-pickups}
\end{table}

Two steps are necessary for this permutation on a full rectangle when $0<a<p$ and $0<b<q$.
In a direct move the four combinations of wrapping in $u$ and $v$ require four distinct displacements,
\[
  (a,b),\qquad (a-p,b),\qquad (a,b-q),\qquad (a-p,b-q).
\]
All four occur, and two AODs can supply only two rigid translations in one step.
The construction guarantees distinct occupied sites at each endpoint.
For example, if $p=2$ and $a=1$, the first step exchanges two atoms at fixed $v$.
If both travel along that line, they meet during the exchange.
Establishing clearance in flight would require checking the trajectories and accounting for any detours in the transport time.

On the strip, both coordinates $u$ and $v$ contribute to the physical row $r=qu+v$.
Each entry in the strip columns of Table~\ref{tab:bb120-periodic-pickups} gives the row displacement of one group.
Selecting those rows in the family's single source column picks up exactly that group, even if its rows span several blocks.
In the same step each AOD can move its group by the physical vector $(\Delta r,\Delta c)$, where $\Delta c$ is the common sideways displacement to the destination column.
For example, layers 7 and 8 of the $[[120,18,12]]$ circuit take the $X$ family from $A_1=1$ to $A_4=xy^5$ (Tables~\ref{tab:F-supports} and~\ref{tab:F-circuits}).
In native coordinates $(i,j)$ this adds $(1,5)$ modulo $(2,30)$.
The physical layout uses $(u,v)=(j,i)$, so each value of $j$ occupies two adjacent rows and $r=2j+i$.
In the first step of the construction, shifting $j$ by five moves the rows with $j<25$ by $+10$ and the other rows by $-50$.
In the second step, flipping $i$ moves the even rows by $+1$ and the odd rows by $-1$.

\emph{Routing both families.}
Reserve one of the four outside columns for each family to use between layers.
The other two can hold families that are idle at a CZ layer.
During the $u$ shift, move each family into its reserved column.
With both families parked, the entangling region is clear for the intervening data Hadamards.
During the $v$ shift, move each family to its next active or idle column.
As Table~\ref{tab:bb120-layer-transition} shows, two AODs can move one family's two row groups together at each stage.
Four AODs can do this for both families in parallel.

\begin{table}[htbp]
  \centering
  \small
  \begin{tabular}{@{}lll@{}}
    \toprule
    Stage & Two AODs & Four AODs\\
    \midrule
    Shift $u$ and enter parking & Step 1 moves $X$, step 2 moves $Z$ & Step 1 moves $X$ and $Z$ together\\
    Shift $v$ and leave parking & Step 3 moves $X$, step 4 moves $Z$ & Step 2 moves $X$ and $Z$ together\\
    \bottomrule
  \end{tabular}
  \caption{One transition between interaction layers on the strip.
  Intervening data Hadamards can be applied after both families reach their parking columns.}
  \label{tab:bb120-layer-transition}
\end{table}

\emph{Counting a full round.}
For $D$ interaction layers there are $D-1$ transitions, requiring at most $4(D-1)$ steps with two AODs or $2(D-1)$ with four.
At deployment we may assign check labels to the ancillas in the row order needed by the first layer.
At readout we record each check in the row where its ancilla finishes.
The two families can therefore translate sideways as two full columns, one per AOD, in at most one step at each end of the round.
For a lower bound, follow one weight-$w$ check ancilla.
It must enter the entangling region, visit $w$ distinct fixed data sites, and leave for readout.
Its $w-1$ changes of site and its two endpoint moves require at least $w+1$ steps, however many other ancillas move in parallel.
Together these counts give
\begin{align}
  w+1 &\le M_2^\star(C) \le 4(D-1)+2, \nonumber\\
  w+1 &\le M_4^\star(C) \le 2(D-1)+2.
  \label{eq:bb120-strip-round-bounds}
\end{align}
For the circuits in Table~\ref{tab:F-circuits}, $D=w+1$, so the upper bounds are $4w+2$ moves with two AODs and $2w+2$ with four.
The minimum count thus grows as $\Theta(w)$ with constants independent of $n$.
The time per move still depends on the distance traveled.

\subsection{Transport-time optimization and bounds on the move count}
\emph{Choosing the route.}
We fix the gate order in Table~\ref{tab:F-circuits} and the physical data placement.
A search state specifies which column each ancilla family occupies and the cell translation that orders its ancillas within that column.
Each legal movement between states is weighted by its duration in Table~\ref{tab:bb120-timing-model}.
For each pair of consecutive CZ layers we find the least transport time between their allowed placements, requiring a clear site wherever an intervening data Hadamard acts.
If a family is idle at a CZ layer, its position affects the costs on both sides.
Dynamic programming chooses these placements jointly and includes deployment from the readout columns and return to them.
The result is the least estimated transport time in this graph for one periodic round.
Table~\ref{tab:bb120-strip-moves} gives this time and the move count along the same route.
We replay the routes to check AOD capacity, pickups, occupancy, and the prescribed gate pairs.

\emph{Bounding the move count.}
For each interval between CZ layers, we follow the ancillas whose endpoints are fixed by both layers and record their required displacement vectors.
Each AOD supplies one vector per step.
For example, layer $4\to5$ of $[[120,18,12]]$ requires the row displacements $-42,-18,18,42$, all with zero column displacement.
Two AODs cannot supply all four in one step, so this interval needs at least two steps.
An addressed Hadamard site occupied by an unwanted ancilla at both endpoints must also be cleared at an intermediate step.

To exclude a two-step route with two AODs, we test whether each net displacement can be written as $\mathbf u_i+\mathbf v_j$ from a common set of two translations in each step, with $\mathbf u_0=\mathbf v_0=0$ allowing an ancilla to stay put.
The grid and the pickup rule impose further restrictions on these sums.
For example, if both entangling columns are full, must be emptied for a data Hadamard, and then exchange families, a two-step route requires both families to undergo the same row permutation.
Different required permutations rule out two steps even if the vector sums alone are feasible.
These necessary conditions allow arbitrary intermediate ancilla placements.
We add the resulting interval bounds because the prescribed CZ layers occur in sequence, then add one step each for deployment and readout.

Table~\ref{tab:bb120-count-status} compares these lower bounds with the move counts on the time-optimized routes.
For $[[120,18,12]]$ with two AODs, the eight interval bounds are $3,3,3,2,2,1,2,3$.
They sum to 19, giving a round lower bound of 21.
A verified 21-step route attains this bound in $12.52\,\mathrm{ms}$, while the route selected for time takes $11.62\,\mathrm{ms}$ in 22 steps.
For $[[120,16,13]]$ with two AODs, the lower bound is 25 and the time-optimized route uses 26 steps.
For $[[120,22,14]]$ with two AODs the lower bound is 34 and the time-optimized route uses 35 steps, leaving the minimum count between 34 and 35.

\begin{table}[htbp]
  \centering
  \small
  \begin{tabular}{@{}lcccc@{}}
    \toprule
    & \multicolumn{2}{c}{Two AODs} & \multicolumn{2}{c}{Four AODs}\\
    \cmidrule(lr){2-3}\cmidrule(lr){4-5}
    Code & Selected moves & Lower bound & Selected moves & Lower bound\\
    \midrule
    $[[120,8,12]]$  & 16 & 16 & 10 & 10\\
    $[[120,8,13]]$  & 18 & 18 & 13 & 13\\
    $[[120,18,12]]$ & 22 & 21 & 16 & 16\\
    $[[120,16,13]]$ & 26 & 25 & 18 & 18\\
    $[[120,18,14]]$ & 30 & 30 & 20 & 20\\
    $[[120,24,12]]$ & 30 & 30 & 24 & 24\\
    $[[120,22,14]]$ & 35 & 34 & 25 & 25\\
    \bottomrule
  \end{tabular}
  \caption{Move counts on the time-optimized routes and independent lower bounds for the same gate order and layout.
  Equality certifies the minimum count. A separate two-AOD route attains the lower bound for $[[120,18,12]]$.}
  \label{tab:bb120-count-status}
\end{table}

\subsection{Transport-time model}

We use the transport parameters of Ref.~\cite{lu2026cornucopia} and model each flight as a straight rest-to-rest translation with equal acceleration and deceleration phases at acceleration magnitude $a_{\max}$.
This model limits acceleration and lets the peak speed depend on the flight distance.
The assumed acceleration profile gives a flight time of $2\sqrt{d_{j,a}/a_{\max}}$ for array $a$ in step $j$, where $d_{j,a}$ is the Euclidean distance between its endpoints.
Each step consists of a shared pickup, concurrent flights, and a shared release.
The longest concurrent flight sets the duration of the flight phase, and pickup and release each add $\tau_t=50\,\mu\mathrm{s}$ (Table~\ref{tab:bb120-timing-model}).

\begin{table}[!ht]
  \centering
  \small
  \begin{tabular}{@{}p{0.31\linewidth}p{0.65\linewidth}@{}}
    \toprule
    Quantity & Value or calculation\\
    \midrule
    Spacing and acceleration & $d_0=12\,\mu\mathrm{m}$,
      $a_{\max}=0.0055\,\mu\mathrm{m}/\mu\mathrm{s}^{2}$\\
    Trap transfer time & $\tau_t=50\,\mu\mathrm{s}$ per pickup or release\\
    Euclidean displacement & $d_{j,a}=d_0\sqrt{(\Delta r_{j,a})^2+(\Delta c_{j,a})^2}$\\
    Rest-to-rest flight & $t^{\mathrm{fly}}_{j,a}=2\sqrt{d_{j,a}/a_{\max}}$\\
    Step time & $t_j=2\tau_t+\max_a t^{\mathrm{fly}}_{j,a}$\\
    Round time & $T_{\mathrm{move}}=\sum_j t_j$\\
    \bottomrule
  \end{tabular}
  \caption{Movement-only timing from the saved array displacements.}
  \label{tab:bb120-timing-model}
\end{table}

In the four-AOD $[[120,18,12]]$ schedule, the first step moves two arrays by $36$ and $12\,\mu\mathrm{m}$, so the $36\,\mu\mathrm{m}$ flight and the two shared transfers set the step time of $261.8\,\mu\mathrm{s}$.
A later step has a longest displacement of $12\sqrt{2}\,\mu\mathrm{m}$ and takes $211.1\,\mu\mathrm{s}$.
Across the 16 steps, flights contribute $5.717437\,\mathrm{ms}$ and trap transfers contribute $1.600\,\mathrm{ms}$, giving $T_{\mathrm{move}}=7.317437\,\mathrm{ms}$.
Table~\ref{tab:bb120-strip-moves} uses the periodic-round schedules, in which the ancillas start in the readout region.
Initial deployment from storage can take a different time.
The reported total is the sum of flight and trap-transfer times.

\subsection{Atom transport for twisted BB codes}

In the native row order $r=mi+j$, the relation $x^\ell y^s=1$ introduces one extra shift.
When $i+a$ wraps modulo $\ell$, $j$ must also change by $-s$ modulo $m$.
Shift $j$ by $b$ on the way to the parking column.
While parked, shift $j$ by $-s$ within just the blocks $i\ge\ell-a$, leaving all other blocks in place.
Then shift $i$ by $a$ on the way to the next layer.
The extra shift splits the affected rows into at most two groups according to whether $j$ wraps modulo $m$.
Thus each transition takes at most six steps with two AODs or three with four, giving round bounds of $6(D-1)+2$ and $3(D-1)+2$, respectively.
The single-ancilla lower bound still applies.

Alternatively, a twisted code can be laid out on the strip in product coordinates.
The cell group is the quotient of $\mathbb Z^2$ by the lattice generated by $(\ell,s)$ and $(0,m)$.
Smith normal form gives $\mathbb Z_{d_1}\times\mathbb Z_{d_2}$ with $d_1=\gcd(\ell,m,s)$ and $d_2=\ell m/d_1$.
A group isomorphism sends every monomial shift to addition by a fixed pair $(a',b')$ in these coordinates.
Ordering the rows by either product coordinate within blocks of the other restores the two independent cyclic shifts used in Eq.~\eqref{eq:bb120-strip-round-bounds}.
For example, $(\ell,m,s)=(6,10,4)$ gives $(d_1,d_2)=(2,30)$.
In this example the order-30 generator $x$ labels the pairs of rows and the order-two generator $y^5$ labels the two rows within a pair.
Thus $x^t y^{5u}$ occupies row $2t+u$, and the two-stage construction applies in this row order.

\space

\twocolumngrid
\bibliography{bib}
\end{document}